\documentclass[fleqn,usenatbib]{mnras}

\usepackage{newtxtext,newtxmath} 

\usepackage[T1]{fontenc}

\DeclareRobustCommand{\VAN}[3]{#2}
\let\VANthebibliography\thebibliography
\def\thebibliography{\DeclareRobustCommand{\VAN}[3]{##3}\VANthebibliography}

\usepackage{graphicx}	
\usepackage{amsmath}	
\usepackage{xspace}
\usepackage{newtxtext,newtxmath}
\usepackage[T1]{fontenc}
\usepackage{xcolor}
\usepackage{amsmath}
\usepackage{booktabs}
\usepackage{tabularx}
\hypersetup{hypertexnames=false}

\let\oldAA\AA
\renewcommand{\AA}{{\text{\normalfont\oldAA}}}
\makeatletter
\renewcommand{\ion}[2]{#1\,{\scshape\@roman{#2}}}
\makeatother

\newcommand{\hg}{H$\gamma$\xspace}
\newcommand{\hd}{H$\delta$\xspace}

\newcommand{\civ}{\ion{C}{4}\xspace}
\newcommand{\ciii}{\ion{C}{3}]\xspace}

\newcommand{\oii}{[\ion{O}{2}]\xspace}
\newcommand{\oiii}{\ion{O}{3}]\xspace}
\newcommand{\niii}{\ion{N}{3}]\xspace}
\newcommand{\neiii}{[\ion{Ne}{3}]\xspace}
\newcommand{\niv}{\ion{N}{4}]\xspace}
\newcommand{\nivperm}{\ion{N}{4}\xspace}
\newcommand{\nv}{\ion{N}{5}\xspace}
\newcommand{\siiii}{\ion{Si}{3}]\xspace}
\newcommand{\siiv}{\ion{Si}{4}]\xspace}

\newcommand{\no}{$\rm N/O$\xspace}

\newcommand{\co}{$\rm C/O$\xspace}
\newcommand{\cn}{$\rm C/N$\xspace}
\newcommand{\oh}{$\rm O/H$\xspace}
\newcommand{\oiiiion}{O\,{\sc iii}\xspace} 

\newcommand{\oiiiuvlambda}{O~{\sc iii}]$\lambda\lambda$1661,1666\xspace}
\newcommand{\nivlambda}{N~{\sc iv}]$\lambda\lambda$1483,1486\xspace}
\newcommand{\niiilambda}{N~{\sc iii}]$\lambda$1750\xspace}
\newcommand{\ciiilambda}{C~{\sc iii}]$\lambda\lambda$1907,1909\xspace}
\newcommand{\siiiilambda}{Si~{\sc iii}]$\lambda\lambda$1883,1892\xspace}

\newcommand{\oiilambda}{[O~{\sc ii}]$\lambda\lambda$3727,3729\xspace}

\newcommand{\neiiilambda}{[Ne~{\sc iii}]$\lambda$3869\xspace}

\newcommand{\oiiiauroral}{[O~{\sc iii}]$\lambda$4364\xspace}
\newcommand{\oiiilambda}{[O~{\sc iii}]$\lambda\lambda$4960,5008\xspace}
\newcommand{\siilambda}{[S~{\sc ii}]$\lambda\lambda$6716,6731\xspace}

\newcommand{\oiiicombilambda}{O~{\sc iii}]$\lambda$1666 and [O~{\sc iii}]$\lambda\lambda$4364,5008\xspace}

\newcommand{\Aliilambda}{Al~{\sc ii}$\lambda$1670\xspace}

\newcommand{\ciistarlambda}{C~{\sc ii}$^{*}\lambda$1335\xspace}
\newcommand{\ciilambda}{C~{\sc ii}$\lambda$1334\xspace}

\newcommand{\zOptResults}{ $\rm z_{opt} = 10.6016^{+0.0003}_{-0.0003}$}
\newcommand{\zUVResults}{$\rm z_{UV} = 10.6026^{+0.0006}_{-0.0003}$}
\newcommand{\OHStackResult}{$\rm 12+\log(O/H) = 7.52^{+0.05}_{-0.05}$}
\newcommand{\OHDirectStackResult}{$\rm 12+\log(O/H) = 7.71^{+0.14}_{-0.12}$}

\newcommand{\GradUnit}{\ensuremath{\mathrm{dex\,kpc^{-1}}}}

\newcommand{\NOGradResult}{$\nabla \log(\mathrm{N/O}) = -1.12^{+0.21}_{-0.20}~\GradUnit$}
\newcommand{\COGradResult}{$\nabla \log(\mathrm{C/O}) = -0.16^{+0.17}_{-0.17}~\GradUnit$}
\newcommand{\CNGradResult}{$\nabla \log(\mathrm{C/N}) = 0.97^{+0.26}_{-0.26}~\GradUnit$}
\newcommand{\OHGradResult}{$\nabla \log(Z) = 0.02^{+0.16}_{-0.16}~\GradUnit$}

\newcommand{\NeOGradResult}{$\nabla \log(\mathrm{Ne3O2}) = -0.37^{+0.16}_{-0.17}~\GradUnit$}
\newcommand{\CIIIDensGradResult}{$\nabla \log(n_{\rm e}\ \mathrm{C\,III]} /\mathrm{cm^{-3}}) = 0.94^{+0.61}_{-0.64}~\GradUnit$}
\newcommand{\OIIDensGradResult}{$\nabla \log(n_{\rm e}\ [\mathrm{O\,II}]/\mathrm{cm^{-3}}) = -2.53^{+0.96}_{-0.86}~\GradUnit$}

\newcommand{\zOptResultsValue}{$\rm 10.60163 \pm 0.04334$}
\newcommand{\zUVResultsValue}{$\rm 10.60254 \pm 0.00025$}

\newcommand{\OHStackResultValue}{$\rm 7.52^{+0.05}_{-0.05}$}
\newcommand{\OHDirectStackResultValue}{$\rm 7.71^{+0.14}_{-0.12}$}

\newcommand{\OIIIDensityOneSigmaValue}{$\rm <\ 5.0 \times 10^4$}
\newcommand{\OIIIDensityTwoSigmaValue}{$\rm <\ 1.0 \times 10^5$}
\newcommand{\OIIIDensityThreeSigmaValue}{$\rm <\ 1.6 \times 10^5$}
\newcommand{\TempOIIIBestValue}{$\rm 15,400^{+700}_{-1,100}$}
\newcommand{\TempOIIIBest}{$T_e = 15,400^{+700}_{-1,100}\ \rm K$}

\newcommand{\TempOIIIIHsiao}{$T_e = 15{,}431^{+730}_{-1{,}363}\ \rm K$}

\newcommand{\TempOIICataldiValue}{$13{,}106^{+668}_{-771}$}

\newcommand{\SiIIIMediumDensity}{$n_e(\text{Si\,\textsc{iii}}]) = 2.31^{+1.91}_{-1.09} \times 10^{4}$\xspace}
\newcommand{\CIIIMediumDensity}{$n_e(\text{C\,\textsc{iii}}]) = 1.38^{+0.60}_{-0.50} \times 10^{4}$\xspace}

\newcommand{\SiIIIMediumDensityValue}{$2.31^{+1.91}_{-1.09} \times 10^{4}$\xspace}
\newcommand{\CIIIMediumDensityValue}{$1.38^{+0.60}_{-0.50} \times 10^{4}$\xspace}

\newcommand{\CIIIHighDensity}{$n_e(\text{C\,\textsc{iii}}]) = 1.55^{+0.95}_{-0.72} \times 10^{4}$\xspace}
\newcommand{\CIIIHighDensityValue}{$1.55^{+0.95}_{-0.72} \times 10^{4}$\xspace}
\newcommand{\OIIHighDensity}{$n_e([\text{O\,\textsc{ii}}]) = 2.53^{+2.40}_{-1.30} \times 10^{3}$\xspace}
\newcommand{\OIIHighDensityValue}{$2.53^{+2.40}_{-1.30} \times 10^{3}$\xspace}

\newcommand{\NIIIHighDensityIntermediate}{$n_e(\text{N\,\textsc{iii}}]) = 2.76^{+246.75}_{-2.76} \times 10^{6}$\xspace}
\newcommand{\NIIIHighDensityIntermediateValue}{$2.76^{+246.75}_{-2.76} \times 10^{6}$\xspace}
\newcommand{\NIIIHighDensityLow}{$n_e(\text{N\,\textsc{iii}}]) = 5.56^{+5.42}_{-2.79} \times 10^{2}$\xspace}
\newcommand{\NIIIHighDensityLowValue}{$5.56^{+5.42}_{-2.79} \times 10^{2}$\xspace}

\newcommand{\NIVMediumDensityBroadValue}{$> 4.63 \times 10^{5}$\xspace}

\newcommand{\NIVMediumDensityNarrowValue}{$> 9.26 \times 10^{5}$\xspace}

\newcommand{\NIVMediumDensityTotalValue}{$> 1.53 \times 10^{6}$\xspace}
\newcommand{\NIIIMediumDensityHigh}{$n_e(\text{N\,\textsc{iii}}]) > 4.54 \times 10^{9}$\xspace}
\newcommand{\NIIIMediumDensityHighValue}{$> 4.54 \times 10^{9}$\xspace}

\newcommand{\NIIIMediumDensityIntermediateValue}{$3.63^{+3.45}_{-2.98} \times 10^{8}$\xspace}
\newcommand{\NIIIMediumDensityLow}{$n_e(\text{N\,\textsc{iii}}]) = 3.34^{+3.02}_{-1.83} \times 10^{2}$\xspace}
\newcommand{\NIIIMediumDensityLowValue}{$3.34^{+3.02}_{-1.83} \times 10^{2}$\xspace}
\newcommand{\NIIIHighDensityTotal}{$n_e(\text{N\,\textsc{iii}}]) = 9.67^{+18.06}_{-5.64} \times 10^{9}$\xspace}
\newcommand{\NIIIHighDensityTotalValue}{$9.67^{+18.06}_{-5.64} \times 10^{9}$\xspace}

\newcommand{\NIVOneFourEightThreeNCrit}{$1.8 \times 10^{5}$\xspace}
\newcommand{\NIVOneFourEightSixNCrit}{$4.5 \times 10^{9}$\xspace}
\newcommand{\OIIIOneSixSixOneNCrit}{$4.1 \times 10^{10}$\xspace}
\newcommand{\OIIIOneSixSixSixNCrit}{$4.1 \times 10^{10}$\xspace}
\newcommand{\NIIIOneSevenFourSevenNCrit}{$1.2 \times 10^{9}$\xspace}
\newcommand{\NIIIOneSevenFourNineNCrit}{$1.1 \times 10^{10}$\xspace}
\newcommand{\NIIIOneSevenFiveZeroNCrit}{$6.6 \times 10^{9}$\xspace}
\newcommand{\NIIIOneSevenFiveTwoNCrit}{$1.2 \times 10^{9}$\xspace}
\newcommand{\NIIIOneSevenFiveFourNCrit}{$1.1 \times 10^{10}$\xspace}
\newcommand{\SiIIIOneEightEightThreeNCrit}{$5.4 \times 10^{4}$\xspace}
\newcommand{\SiIIIOneEightNineTwoNCrit}{$5.2 \times 10^{10}$\xspace}
\newcommand{\CIIIOneNineZeroSevenNCrit}{$9.6 \times 10^{4}$\xspace}
\newcommand{\CIIIOneNineZeroNineNCrit}{$1.2 \times 10^{9}$\xspace}
\newcommand{\OIIThreeSevenTwoSevenNCrit}{$1.1 \times 10^{4}$\xspace}
\newcommand{\OIIThreeSevenTwoNineNCrit}{$3.1 \times 10^{3}$\xspace}
\newcommand{\NeIIIThreeEightSixNineNCrit}{$1.0 \times 10^{7}$\xspace}
\newcommand{\OIIIFourThreeSixFourNCrit}{$2.4 \times 10^{7}$\xspace}
\newcommand{\OIIIFiveZeroZeroEightNCrit}{$6.9 \times 10^{5}$\xspace}

\providecommand{\flux}[1]{\csname flux@#1\endcsname}       
\providecommand{\fluxv}[1]{\csname fluxv@#1\endcsname}     
\providecommand{\fluxsnr}[1]{\csname fluxsnr@#1\endcsname} 
\providecommand{\fluxew}[1]{\csname fluxew@#1\endcsname}   
\providecommand{\fluxfwhm}[1]{\csname fluxfwhm@#1\endcsname} 
\expandafter\gdef\csname flux@hr4pxNIV1483\endcsname{$13.72^{+5.48}_{-3.32}$}
\expandafter\gdef\csname fluxv@hr4pxNIV1483\endcsname{13.72}
\expandafter\gdef\csname fluxsnr@hr4pxNIV1483\endcsname{3.1}
\expandafter\gdef\csname fluxew@hr4pxNIV1483\endcsname{1.5}
\expandafter\gdef\csname fluxfwhm@hr4pxNIV1483\endcsname{250}
\expandafter\gdef\csname flux@hr4pxNIV1486\endcsname{$80.07^{+8.90}_{-9.91}$}
\expandafter\gdef\csname fluxv@hr4pxNIV1486\endcsname{80.07}
\expandafter\gdef\csname fluxsnr@hr4pxNIV1486\endcsname{8.5}
\expandafter\gdef\csname fluxew@hr4pxNIV1486\endcsname{8.6}
\expandafter\gdef\csname fluxfwhm@hr4pxNIV1486\endcsname{250}
\expandafter\gdef\csname flux@hr4pxNIV1486broad\endcsname{$104.39^{+50.73}_{-44.18}$}
\expandafter\gdef\csname fluxv@hr4pxNIV1486broad\endcsname{104.39}
\expandafter\gdef\csname fluxsnr@hr4pxNIV1486broad\endcsname{2.2}
\expandafter\gdef\csname fluxew@hr4pxNIV1486broad\endcsname{11.2}
\expandafter\gdef\csname fluxfwhm@hr4pxNIV1486broad\endcsname{5308}
\expandafter\gdef\csname flux@hr4pxNIV1486total\endcsname{$184.47^{+48.37}_{-48.37}$}
\expandafter\gdef\csname fluxv@hr4pxNIV1486total\endcsname{184.47}
\expandafter\gdef\csname fluxsnr@hr4pxNIV1486total\endcsname{3.8}
\expandafter\gdef\csname fluxew@hr4pxNIV1486total\endcsname{19.8}
\expandafter\gdef\csname flux@hr4pxOIII1661\endcsname{$9.81^{+1.69}_{-1.72}$}
\expandafter\gdef\csname fluxv@hr4pxOIII1661\endcsname{9.81}
\expandafter\gdef\csname fluxsnr@hr4pxOIII1661\endcsname{5.8}
\expandafter\gdef\csname fluxew@hr4pxOIII1661\endcsname{1.2}
\expandafter\gdef\csname fluxfwhm@hr4pxOIII1661\endcsname{217}
\expandafter\gdef\csname flux@hr4pxAlII1670absorption\endcsname{$-18.76^{+5.97}_{-5.97}$}
\expandafter\gdef\csname fluxv@hr4pxAlII1670absorption\endcsname{-18.76}
\expandafter\gdef\csname fluxew@hr4pxAlII1670absorption\endcsname{2.4}
\expandafter\gdef\csname fluxfwhm@hr4pxAlII1670absorption\endcsname{217}
\expandafter\gdef\csname flux@hr4pxOIII1666\endcsname{$24.42^{+4.24}_{-4.24}$}
\expandafter\gdef\csname fluxv@hr4pxOIII1666\endcsname{24.42}
\expandafter\gdef\csname fluxsnr@hr4pxOIII1666\endcsname{5.8}
\expandafter\gdef\csname fluxew@hr4pxOIII1666\endcsname{3.1}
\expandafter\gdef\csname fluxfwhm@hr4pxOIII1666\endcsname{217}
\expandafter\gdef\csname flux@hr4pxNIII1749\endcsname{$19.94^{+4.09}_{-4.08}$}
\expandafter\gdef\csname fluxv@hr4pxNIII1749\endcsname{19.94}
\expandafter\gdef\csname fluxsnr@hr4pxNIII1749\endcsname{4.9}
\expandafter\gdef\csname fluxew@hr4pxNIII1749\endcsname{2.7}
\expandafter\gdef\csname fluxfwhm@hr4pxNIII1749\endcsname{213}
\expandafter\gdef\csname flux@hr4pxNIII1752\endcsname{$9.00^{+3.23}_{-2.40}$}
\expandafter\gdef\csname fluxv@hr4pxNIII1752\endcsname{9.00}
\expandafter\gdef\csname fluxsnr@hr4pxNIII1752\endcsname{3.2}
\expandafter\gdef\csname fluxew@hr4pxNIII1752\endcsname{1.2}
\expandafter\gdef\csname fluxfwhm@hr4pxNIII1752\endcsname{213}
\expandafter\gdef\csname flux@hr4pxNIII1754\endcsname{$6.79^{+2.19}_{-1.54}$}
\expandafter\gdef\csname fluxv@hr4pxNIII1754\endcsname{6.79}
\expandafter\gdef\csname fluxsnr@hr4pxNIII1754\endcsname{3.6}
\expandafter\gdef\csname fluxew@hr4pxNIII1754\endcsname{0.9}
\expandafter\gdef\csname fluxfwhm@hr4pxNIII1754\endcsname{213}
\expandafter\gdef\csname flux@hr4pxNIII1746\endcsname{$1.31^{+0.41}_{-0.41}$}
\expandafter\gdef\csname fluxv@hr4pxNIII1746\endcsname{1.31}
\expandafter\gdef\csname fluxsnr@hr4pxNIII1746\endcsname{3.2}
\expandafter\gdef\csname fluxew@hr4pxNIII1746\endcsname{0.2}
\expandafter\gdef\csname fluxfwhm@hr4pxNIII1746\endcsname{213}
\expandafter\gdef\csname flux@hr4pxNIII1748\endcsname{$6.47^{+1.78}_{-1.78}$}
\expandafter\gdef\csname fluxv@hr4pxNIII1748\endcsname{6.47}
\expandafter\gdef\csname fluxsnr@hr4pxNIII1748\endcsname{3.6}
\expandafter\gdef\csname fluxew@hr4pxNIII1748\endcsname{0.9}
\expandafter\gdef\csname fluxfwhm@hr4pxNIII1748\endcsname{213}
\expandafter\gdef\csname flux@hr4pxNIIItotal\endcsname{$43.50^{+5.61}_{-5.61}$}
\expandafter\gdef\csname fluxv@hr4pxNIIItotal\endcsname{43.50}
\expandafter\gdef\csname fluxsnr@hr4pxNIIItotal\endcsname{7.8}
\expandafter\gdef\csname fluxfwhm@hr4pxNIIItotal\endcsname{213}
\expandafter\gdef\csname flux@hr4pxSiIII1883\endcsname{$14.46^{+4.45}_{-3.70}$}
\expandafter\gdef\csname fluxv@hr4pxSiIII1883\endcsname{14.46}
\expandafter\gdef\csname fluxsnr@hr4pxSiIII1883\endcsname{3.5}
\expandafter\gdef\csname fluxew@hr4pxSiIII1883\endcsname{2.2}
\expandafter\gdef\csname fluxfwhm@hr4pxSiIII1883\endcsname{173}
\expandafter\gdef\csname flux@hr4pxSiIII1892\endcsname{$5.62^{+2.37}_{-1.55}$}
\expandafter\gdef\csname fluxv@hr4pxSiIII1892\endcsname{5.62}
\expandafter\gdef\csname fluxsnr@hr4pxSiIII1892\endcsname{2.9}
\expandafter\gdef\csname fluxew@hr4pxSiIII1892\endcsname{0.9}
\expandafter\gdef\csname fluxfwhm@hr4pxSiIII1892\endcsname{173}
\expandafter\gdef\csname flux@hr4pxCIII1906\endcsname{$39.35^{+3.19}_{-3.25}$}
\expandafter\gdef\csname fluxv@hr4pxCIII1906\endcsname{39.35}
\expandafter\gdef\csname fluxsnr@hr4pxCIII1906\endcsname{12.2}
\expandafter\gdef\csname fluxew@hr4pxCIII1906\endcsname{6.0}
\expandafter\gdef\csname fluxfwhm@hr4pxCIII1906\endcsname{203}
\expandafter\gdef\csname flux@hr4pxCIII1909\endcsname{$34.16^{+3.97}_{-3.85}$}
\expandafter\gdef\csname fluxv@hr4pxCIII1909\endcsname{34.16}
\expandafter\gdef\csname fluxsnr@hr4pxCIII1909\endcsname{8.7}
\expandafter\gdef\csname fluxew@hr4pxCIII1909\endcsname{5.3}
\expandafter\gdef\csname fluxfwhm@hr4pxCIII1909\endcsname{203}

\providecommand{\flux}[1]{\csname flux@#1\endcsname}       
\providecommand{\fluxv}[1]{\csname fluxv@#1\endcsname}     
\providecommand{\fluxsnr}[1]{\csname fluxsnr@#1\endcsname} 
\providecommand{\fluxew}[1]{\csname fluxew@#1\endcsname}   
\providecommand{\fluxfwhm}[1]{\csname fluxfwhm@#1\endcsname} 
\expandafter\gdef\csname flux@hr2pxNIV1483\endcsname{$4.82^{+1.36}_{-0.74}$}
\expandafter\gdef\csname fluxv@hr2pxNIV1483\endcsname{4.82}
\expandafter\gdef\csname fluxsnr@hr2pxNIV1483\endcsname{4.6}
\expandafter\gdef\csname fluxew@hr2pxNIV1483\endcsname{0.7}
\expandafter\gdef\csname fluxfwhm@hr2pxNIV1483\endcsname{247}
\expandafter\gdef\csname flux@hr2pxNIV1486\endcsname{$34.52^{+6.35}_{-7.32}$}
\expandafter\gdef\csname fluxv@hr2pxNIV1486\endcsname{34.52}
\expandafter\gdef\csname fluxsnr@hr2pxNIV1486\endcsname{5.1}
\expandafter\gdef\csname fluxew@hr2pxNIV1486\endcsname{4.8}
\expandafter\gdef\csname fluxfwhm@hr2pxNIV1486\endcsname{247}
\expandafter\gdef\csname flux@hr2pxNIV1486broad\endcsname{$33.76^{+7.53}_{-7.25}$}
\expandafter\gdef\csname fluxv@hr2pxNIV1486broad\endcsname{33.76}
\expandafter\gdef\csname fluxsnr@hr2pxNIV1486broad\endcsname{4.6}
\expandafter\gdef\csname fluxew@hr2pxNIV1486broad\endcsname{4.7}
\expandafter\gdef\csname fluxfwhm@hr2pxNIV1486broad\endcsname{849}
\expandafter\gdef\csname flux@hr2pxNIV1486total\endcsname{$68.29^{+10.07}_{-10.07}$}
\expandafter\gdef\csname fluxv@hr2pxNIV1486total\endcsname{68.29}
\expandafter\gdef\csname fluxsnr@hr2pxNIV1486total\endcsname{6.8}
\expandafter\gdef\csname fluxew@hr2pxNIV1486total\endcsname{9.5}
\expandafter\gdef\csname flux@hr2pxNIII1749\endcsname{$15.03^{+1.41}_{-1.38}$}
\expandafter\gdef\csname fluxv@hr2pxNIII1749\endcsname{15.03}
\expandafter\gdef\csname fluxsnr@hr2pxNIII1749\endcsname{10.8}
\expandafter\gdef\csname fluxew@hr2pxNIII1749\endcsname{3.0}
\expandafter\gdef\csname fluxfwhm@hr2pxNIII1749\endcsname{223}
\expandafter\gdef\csname flux@hr2pxNIII1752\endcsname{$8.94^{+1.25}_{-1.27}$}
\expandafter\gdef\csname fluxv@hr2pxNIII1752\endcsname{8.94}
\expandafter\gdef\csname fluxsnr@hr2pxNIII1752\endcsname{7.1}
\expandafter\gdef\csname fluxew@hr2pxNIII1752\endcsname{1.8}
\expandafter\gdef\csname fluxfwhm@hr2pxNIII1752\endcsname{223}
\expandafter\gdef\csname flux@hr2pxNIII1754\endcsname{$5.49^{+0.92}_{-0.93}$}
\expandafter\gdef\csname fluxv@hr2pxNIII1754\endcsname{5.49}
\expandafter\gdef\csname fluxsnr@hr2pxNIII1754\endcsname{5.9}
\expandafter\gdef\csname fluxew@hr2pxNIII1754\endcsname{1.1}
\expandafter\gdef\csname fluxfwhm@hr2pxNIII1754\endcsname{223}
\expandafter\gdef\csname flux@hr2pxNIII1746\endcsname{$1.31^{+0.18}_{-0.18}$}
\expandafter\gdef\csname fluxv@hr2pxNIII1746\endcsname{1.31}
\expandafter\gdef\csname fluxsnr@hr2pxNIII1746\endcsname{7.1}
\expandafter\gdef\csname fluxew@hr2pxNIII1746\endcsname{0.3}
\expandafter\gdef\csname fluxfwhm@hr2pxNIII1746\endcsname{223}
\expandafter\gdef\csname flux@hr2pxNIII1748\endcsname{$5.23^{+0.88}_{-0.88}$}
\expandafter\gdef\csname fluxv@hr2pxNIII1748\endcsname{5.23}
\expandafter\gdef\csname fluxsnr@hr2pxNIII1748\endcsname{5.9}
\expandafter\gdef\csname fluxew@hr2pxNIII1748\endcsname{1.0}
\expandafter\gdef\csname fluxfwhm@hr2pxNIII1748\endcsname{223}
\expandafter\gdef\csname flux@hr2pxNIIItotal\endcsname{$35.99^{+2.28}_{-2.28}$}
\expandafter\gdef\csname fluxv@hr2pxNIIItotal\endcsname{35.99}
\expandafter\gdef\csname fluxsnr@hr2pxNIIItotal\endcsname{15.8}
\expandafter\gdef\csname fluxfwhm@hr2pxNIIItotal\endcsname{223}

\providecommand{\flux}[1]{\csname flux@#1\endcsname}       
\providecommand{\fluxv}[1]{\csname fluxv@#1\endcsname}     
\providecommand{\fluxsnr}[1]{\csname fluxsnr@#1\endcsname} 
\providecommand{\fluxew}[1]{\csname fluxew@#1\endcsname}   
\providecommand{\fluxfwhm}[1]{\csname fluxfwhm@#1\endcsname} 
\expandafter\gdef\csname flux@hrOII3727\endcsname{$39.11^{+4.60}_{-4.61}$}
\expandafter\gdef\csname fluxv@hrOII3727\endcsname{39.11}
\expandafter\gdef\csname fluxsnr@hrOII3727\endcsname{8.5}
\expandafter\gdef\csname fluxew@hrOII3727\endcsname{29.3}
\expandafter\gdef\csname fluxfwhm@hrOII3727\endcsname{168}
\expandafter\gdef\csname flux@hrOII3729\endcsname{$37.88^{+4.85}_{-4.85}$}
\expandafter\gdef\csname fluxv@hrOII3729\endcsname{37.88}
\expandafter\gdef\csname fluxsnr@hrOII3729\endcsname{7.8}
\expandafter\gdef\csname fluxew@hrOII3729\endcsname{28.4}
\expandafter\gdef\csname fluxfwhm@hrOII3729\endcsname{168}
\expandafter\gdef\csname flux@hrHdelta\endcsname{$39.78^{+5.16}_{-5.30}$}
\expandafter\gdef\csname fluxv@hrHdelta\endcsname{39.78}
\expandafter\gdef\csname fluxsnr@hrHdelta\endcsname{7.6}
\expandafter\gdef\csname fluxew@hrHdelta\endcsname{27.2}
\expandafter\gdef\csname fluxfwhm@hrHdelta\endcsname{150}
\expandafter\gdef\csname flux@hrHepsilon\endcsname{$24.42^{+3.21}_{-3.21}$}
\expandafter\gdef\csname fluxv@hrHepsilon\endcsname{24.42}
\expandafter\gdef\csname fluxsnr@hrHepsilon\endcsname{7.6}
\expandafter\gdef\csname fluxew@hrHepsilon\endcsname{17.2}
\expandafter\gdef\csname fluxfwhm@hrHepsilon\endcsname{150}
\expandafter\gdef\csname flux@hrNeIII3869\endcsname{$56.43^{+5.81}_{-5.92}$}
\expandafter\gdef\csname fluxv@hrNeIII3869\endcsname{56.43}
\expandafter\gdef\csname fluxsnr@hrNeIII3869\endcsname{9.6}
\expandafter\gdef\csname fluxew@hrNeIII3869\endcsname{40.8}
\expandafter\gdef\csname fluxfwhm@hrNeIII3869\endcsname{160}
\expandafter\gdef\csname flux@hrNeIII3968\endcsname{$16.99^{+1.77}_{-1.77}$}
\expandafter\gdef\csname fluxv@hrNeIII3968\endcsname{16.99}
\expandafter\gdef\csname fluxsnr@hrNeIII3968\endcsname{9.6}
\expandafter\gdef\csname fluxew@hrNeIII3968\endcsname{12.0}
\expandafter\gdef\csname fluxfwhm@hrNeIII3968\endcsname{160}
\expandafter\gdef\csname flux@hrHeI3889\endcsname{$13.35^{+4.63}_{-3.93}$}
\expandafter\gdef\csname fluxv@hrHeI3889\endcsname{13.35}
\expandafter\gdef\csname fluxsnr@hrHeI3889\endcsname{3.1}
\expandafter\gdef\csname fluxew@hrHeI3889\endcsname{9.6}
\expandafter\gdef\csname fluxfwhm@hrHeI3889\endcsname{136}
\expandafter\gdef\csname flux@hrHgamma\endcsname{$49.53^{+6.41}_{-6.73}$}
\expandafter\gdef\csname fluxv@hrHgamma\endcsname{49.53}
\expandafter\gdef\csname fluxsnr@hrHgamma\endcsname{7.5}
\expandafter\gdef\csname fluxew@hrHgamma\endcsname{32.1}
\expandafter\gdef\csname fluxfwhm@hrHgamma\endcsname{140}
\expandafter\gdef\csname flux@hrOIII4364\endcsname{$6.49^{+5.36}_{-4.26}$}
\expandafter\gdef\csname fluxv@hrOIII4364\endcsname{6.49}
\expandafter\gdef\csname fluxsnr@hrOIII4364\endcsname{1.3}
\expandafter\gdef\csname fluxew@hrOIII4364\endcsname{4.2}
\expandafter\gdef\csname fluxfwhm@hrOIII4364\endcsname{97}
\expandafter\gdef\csname flux@hrHgamma4364win\endcsname{$49.31^{+6.68}_{-6.86}$}
\expandafter\gdef\csname fluxv@hrHgamma4364win\endcsname{49.31}
\expandafter\gdef\csname fluxsnr@hrHgamma4364win\endcsname{7.3}
\expandafter\gdef\csname fluxew@hrHgamma4364win\endcsname{32.0}
\expandafter\gdef\csname fluxfwhm@hrHgamma4364win\endcsname{139}

\providecommand{\flux}[1]{\csname flux@#1\endcsname}       
\providecommand{\fluxv}[1]{\csname fluxv@#1\endcsname}     
\providecommand{\fluxsnr}[1]{\csname fluxsnr@#1\endcsname} 
\providecommand{\fluxew}[1]{\csname fluxew@#1\endcsname}   
\providecommand{\fluxfwhm}[1]{\csname fluxfwhm@#1\endcsname} 
\expandafter\gdef\csname flux@mrOII3727\endcsname{$63.58^{+3.37}_{-3.40}$}
\expandafter\gdef\csname fluxv@mrOII3727\endcsname{63.58}
\expandafter\gdef\csname fluxsnr@mrOII3727\endcsname{18.8}
\expandafter\gdef\csname fluxew@mrOII3727\endcsname{33.0}
\expandafter\gdef\csname fluxfwhm@mrOII3727\endcsname{330}
\expandafter\gdef\csname flux@mrOII3729\endcsname{$38.46^{+2.72}_{-2.41}$}
\expandafter\gdef\csname fluxv@mrOII3729\endcsname{38.46}
\expandafter\gdef\csname fluxsnr@mrOII3729\endcsname{15.0}
\expandafter\gdef\csname fluxew@mrOII3729\endcsname{20.0}
\expandafter\gdef\csname fluxfwhm@mrOII3729\endcsname{330}
\expandafter\gdef\csname flux@mrNeIII3869\endcsname{$118.65^{+4.10}_{-4.11}$}
\expandafter\gdef\csname fluxv@mrNeIII3869\endcsname{118.65}
\expandafter\gdef\csname fluxsnr@mrNeIII3869\endcsname{28.9}
\expandafter\gdef\csname fluxew@mrNeIII3869\endcsname{69.4}
\expandafter\gdef\csname fluxfwhm@mrNeIII3869\endcsname{382}
\expandafter\gdef\csname flux@mrNeIII3968\endcsname{$35.71^{+1.24}_{-1.24}$}
\expandafter\gdef\csname fluxv@mrNeIII3968\endcsname{35.71}
\expandafter\gdef\csname fluxsnr@mrNeIII3968\endcsname{28.9}
\expandafter\gdef\csname fluxew@mrNeIII3968\endcsname{22.9}
\expandafter\gdef\csname fluxfwhm@mrNeIII3968\endcsname{382}
\expandafter\gdef\csname flux@mrOIII4364\endcsname{$27.60^{+5.49}_{-5.47}$}
\expandafter\gdef\csname fluxv@mrOIII4364\endcsname{27.60}
\expandafter\gdef\csname fluxsnr@mrOIII4364\endcsname{5.0}
\expandafter\gdef\csname fluxew@mrOIII4364\endcsname{29.0}
\expandafter\gdef\csname fluxfwhm@mrOIII4364\endcsname{363}
\expandafter\gdef\csname flux@mrHgamma4364win\endcsname{$121.23^{+6.02}_{-5.91}$}
\expandafter\gdef\csname fluxv@mrHgamma4364win\endcsname{121.23}
\expandafter\gdef\csname fluxsnr@mrHgamma4364win\endcsname{20.3}
\expandafter\gdef\csname fluxew@mrHgamma4364win\endcsname{122.8}
\expandafter\gdef\csname fluxfwhm@mrHgamma4364win\endcsname{397}
\expandafter\gdef\csname flux@mrHgamma\endcsname{$121.66^{+5.91}_{-5.95}$}
\expandafter\gdef\csname fluxv@mrHgamma\endcsname{121.66}
\expandafter\gdef\csname fluxsnr@mrHgamma\endcsname{20.5}
\expandafter\gdef\csname fluxew@mrHgamma\endcsname{123.2}
\expandafter\gdef\csname fluxfwhm@mrHgamma\endcsname{399}
\expandafter\gdef\csname flux@mrHdelta\endcsname{$74.14^{+4.63}_{-4.54}$}
\expandafter\gdef\csname fluxv@mrHdelta\endcsname{74.14}
\expandafter\gdef\csname fluxsnr@mrHdelta\endcsname{16.2}
\expandafter\gdef\csname fluxew@mrHdelta\endcsname{54.8}
\expandafter\gdef\csname fluxfwhm@mrHdelta\endcsname{391}
\expandafter\gdef\csname flux@mrHepsilon\endcsname{$45.52^{+2.82}_{-2.82}$}
\expandafter\gdef\csname fluxv@mrHepsilon\endcsname{45.52}
\expandafter\gdef\csname fluxsnr@mrHepsilon\endcsname{16.2}
\expandafter\gdef\csname fluxew@mrHepsilon\endcsname{29.3}
\expandafter\gdef\csname fluxfwhm@mrHepsilon\endcsname{391}

\providecommand{\flux}[1]{\csname flux@#1\endcsname}       
\providecommand{\fluxv}[1]{\csname fluxv@#1\endcsname}     
\providecommand{\fluxsnr}[1]{\csname fluxsnr@#1\endcsname} 
\providecommand{\fluxew}[1]{\csname fluxew@#1\endcsname}   
\providecommand{\fluxfwhm}[1]{\csname fluxfwhm@#1\endcsname} 
\expandafter\gdef\csname flux@mrNIV1483\endcsname{$8.53^{+2.04}_{-1.33}$}
\expandafter\gdef\csname fluxv@mrNIV1483\endcsname{8.53}
\expandafter\gdef\csname fluxsnr@mrNIV1483\endcsname{5.1}
\expandafter\gdef\csname fluxew@mrNIV1483\endcsname{0.5}
\expandafter\gdef\csname fluxfwhm@mrNIV1483\endcsname{438}
\expandafter\gdef\csname flux@mrNIV1486\endcsname{$108.01^{+4.09}_{-4.12}$}
\expandafter\gdef\csname fluxv@mrNIV1486\endcsname{108.01}
\expandafter\gdef\csname fluxsnr@mrNIV1486\endcsname{26.3}
\expandafter\gdef\csname fluxew@mrNIV1486\endcsname{5.9}
\expandafter\gdef\csname fluxfwhm@mrNIV1486\endcsname{438}
\expandafter\gdef\csname flux@mrNIV1486broad\endcsname{$68.36^{+15.18}_{-13.48}$}
\expandafter\gdef\csname fluxv@mrNIV1486broad\endcsname{68.36}
\expandafter\gdef\csname fluxsnr@mrNIV1486broad\endcsname{4.8}
\expandafter\gdef\csname fluxew@mrNIV1486broad\endcsname{3.7}
\expandafter\gdef\csname fluxfwhm@mrNIV1486broad\endcsname{6511}
\expandafter\gdef\csname flux@mrNIV1486total\endcsname{$176.37^{+14.91}_{-14.91}$}
\expandafter\gdef\csname fluxv@mrNIV1486total\endcsname{176.37}
\expandafter\gdef\csname fluxsnr@mrNIV1486total\endcsname{11.8}
\expandafter\gdef\csname fluxew@mrNIV1486total\endcsname{9.6}
\expandafter\gdef\csname flux@mrOIII1661\endcsname{$18.86^{+3.76}_{-2.77}$}
\expandafter\gdef\csname fluxv@mrOIII1661\endcsname{18.86}
\expandafter\gdef\csname fluxsnr@mrOIII1661\endcsname{5.8}
\expandafter\gdef\csname fluxew@mrOIII1661\endcsname{1.3}
\expandafter\gdef\csname fluxfwhm@mrOIII1661\endcsname{585}
\expandafter\gdef\csname flux@mrAlII1670absorption\endcsname{$-23.04^{+9.92}_{-9.92}$}
\expandafter\gdef\csname fluxv@mrAlII1670absorption\endcsname{-23.04}
\expandafter\gdef\csname fluxew@mrAlII1670absorption\endcsname{1.7}
\expandafter\gdef\csname fluxfwhm@mrAlII1670absorption\endcsname{897}
\expandafter\gdef\csname flux@mrOIII1666\endcsname{$46.96^{+8.14}_{-8.14}$}
\expandafter\gdef\csname fluxv@mrOIII1666\endcsname{46.96}
\expandafter\gdef\csname fluxsnr@mrOIII1666\endcsname{5.8}
\expandafter\gdef\csname fluxew@mrOIII1666\endcsname{3.4}
\expandafter\gdef\csname fluxfwhm@mrOIII1666\endcsname{585}
\expandafter\gdef\csname flux@mrNIII1749\endcsname{$35.38^{+3.67}_{-3.59}$}
\expandafter\gdef\csname fluxv@mrNIII1749\endcsname{35.38}
\expandafter\gdef\csname fluxsnr@mrNIII1749\endcsname{9.7}
\expandafter\gdef\csname fluxew@mrNIII1749\endcsname{2.8}
\expandafter\gdef\csname fluxfwhm@mrNIII1749\endcsname{465}
\expandafter\gdef\csname flux@mrNIII1752\endcsname{$16.52^{+2.27}_{-1.82}$}
\expandafter\gdef\csname fluxv@mrNIII1752\endcsname{16.52}
\expandafter\gdef\csname fluxsnr@mrNIII1752\endcsname{8.1}
\expandafter\gdef\csname fluxew@mrNIII1752\endcsname{1.3}
\expandafter\gdef\csname fluxfwhm@mrNIII1752\endcsname{465}
\expandafter\gdef\csname flux@mrNIII1754\endcsname{$20.30^{+2.50}_{-2.43}$}
\expandafter\gdef\csname fluxv@mrNIII1754\endcsname{20.30}
\expandafter\gdef\csname fluxsnr@mrNIII1754\endcsname{8.2}
\expandafter\gdef\csname fluxew@mrNIII1754\endcsname{1.6}
\expandafter\gdef\csname fluxfwhm@mrNIII1754\endcsname{465}
\expandafter\gdef\csname flux@mrNIII1746\endcsname{$2.41^{+0.30}_{-0.30}$}
\expandafter\gdef\csname fluxv@mrNIII1746\endcsname{2.41}
\expandafter\gdef\csname fluxsnr@mrNIII1746\endcsname{8.1}
\expandafter\gdef\csname fluxew@mrNIII1746\endcsname{0.2}
\expandafter\gdef\csname fluxfwhm@mrNIII1746\endcsname{465}
\expandafter\gdef\csname flux@mrNIII1748\endcsname{$19.34^{+2.35}_{-2.35}$}
\expandafter\gdef\csname fluxv@mrNIII1748\endcsname{19.34}
\expandafter\gdef\csname fluxsnr@mrNIII1748\endcsname{8.2}
\expandafter\gdef\csname fluxew@mrNIII1748\endcsname{1.6}
\expandafter\gdef\csname fluxfwhm@mrNIII1748\endcsname{465}
\expandafter\gdef\csname flux@mrNIIItotal\endcsname{$93.94^{+5.39}_{-5.39}$}
\expandafter\gdef\csname fluxv@mrNIIItotal\endcsname{93.94}
\expandafter\gdef\csname fluxsnr@mrNIIItotal\endcsname{17.4}
\expandafter\gdef\csname fluxfwhm@mrNIIItotal\endcsname{465}
\expandafter\gdef\csname flux@mrSiIII1883\endcsname{$11.12^{+2.19}_{-1.95}$}
\expandafter\gdef\csname fluxv@mrSiIII1883\endcsname{11.12}
\expandafter\gdef\csname fluxsnr@mrSiIII1883\endcsname{5.4}
\expandafter\gdef\csname fluxew@mrSiIII1883\endcsname{1.1}
\expandafter\gdef\csname fluxfwhm@mrSiIII1883\endcsname{393}
\expandafter\gdef\csname flux@mrSiIII1892\endcsname{$13.42^{+2.71}_{-2.58}$}
\expandafter\gdef\csname fluxv@mrSiIII1892\endcsname{13.42}
\expandafter\gdef\csname fluxsnr@mrSiIII1892\endcsname{5.1}
\expandafter\gdef\csname fluxew@mrSiIII1892\endcsname{1.3}
\expandafter\gdef\csname fluxfwhm@mrSiIII1892\endcsname{393}
\expandafter\gdef\csname flux@mrCIII1906\endcsname{$58.07^{+3.50}_{-3.32}$}
\expandafter\gdef\csname fluxv@mrCIII1906\endcsname{58.07}
\expandafter\gdef\csname fluxsnr@mrCIII1906\endcsname{17.0}
\expandafter\gdef\csname fluxew@mrCIII1906\endcsname{5.7}
\expandafter\gdef\csname fluxfwhm@mrCIII1906\endcsname{443}
\expandafter\gdef\csname flux@mrCIII1909\endcsname{$49.64^{+3.67}_{-3.51}$}
\expandafter\gdef\csname fluxv@mrCIII1909\endcsname{49.64}
\expandafter\gdef\csname fluxsnr@mrCIII1909\endcsname{13.8}
\expandafter\gdef\csname fluxew@mrCIII1909\endcsname{4.9}
\expandafter\gdef\csname fluxfwhm@mrCIII1909\endcsname{443}

\providecommand{\flux}[1]{\csname flux@#1\endcsname}       
\providecommand{\fluxv}[1]{\csname fluxv@#1\endcsname}     
\providecommand{\fluxsnr}[1]{\csname fluxsnr@#1\endcsname} 
\providecommand{\fluxew}[1]{\csname fluxew@#1\endcsname}   
\providecommand{\fluxfwhm}[1]{\csname fluxfwhm@#1\endcsname} 
\expandafter\gdef\csname flux@AN1NIV1483\endcsname{$1.65^{+0.32}_{-0.19}$}
\expandafter\gdef\csname fluxv@AN1NIV1483\endcsname{1.65}
\expandafter\gdef\csname fluxsnr@AN1NIV1483\endcsname{6.4}
\expandafter\gdef\csname fluxew@AN1NIV1483\endcsname{0.6}
\expandafter\gdef\csname fluxfwhm@AN1NIV1483\endcsname{248}
\expandafter\gdef\csname flux@AN1NIV1486\endcsname{$12.24^{+2.08}_{-2.55}$}
\expandafter\gdef\csname fluxv@AN1NIV1486\endcsname{12.24}
\expandafter\gdef\csname fluxsnr@AN1NIV1486\endcsname{5.3}
\expandafter\gdef\csname fluxew@AN1NIV1486\endcsname{4.5}
\expandafter\gdef\csname fluxfwhm@AN1NIV1486\endcsname{248}
\expandafter\gdef\csname flux@AN1NIV1486broad\endcsname{$12.09^{+2.35}_{-2.41}$}
\expandafter\gdef\csname fluxv@AN1NIV1486broad\endcsname{12.09}
\expandafter\gdef\csname fluxsnr@AN1NIV1486broad\endcsname{5.1}
\expandafter\gdef\csname fluxew@AN1NIV1486broad\endcsname{4.4}
\expandafter\gdef\csname fluxfwhm@AN1NIV1486broad\endcsname{871}
\expandafter\gdef\csname flux@AN1NIV1486total\endcsname{$24.33^{+3.32}_{-3.32}$}
\expandafter\gdef\csname fluxv@AN1NIV1486total\endcsname{24.33}
\expandafter\gdef\csname fluxsnr@AN1NIV1486total\endcsname{7.3}
\expandafter\gdef\csname fluxew@AN1NIV1486total\endcsname{8.9}
\expandafter\gdef\csname flux@AN1CIV1550\endcsname{$27.66^{+5.74}_{-2.30}$}
\expandafter\gdef\csname fluxv@AN1CIV1550\endcsname{27.66}
\expandafter\gdef\csname fluxsnr@AN1CIV1550\endcsname{6.9}
\expandafter\gdef\csname fluxew@AN1CIV1550\endcsname{11.2}
\expandafter\gdef\csname fluxfwhm@AN1CIV1550\endcsname{629}
\expandafter\gdef\csname flux@AN1CIV1548absorption\endcsname{$-21.69^{+4.06}_{-4.06}$}
\expandafter\gdef\csname fluxv@AN1CIV1548absorption\endcsname{-21.69}
\expandafter\gdef\csname fluxew@AN1CIV1548absorption\endcsname{8.8}
\expandafter\gdef\csname fluxfwhm@AN1CIV1548absorption\endcsname{751}
\expandafter\gdef\csname flux@AN1HeII1640\endcsname{$2.85^{+0.58}_{-0.54}$}
\expandafter\gdef\csname fluxv@AN1HeII1640\endcsname{2.85}
\expandafter\gdef\csname fluxsnr@AN1HeII1640\endcsname{5.1}
\expandafter\gdef\csname fluxew@AN1HeII1640\endcsname{1.3}
\expandafter\gdef\csname fluxfwhm@AN1HeII1640\endcsname{176}
\expandafter\gdef\csname flux@AN1HeII1640broad\endcsname{$21.84^{+4.45}_{-4.26}$}
\expandafter\gdef\csname fluxv@AN1HeII1640broad\endcsname{21.84}
\expandafter\gdef\csname fluxsnr@AN1HeII1640broad\endcsname{5.0}
\expandafter\gdef\csname fluxew@AN1HeII1640broad\endcsname{10.1}
\expandafter\gdef\csname fluxfwhm@AN1HeII1640broad\endcsname{8234}
\expandafter\gdef\csname flux@AN1HeII1640total\endcsname{$24.69^{+4.39}_{-4.39}$}
\expandafter\gdef\csname fluxv@AN1HeII1640total\endcsname{24.69}
\expandafter\gdef\csname fluxsnr@AN1HeII1640total\endcsname{5.6}
\expandafter\gdef\csname fluxew@AN1HeII1640total\endcsname{11.4}
\expandafter\gdef\csname flux@AN1OIII1661\endcsname{$1.59^{+0.19}_{-0.18}$}
\expandafter\gdef\csname fluxv@AN1OIII1661\endcsname{1.59}
\expandafter\gdef\csname fluxsnr@AN1OIII1661\endcsname{8.5}
\expandafter\gdef\csname fluxew@AN1OIII1661\endcsname{0.8}
\expandafter\gdef\csname fluxfwhm@AN1OIII1661\endcsname{228}
\expandafter\gdef\csname flux@AN1AlII1670absorption\endcsname{$-0.83^{+0.74}_{-0.74}$}
\expandafter\gdef\csname fluxv@AN1AlII1670absorption\endcsname{-0.83}
\expandafter\gdef\csname fluxew@AN1AlII1670absorption\endcsname{0.4}
\expandafter\gdef\csname fluxfwhm@AN1AlII1670absorption\endcsname{461}
\expandafter\gdef\csname flux@AN1OIII1666\endcsname{$3.95^{+0.47}_{-0.47}$}
\expandafter\gdef\csname fluxv@AN1OIII1666\endcsname{3.95}
\expandafter\gdef\csname fluxsnr@AN1OIII1666\endcsname{8.5}
\expandafter\gdef\csname fluxew@AN1OIII1666\endcsname{1.9}
\expandafter\gdef\csname fluxfwhm@AN1OIII1666\endcsname{228}
\expandafter\gdef\csname flux@AN1NIII1749\endcsname{$5.74^{+0.47}_{-0.46}$}
\expandafter\gdef\csname fluxv@AN1NIII1749\endcsname{5.74}
\expandafter\gdef\csname fluxsnr@AN1NIII1749\endcsname{12.3}
\expandafter\gdef\csname fluxew@AN1NIII1749\endcsname{3.1}
\expandafter\gdef\csname fluxfwhm@AN1NIII1749\endcsname{225}
\expandafter\gdef\csname flux@AN1NIII1752\endcsname{$3.82^{+0.42}_{-0.42}$}
\expandafter\gdef\csname fluxv@AN1NIII1752\endcsname{3.82}
\expandafter\gdef\csname fluxsnr@AN1NIII1752\endcsname{9.0}
\expandafter\gdef\csname fluxew@AN1NIII1752\endcsname{2.0}
\expandafter\gdef\csname fluxfwhm@AN1NIII1752\endcsname{225}
\expandafter\gdef\csname flux@AN1NIII1754\endcsname{$2.19^{+0.31}_{-0.33}$}
\expandafter\gdef\csname fluxv@AN1NIII1754\endcsname{2.19}
\expandafter\gdef\csname fluxsnr@AN1NIII1754\endcsname{6.8}
\expandafter\gdef\csname fluxew@AN1NIII1754\endcsname{1.2}
\expandafter\gdef\csname fluxfwhm@AN1NIII1754\endcsname{225}
\expandafter\gdef\csname flux@AN1NIII1746\endcsname{$0.56^{+0.06}_{-0.06}$}
\expandafter\gdef\csname fluxv@AN1NIII1746\endcsname{0.56}
\expandafter\gdef\csname fluxsnr@AN1NIII1746\endcsname{9.0}
\expandafter\gdef\csname fluxew@AN1NIII1746\endcsname{0.3}
\expandafter\gdef\csname fluxfwhm@AN1NIII1746\endcsname{225}
\expandafter\gdef\csname flux@AN1NIII1748\endcsname{$2.09^{+0.31}_{-0.31}$}
\expandafter\gdef\csname fluxv@AN1NIII1748\endcsname{2.09}
\expandafter\gdef\csname fluxsnr@AN1NIII1748\endcsname{6.8}
\expandafter\gdef\csname fluxew@AN1NIII1748\endcsname{1.1}
\expandafter\gdef\csname fluxfwhm@AN1NIII1748\endcsname{225}
\expandafter\gdef\csname flux@AN1NIIItotal\endcsname{$14.38^{+0.77}_{-0.77}$}
\expandafter\gdef\csname fluxv@AN1NIIItotal\endcsname{14.38}
\expandafter\gdef\csname fluxsnr@AN1NIIItotal\endcsname{18.6}
\expandafter\gdef\csname fluxfwhm@AN1NIIItotal\endcsname{225}
\expandafter\gdef\csname flux@AN1SiIII1883\endcsname{$1.48^{+0.38}_{-0.36}$}
\expandafter\gdef\csname fluxv@AN1SiIII1883\endcsname{1.48}
\expandafter\gdef\csname fluxsnr@AN1SiIII1883\endcsname{4.0}
\expandafter\gdef\csname fluxew@AN1SiIII1883\endcsname{0.9}
\expandafter\gdef\csname fluxfwhm@AN1SiIII1883\endcsname{195}
\expandafter\gdef\csname flux@AN1SiIII1892\endcsname{$1.47^{+0.34}_{-0.33}$}
\expandafter\gdef\csname fluxv@AN1SiIII1892\endcsname{1.47}
\expandafter\gdef\csname fluxsnr@AN1SiIII1892\endcsname{4.3}
\expandafter\gdef\csname fluxew@AN1SiIII1892\endcsname{0.9}
\expandafter\gdef\csname fluxfwhm@AN1SiIII1892\endcsname{195}
\expandafter\gdef\csname flux@AN1CIII1906\endcsname{$7.35^{+0.36}_{-0.35}$}
\expandafter\gdef\csname fluxv@AN1CIII1906\endcsname{7.35}
\expandafter\gdef\csname fluxsnr@AN1CIII1906\endcsname{20.7}
\expandafter\gdef\csname fluxew@AN1CIII1906\endcsname{4.8}
\expandafter\gdef\csname fluxfwhm@AN1CIII1906\endcsname{206}
\expandafter\gdef\csname flux@AN1CIII1909\endcsname{$5.76^{+0.47}_{-0.46}$}
\expandafter\gdef\csname fluxv@AN1CIII1909\endcsname{5.76}
\expandafter\gdef\csname fluxsnr@AN1CIII1909\endcsname{12.3}
\expandafter\gdef\csname fluxew@AN1CIII1909\endcsname{3.8}
\expandafter\gdef\csname fluxfwhm@AN1CIII1909\endcsname{206}

\providecommand{\flux}[1]{\csname flux@#1\endcsname}       
\providecommand{\fluxv}[1]{\csname fluxv@#1\endcsname}     
\providecommand{\fluxsnr}[1]{\csname fluxsnr@#1\endcsname} 
\providecommand{\fluxew}[1]{\csname fluxew@#1\endcsname}   
\providecommand{\fluxfwhm}[1]{\csname fluxfwhm@#1\endcsname} 
\expandafter\gdef\csname flux@AN2NIV1483\endcsname{$3.22^{+1.10}_{-0.60}$}
\expandafter\gdef\csname fluxv@AN2NIV1483\endcsname{3.22}
\expandafter\gdef\csname fluxsnr@AN2NIV1483\endcsname{3.8}
\expandafter\gdef\csname fluxew@AN2NIV1483\endcsname{0.7}
\expandafter\gdef\csname fluxfwhm@AN2NIV1483\endcsname{245}
\expandafter\gdef\csname flux@AN2NIV1486\endcsname{$22.80^{+4.39}_{-5.38}$}
\expandafter\gdef\csname fluxv@AN2NIV1486\endcsname{22.80}
\expandafter\gdef\csname fluxsnr@AN2NIV1486\endcsname{4.7}
\expandafter\gdef\csname fluxew@AN2NIV1486\endcsname{5.2}
\expandafter\gdef\csname fluxfwhm@AN2NIV1486\endcsname{245}
\expandafter\gdef\csname flux@AN2NIV1486broad\endcsname{$23.22^{+5.52}_{-5.82}$}
\expandafter\gdef\csname fluxv@AN2NIV1486broad\endcsname{23.22}
\expandafter\gdef\csname fluxsnr@AN2NIV1486broad\endcsname{4.1}
\expandafter\gdef\csname fluxew@AN2NIV1486broad\endcsname{5.3}
\expandafter\gdef\csname fluxfwhm@AN2NIV1486broad\endcsname{906}
\expandafter\gdef\csname flux@AN2NIV1486total\endcsname{$46.01^{+7.48}_{-7.48}$}
\expandafter\gdef\csname fluxv@AN2NIV1486total\endcsname{46.01}
\expandafter\gdef\csname fluxsnr@AN2NIV1486total\endcsname{6.1}
\expandafter\gdef\csname fluxew@AN2NIV1486total\endcsname{10.4}
\expandafter\gdef\csname flux@AN2CIV1550\endcsname{$66.42^{+25.90}_{-12.70}$}
\expandafter\gdef\csname fluxv@AN2CIV1550\endcsname{66.42}
\expandafter\gdef\csname fluxsnr@AN2CIV1550\endcsname{3.4}
\expandafter\gdef\csname fluxew@AN2CIV1550\endcsname{16.4}
\expandafter\gdef\csname fluxfwhm@AN2CIV1550\endcsname{630}
\expandafter\gdef\csname flux@AN2CIV1548absorption\endcsname{$-52.35^{+18.44}_{-18.44}$}
\expandafter\gdef\csname fluxv@AN2CIV1548absorption\endcsname{-52.35}
\expandafter\gdef\csname fluxew@AN2CIV1548absorption\endcsname{13.0}
\expandafter\gdef\csname fluxfwhm@AN2CIV1548absorption\endcsname{652}
\expandafter\gdef\csname flux@AN2HeII1640\endcsname{$4.84^{+1.15}_{-1.01}$}
\expandafter\gdef\csname fluxv@AN2HeII1640\endcsname{4.84}
\expandafter\gdef\csname fluxsnr@AN2HeII1640\endcsname{4.5}
\expandafter\gdef\csname fluxew@AN2HeII1640\endcsname{1.3}
\expandafter\gdef\csname fluxfwhm@AN2HeII1640\endcsname{175}
\expandafter\gdef\csname flux@AN2HeII1640broad\endcsname{$48.06^{+8.47}_{-8.91}$}
\expandafter\gdef\csname fluxv@AN2HeII1640broad\endcsname{48.06}
\expandafter\gdef\csname fluxsnr@AN2HeII1640broad\endcsname{5.5}
\expandafter\gdef\csname fluxew@AN2HeII1640broad\endcsname{13.4}
\expandafter\gdef\csname fluxfwhm@AN2HeII1640broad\endcsname{9139}
\expandafter\gdef\csname flux@AN2HeII1640total\endcsname{$52.89^{+8.76}_{-8.76}$}
\expandafter\gdef\csname fluxv@AN2HeII1640total\endcsname{52.89}
\expandafter\gdef\csname fluxsnr@AN2HeII1640total\endcsname{6.0}
\expandafter\gdef\csname fluxew@AN2HeII1640total\endcsname{14.7}
\expandafter\gdef\csname flux@AN2OIII1661\endcsname{$3.55^{+0.40}_{-0.41}$}
\expandafter\gdef\csname fluxv@AN2OIII1661\endcsname{3.55}
\expandafter\gdef\csname fluxsnr@AN2OIII1661\endcsname{8.8}
\expandafter\gdef\csname fluxew@AN2OIII1661\endcsname{1.0}
\expandafter\gdef\csname fluxfwhm@AN2OIII1661\endcsname{225}
\expandafter\gdef\csname flux@AN2AlII1670absorption\endcsname{$-4.16^{+1.44}_{-1.44}$}
\expandafter\gdef\csname fluxv@AN2AlII1670absorption\endcsname{-4.16}
\expandafter\gdef\csname fluxew@AN2AlII1670absorption\endcsname{1.2}
\expandafter\gdef\csname fluxfwhm@AN2AlII1670absorption\endcsname{216}
\expandafter\gdef\csname flux@AN2OIII1666\endcsname{$8.85^{+1.01}_{-1.01}$}
\expandafter\gdef\csname fluxv@AN2OIII1666\endcsname{8.85}
\expandafter\gdef\csname fluxsnr@AN2OIII1666\endcsname{8.8}
\expandafter\gdef\csname fluxew@AN2OIII1666\endcsname{2.5}
\expandafter\gdef\csname fluxfwhm@AN2OIII1666\endcsname{225}
\expandafter\gdef\csname flux@AN2NIII1749\endcsname{$9.20^{+1.00}_{-0.99}$}
\expandafter\gdef\csname fluxv@AN2NIII1749\endcsname{9.20}
\expandafter\gdef\csname fluxsnr@AN2NIII1749\endcsname{9.2}
\expandafter\gdef\csname fluxew@AN2NIII1749\endcsname{2.9}
\expandafter\gdef\csname fluxfwhm@AN2NIII1749\endcsname{222}
\expandafter\gdef\csname flux@AN2NIII1752\endcsname{$5.24^{+0.84}_{-0.88}$}
\expandafter\gdef\csname fluxv@AN2NIII1752\endcsname{5.24}
\expandafter\gdef\csname fluxsnr@AN2NIII1752\endcsname{6.1}
\expandafter\gdef\csname fluxew@AN2NIII1752\endcsname{1.7}
\expandafter\gdef\csname fluxfwhm@AN2NIII1752\endcsname{222}
\expandafter\gdef\csname flux@AN2NIII1754\endcsname{$3.43^{+0.65}_{-0.60}$}
\expandafter\gdef\csname fluxv@AN2NIII1754\endcsname{3.43}
\expandafter\gdef\csname fluxsnr@AN2NIII1754\endcsname{5.5}
\expandafter\gdef\csname fluxew@AN2NIII1754\endcsname{1.1}
\expandafter\gdef\csname fluxfwhm@AN2NIII1754\endcsname{222}
\expandafter\gdef\csname flux@AN2NIII1746\endcsname{$0.77^{+0.13}_{-0.13}$}
\expandafter\gdef\csname fluxv@AN2NIII1746\endcsname{0.77}
\expandafter\gdef\csname fluxsnr@AN2NIII1746\endcsname{6.1}
\expandafter\gdef\csname fluxew@AN2NIII1746\endcsname{0.2}
\expandafter\gdef\csname fluxfwhm@AN2NIII1746\endcsname{222}
\expandafter\gdef\csname flux@AN2NIII1748\endcsname{$3.27^{+0.59}_{-0.59}$}
\expandafter\gdef\csname fluxv@AN2NIII1748\endcsname{3.27}
\expandafter\gdef\csname fluxsnr@AN2NIII1748\endcsname{5.5}
\expandafter\gdef\csname fluxew@AN2NIII1748\endcsname{1.0}
\expandafter\gdef\csname fluxfwhm@AN2NIII1748\endcsname{222}
\expandafter\gdef\csname flux@AN2NIIItotal\endcsname{$21.91^{+1.58}_{-1.58}$}
\expandafter\gdef\csname fluxv@AN2NIIItotal\endcsname{21.91}
\expandafter\gdef\csname fluxsnr@AN2NIIItotal\endcsname{13.9}
\expandafter\gdef\csname fluxfwhm@AN2NIIItotal\endcsname{222}
\expandafter\gdef\csname flux@AN2SiIII1883\endcsname{$4.23^{+1.25}_{-1.12}$}
\expandafter\gdef\csname fluxv@AN2SiIII1883\endcsname{4.23}
\expandafter\gdef\csname fluxsnr@AN2SiIII1883\endcsname{3.6}
\expandafter\gdef\csname fluxew@AN2SiIII1883\endcsname{1.6}
\expandafter\gdef\csname fluxfwhm@AN2SiIII1883\endcsname{177}
\expandafter\gdef\csname flux@AN2SiIII1892\endcsname{$2.22^{+0.72}_{-0.54}$}
\expandafter\gdef\csname fluxv@AN2SiIII1892\endcsname{2.22}
\expandafter\gdef\csname fluxsnr@AN2SiIII1892\endcsname{3.5}
\expandafter\gdef\csname fluxew@AN2SiIII1892\endcsname{0.8}
\expandafter\gdef\csname fluxfwhm@AN2SiIII1892\endcsname{177}
\expandafter\gdef\csname flux@AN2CIII1906\endcsname{$14.74^{+0.77}_{-0.76}$}
\expandafter\gdef\csname fluxv@AN2CIII1906\endcsname{14.74}
\expandafter\gdef\csname fluxsnr@AN2CIII1906\endcsname{19.3}
\expandafter\gdef\csname fluxew@AN2CIII1906\endcsname{5.6}
\expandafter\gdef\csname fluxfwhm@AN2CIII1906\endcsname{205}
\expandafter\gdef\csname flux@AN2CIII1909\endcsname{$11.52^{+0.97}_{-0.99}$}
\expandafter\gdef\csname fluxv@AN2CIII1909\endcsname{11.52}
\expandafter\gdef\csname fluxsnr@AN2CIII1909\endcsname{11.8}
\expandafter\gdef\csname fluxew@AN2CIII1909\endcsname{4.4}
\expandafter\gdef\csname fluxfwhm@AN2CIII1909\endcsname{205}

\providecommand{\flux}[1]{\csname flux@#1\endcsname}       
\providecommand{\fluxv}[1]{\csname fluxv@#1\endcsname}     
\providecommand{\fluxsnr}[1]{\csname fluxsnr@#1\endcsname} 
\providecommand{\fluxew}[1]{\csname fluxew@#1\endcsname}   
\providecommand{\fluxfwhm}[1]{\csname fluxfwhm@#1\endcsname} 
\expandafter\gdef\csname flux@AN3NIV1483\endcsname{$5.31^{+2.09}_{-1.31}$}
\expandafter\gdef\csname fluxv@AN3NIV1483\endcsname{5.31}
\expandafter\gdef\csname fluxsnr@AN3NIV1483\endcsname{3.1}
\expandafter\gdef\csname fluxew@AN3NIV1483\endcsname{2.5}
\expandafter\gdef\csname fluxfwhm@AN3NIV1483\endcsname{248}
\expandafter\gdef\csname flux@AN3NIV1486\endcsname{$21.15^{+3.17}_{-3.80}$}
\expandafter\gdef\csname fluxv@AN3NIV1486\endcsname{21.15}
\expandafter\gdef\csname fluxsnr@AN3NIV1486\endcsname{6.1}
\expandafter\gdef\csname fluxew@AN3NIV1486\endcsname{9.9}
\expandafter\gdef\csname fluxfwhm@AN3NIV1486\endcsname{248}
\expandafter\gdef\csname flux@AN3NIV1486broad\endcsname{$19.89^{+16.08}_{-10.52}$}
\expandafter\gdef\csname fluxv@AN3NIV1486broad\endcsname{19.89}
\expandafter\gdef\csname fluxsnr@AN3NIV1486broad\endcsname{1.5}
\expandafter\gdef\csname fluxew@AN3NIV1486broad\endcsname{9.4}
\expandafter\gdef\csname fluxfwhm@AN3NIV1486broad\endcsname{4226}
\expandafter\gdef\csname flux@AN3NIV1486total\endcsname{$41.05^{+13.75}_{-13.75}$}
\expandafter\gdef\csname fluxv@AN3NIV1486total\endcsname{41.05}
\expandafter\gdef\csname fluxsnr@AN3NIV1486total\endcsname{3.0}
\expandafter\gdef\csname fluxew@AN3NIV1486total\endcsname{19.3}
\expandafter\gdef\csname flux@AN3CIV1550\endcsname{$10.74^{+2.23}_{-1.01}$}
\expandafter\gdef\csname fluxv@AN3CIV1550\endcsname{10.74}
\expandafter\gdef\csname fluxsnr@AN3CIV1550\endcsname{6.6}
\expandafter\gdef\csname fluxew@AN3CIV1550\endcsname{5.3}
\expandafter\gdef\csname fluxfwhm@AN3CIV1550\endcsname{146}
\expandafter\gdef\csname flux@AN3CIV1548absorption\endcsname{$-27.29^{+6.41}_{-6.41}$}
\expandafter\gdef\csname fluxv@AN3CIV1548absorption\endcsname{-27.29}
\expandafter\gdef\csname fluxew@AN3CIV1548absorption\endcsname{13.4}
\expandafter\gdef\csname fluxfwhm@AN3CIV1548absorption\endcsname{1849}
\expandafter\gdef\csname flux@AN3HeII1640\endcsname{$3.82^{+1.18}_{-1.06}$}
\expandafter\gdef\csname fluxv@AN3HeII1640\endcsname{3.82}
\expandafter\gdef\csname fluxsnr@AN3HeII1640\endcsname{3.4}
\expandafter\gdef\csname fluxew@AN3HeII1640\endcsname{2.0}
\expandafter\gdef\csname fluxfwhm@AN3HeII1640\endcsname{143}
\expandafter\gdef\csname flux@AN3HeII1640broad\endcsname{$44.93^{+11.88}_{-11.99}$}
\expandafter\gdef\csname fluxv@AN3HeII1640broad\endcsname{44.93}
\expandafter\gdef\csname fluxsnr@AN3HeII1640broad\endcsname{3.8}
\expandafter\gdef\csname fluxew@AN3HeII1640broad\endcsname{23.8}
\expandafter\gdef\csname fluxfwhm@AN3HeII1640broad\endcsname{9051}
\expandafter\gdef\csname flux@AN3HeII1640total\endcsname{$48.75^{+11.99}_{-11.99}$}
\expandafter\gdef\csname fluxv@AN3HeII1640total\endcsname{48.75}
\expandafter\gdef\csname fluxsnr@AN3HeII1640total\endcsname{4.1}
\expandafter\gdef\csname fluxew@AN3HeII1640total\endcsname{25.8}
\expandafter\gdef\csname flux@AN3OIII1661\endcsname{$3.10^{+0.66}_{-0.54}$}
\expandafter\gdef\csname fluxv@AN3OIII1661\endcsname{3.10}
\expandafter\gdef\csname fluxsnr@AN3OIII1661\endcsname{5.2}
\expandafter\gdef\csname fluxew@AN3OIII1661\endcsname{1.7}
\expandafter\gdef\csname fluxfwhm@AN3OIII1661\endcsname{210}
\expandafter\gdef\csname flux@AN3AlII1670absorption\endcsname{$-5.89^{+2.22}_{-2.22}$}
\expandafter\gdef\csname fluxv@AN3AlII1670absorption\endcsname{-5.89}
\expandafter\gdef\csname fluxew@AN3AlII1670absorption\endcsname{3.2}
\expandafter\gdef\csname fluxfwhm@AN3AlII1670absorption\endcsname{232}
\expandafter\gdef\csname flux@AN3OIII1666\endcsname{$7.73^{+1.48}_{-1.48}$}
\expandafter\gdef\csname fluxv@AN3OIII1666\endcsname{7.73}
\expandafter\gdef\csname fluxsnr@AN3OIII1666\endcsname{5.2}
\expandafter\gdef\csname fluxew@AN3OIII1666\endcsname{4.2}
\expandafter\gdef\csname fluxfwhm@AN3OIII1666\endcsname{210}
\expandafter\gdef\csname flux@AN3NIII1749\endcsname{$3.76^{+1.29}_{-1.04}$}
\expandafter\gdef\csname fluxv@AN3NIII1749\endcsname{3.76}
\expandafter\gdef\csname fluxsnr@AN3NIII1749\endcsname{3.2}
\expandafter\gdef\csname fluxew@AN3NIII1749\endcsname{2.2}
\expandafter\gdef\csname fluxfwhm@AN3NIII1749\endcsname{185}
\expandafter\gdef\csname flux@AN3NIII1752\endcsname{$1.76^{+0.75}_{-0.49}$}
\expandafter\gdef\csname fluxv@AN3NIII1752\endcsname{1.76}
\expandafter\gdef\csname fluxsnr@AN3NIII1752\endcsname{2.9}
\expandafter\gdef\csname fluxew@AN3NIII1752\endcsname{1.0}
\expandafter\gdef\csname fluxfwhm@AN3NIII1752\endcsname{185}
\expandafter\gdef\csname flux@AN3NIII1754\endcsname{$1.84^{+0.61}_{-0.42}$}
\expandafter\gdef\csname fluxv@AN3NIII1754\endcsname{1.84}
\expandafter\gdef\csname fluxsnr@AN3NIII1754\endcsname{3.6}
\expandafter\gdef\csname fluxew@AN3NIII1754\endcsname{1.1}
\expandafter\gdef\csname fluxfwhm@AN3NIII1754\endcsname{185}
\expandafter\gdef\csname flux@AN3NIII1746\endcsname{$0.26^{+0.09}_{-0.09}$}
\expandafter\gdef\csname fluxv@AN3NIII1746\endcsname{0.26}
\expandafter\gdef\csname fluxsnr@AN3NIII1746\endcsname{2.9}
\expandafter\gdef\csname fluxew@AN3NIII1746\endcsname{0.1}
\expandafter\gdef\csname fluxfwhm@AN3NIII1746\endcsname{185}
\expandafter\gdef\csname flux@AN3NIII1748\endcsname{$1.75^{+0.49}_{-0.49}$}
\expandafter\gdef\csname fluxv@AN3NIII1748\endcsname{1.75}
\expandafter\gdef\csname fluxsnr@AN3NIII1748\endcsname{3.6}
\expandafter\gdef\csname fluxew@AN3NIII1748\endcsname{1.0}
\expandafter\gdef\csname fluxfwhm@AN3NIII1748\endcsname{185}
\expandafter\gdef\csname flux@AN3NIIItotal\endcsname{$9.36^{+1.50}_{-1.50}$}
\expandafter\gdef\csname fluxv@AN3NIIItotal\endcsname{9.36}
\expandafter\gdef\csname fluxsnr@AN3NIIItotal\endcsname{6.2}
\expandafter\gdef\csname fluxfwhm@AN3NIIItotal\endcsname{185}
\expandafter\gdef\csname flux@AN3SiIII1883\endcsname{$4.76^{+1.55}_{-1.27}$}
\expandafter\gdef\csname fluxv@AN3SiIII1883\endcsname{4.76}
\expandafter\gdef\csname fluxsnr@AN3SiIII1883\endcsname{3.4}
\expandafter\gdef\csname fluxew@AN3SiIII1883\endcsname{3.0}
\expandafter\gdef\csname fluxfwhm@AN3SiIII1883\endcsname{152}
\expandafter\gdef\csname flux@AN3SiIII1892\endcsname{$1.59^{+0.59}_{-0.45}$}
\expandafter\gdef\csname fluxv@AN3SiIII1892\endcsname{1.59}
\expandafter\gdef\csname fluxsnr@AN3SiIII1892\endcsname{3.1}
\expandafter\gdef\csname fluxew@AN3SiIII1892\endcsname{1.0}
\expandafter\gdef\csname fluxfwhm@AN3SiIII1892\endcsname{152}
\expandafter\gdef\csname flux@AN3CIII1906\endcsname{$11.33^{+1.10}_{-1.10}$}
\expandafter\gdef\csname fluxv@AN3CIII1906\endcsname{11.33}
\expandafter\gdef\csname fluxsnr@AN3CIII1906\endcsname{10.3}
\expandafter\gdef\csname fluxew@AN3CIII1906\endcsname{7.2}
\expandafter\gdef\csname fluxfwhm@AN3CIII1906\endcsname{201}
\expandafter\gdef\csname flux@AN3CIII1909\endcsname{$10.20^{+1.30}_{-1.28}$}
\expandafter\gdef\csname fluxv@AN3CIII1909\endcsname{10.20}
\expandafter\gdef\csname fluxsnr@AN3CIII1909\endcsname{7.9}
\expandafter\gdef\csname fluxew@AN3CIII1909\endcsname{6.5}
\expandafter\gdef\csname fluxfwhm@AN3CIII1909\endcsname{201}

\providecommand{\flux}[1]{\csname flux@#1\endcsname}       
\providecommand{\fluxv}[1]{\csname fluxv@#1\endcsname}     
\providecommand{\fluxsnr}[1]{\csname fluxsnr@#1\endcsname} 
\providecommand{\fluxew}[1]{\csname fluxew@#1\endcsname}   
\providecommand{\fluxfwhm}[1]{\csname fluxfwhm@#1\endcsname} 
\expandafter\gdef\csname flux@AN4NIV1483\endcsname{$4.47^{+2.42}_{-1.48}$}
\expandafter\gdef\csname fluxv@AN4NIV1483\endcsname{4.47}
\expandafter\gdef\csname fluxsnr@AN4NIV1483\endcsname{2.3}
\expandafter\gdef\csname fluxew@AN4NIV1483\endcsname{17.3}
\expandafter\gdef\csname fluxfwhm@AN4NIV1483\endcsname{200}
\expandafter\gdef\csname flux@AN4NIV1486\endcsname{$12.15^{+3.41}_{-3.08}$}
\expandafter\gdef\csname fluxv@AN4NIV1486\endcsname{12.15}
\expandafter\gdef\csname fluxsnr@AN4NIV1486\endcsname{3.7}
\expandafter\gdef\csname fluxew@AN4NIV1486\endcsname{46.7}
\expandafter\gdef\csname fluxfwhm@AN4NIV1486\endcsname{200}
\expandafter\gdef\csname flux@AN4NIV1486broad\endcsname{$31.57^{+21.23}_{-18.32}$}
\expandafter\gdef\csname fluxv@AN4NIV1486broad\endcsname{31.57}
\expandafter\gdef\csname fluxsnr@AN4NIV1486broad\endcsname{1.6}
\expandafter\gdef\csname fluxew@AN4NIV1486broad\endcsname{121.3}
\expandafter\gdef\csname fluxfwhm@AN4NIV1486broad\endcsname{5969}
\expandafter\gdef\csname flux@AN4NIV1486total\endcsname{$43.72^{+20.04}_{-20.04}$}
\expandafter\gdef\csname fluxv@AN4NIV1486total\endcsname{43.72}
\expandafter\gdef\csname fluxsnr@AN4NIV1486total\endcsname{2.2}
\expandafter\gdef\csname fluxew@AN4NIV1486total\endcsname{168.0}
\expandafter\gdef\csname flux@AN4CIV1550\endcsname{$10.57^{+1.59}_{-0.86}$}
\expandafter\gdef\csname fluxv@AN4CIV1550\endcsname{10.57}
\expandafter\gdef\csname fluxsnr@AN4CIV1550\endcsname{8.6}
\expandafter\gdef\csname fluxew@AN4CIV1550\endcsname{35.0}
\expandafter\gdef\csname fluxfwhm@AN4CIV1550\endcsname{142}
\expandafter\gdef\csname flux@AN4CIV1548absorption\endcsname{$-25.11^{+8.53}_{-8.53}$}
\expandafter\gdef\csname fluxv@AN4CIV1548absorption\endcsname{-25.11}
\expandafter\gdef\csname fluxew@AN4CIV1548absorption\endcsname{84.6}
\expandafter\gdef\csname fluxfwhm@AN4CIV1548absorption\endcsname{1808}
\expandafter\gdef\csname flux@AN4HeII1640\endcsname{$2.66^{+1.08}_{-0.89}$}
\expandafter\gdef\csname fluxv@AN4HeII1640\endcsname{2.66}
\expandafter\gdef\csname fluxsnr@AN4HeII1640\endcsname{2.7}
\expandafter\gdef\csname fluxew@AN4HeII1640\endcsname{7.2}
\expandafter\gdef\csname fluxfwhm@AN4HeII1640\endcsname{123}
\expandafter\gdef\csname flux@AN4HeII1640broad\endcsname{$22.35^{+14.76}_{-14.30}$}
\expandafter\gdef\csname fluxv@AN4HeII1640broad\endcsname{22.35}
\expandafter\gdef\csname fluxsnr@AN4HeII1640broad\endcsname{1.5}
\expandafter\gdef\csname fluxew@AN4HeII1640broad\endcsname{60.8}
\expandafter\gdef\csname fluxfwhm@AN4HeII1640broad\endcsname{8243}
\expandafter\gdef\csname flux@AN4HeII1640total\endcsname{$25.01^{+14.56}_{-14.56}$}
\expandafter\gdef\csname fluxv@AN4HeII1640total\endcsname{25.01}
\expandafter\gdef\csname fluxsnr@AN4HeII1640total\endcsname{1.7}
\expandafter\gdef\csname fluxew@AN4HeII1640total\endcsname{68.1}
\expandafter\gdef\csname flux@AN4OIII1661\endcsname{$1.78^{+0.74}_{-0.72}$}
\expandafter\gdef\csname fluxv@AN4OIII1661\endcsname{1.78}
\expandafter\gdef\csname fluxsnr@AN4OIII1661\endcsname{2.4}
\expandafter\gdef\csname fluxew@AN4OIII1661\endcsname{4.6}
\expandafter\gdef\csname fluxfwhm@AN4OIII1661\endcsname{161}
\expandafter\gdef\csname flux@AN4AlII1670absorption\endcsname{$-7.03^{+3.00}_{-3.00}$}
\expandafter\gdef\csname fluxv@AN4AlII1670absorption\endcsname{-7.03}
\expandafter\gdef\csname fluxew@AN4AlII1670absorption\endcsname{18.0}
\expandafter\gdef\csname fluxfwhm@AN4AlII1670absorption\endcsname{275}
\expandafter\gdef\csname flux@AN4OIII1666\endcsname{$4.44^{+1.81}_{-1.81}$}
\expandafter\gdef\csname fluxv@AN4OIII1666\endcsname{4.44}
\expandafter\gdef\csname fluxsnr@AN4OIII1666\endcsname{2.4}
\expandafter\gdef\csname fluxew@AN4OIII1666\endcsname{11.4}
\expandafter\gdef\csname fluxfwhm@AN4OIII1666\endcsname{161}
\expandafter\gdef\csname flux@AN4NIII1749\endcsname{$1.11^{+0.92}_{-0.48}$}
\expandafter\gdef\csname fluxv@AN4NIII1749\endcsname{1.11}
\expandafter\gdef\csname fluxsnr@AN4NIII1749\endcsname{1.6}
\expandafter\gdef\csname fluxew@AN4NIII1749\endcsname{2.4}
\expandafter\gdef\csname fluxfwhm@AN4NIII1749\endcsname{74}
\expandafter\gdef\csname flux@AN4NIII1752\endcsname{$0.80^{+0.62}_{-0.38}$}
\expandafter\gdef\csname fluxv@AN4NIII1752\endcsname{0.80}
\expandafter\gdef\csname fluxsnr@AN4NIII1752\endcsname{1.6}
\expandafter\gdef\csname fluxew@AN4NIII1752\endcsname{1.7}
\expandafter\gdef\csname fluxfwhm@AN4NIII1752\endcsname{74}
\expandafter\gdef\csname flux@AN4NIII1754\endcsname{$0.60^{+0.47}_{-0.26}$}
\expandafter\gdef\csname fluxv@AN4NIII1754\endcsname{0.60}
\expandafter\gdef\csname fluxsnr@AN4NIII1754\endcsname{1.6}
\expandafter\gdef\csname fluxew@AN4NIII1754\endcsname{1.3}
\expandafter\gdef\csname fluxfwhm@AN4NIII1754\endcsname{74}
\expandafter\gdef\csname flux@AN4NIII1746\endcsname{$0.12^{+0.07}_{-0.07}$}
\expandafter\gdef\csname fluxv@AN4NIII1746\endcsname{0.12}
\expandafter\gdef\csname fluxsnr@AN4NIII1746\endcsname{1.6}
\expandafter\gdef\csname fluxew@AN4NIII1746\endcsname{0.3}
\expandafter\gdef\csname fluxfwhm@AN4NIII1746\endcsname{74}
\expandafter\gdef\csname flux@AN4NIII1748\endcsname{$0.57^{+0.35}_{-0.35}$}
\expandafter\gdef\csname fluxv@AN4NIII1748\endcsname{0.57}
\expandafter\gdef\csname fluxsnr@AN4NIII1748\endcsname{1.6}
\expandafter\gdef\csname fluxew@AN4NIII1748\endcsname{1.2}
\expandafter\gdef\csname fluxfwhm@AN4NIII1748\endcsname{74}
\expandafter\gdef\csname flux@AN4NIIItotal\endcsname{$3.20^{+1.00}_{-1.00}$}
\expandafter\gdef\csname fluxv@AN4NIIItotal\endcsname{3.20}
\expandafter\gdef\csname fluxsnr@AN4NIIItotal\endcsname{3.2}
\expandafter\gdef\csname fluxfwhm@AN4NIIItotal\endcsname{74}
\expandafter\gdef\csname flux@AN4SiIII1883\endcsname{$4.27^{+1.51}_{-1.36}$}
\expandafter\gdef\csname fluxv@AN4SiIII1883\endcsname{4.27}
\expandafter\gdef\csname fluxsnr@AN4SiIII1883\endcsname{3.0}
\expandafter\gdef\csname fluxew@AN4SiIII1883\endcsname{7.2}
\expandafter\gdef\csname fluxfwhm@AN4SiIII1883\endcsname{170}
\expandafter\gdef\csname flux@AN4SiIII1892\endcsname{$1.03^{+0.83}_{-0.48}$}
\expandafter\gdef\csname fluxv@AN4SiIII1892\endcsname{1.03}
\expandafter\gdef\csname fluxsnr@AN4SiIII1892\endcsname{1.6}
\expandafter\gdef\csname fluxew@AN4SiIII1892\endcsname{1.7}
\expandafter\gdef\csname fluxfwhm@AN4SiIII1892\endcsname{170}
\expandafter\gdef\csname flux@AN4CIII1906\endcsname{$5.98^{+1.39}_{-1.39}$}
\expandafter\gdef\csname fluxv@AN4CIII1906\endcsname{5.98}
\expandafter\gdef\csname fluxsnr@AN4CIII1906\endcsname{4.3}
\expandafter\gdef\csname fluxew@AN4CIII1906\endcsname{9.6}
\expandafter\gdef\csname fluxfwhm@AN4CIII1906\endcsname{189}
\expandafter\gdef\csname flux@AN4CIII1909\endcsname{$6.97^{+1.65}_{-1.61}$}
\expandafter\gdef\csname fluxv@AN4CIII1909\endcsname{6.97}
\expandafter\gdef\csname fluxsnr@AN4CIII1909\endcsname{4.3}
\expandafter\gdef\csname fluxew@AN4CIII1909\endcsname{11.2}
\expandafter\gdef\csname fluxfwhm@AN4CIII1909\endcsname{189}

\providecommand{\flux}[1]{\csname flux@#1\endcsname}       
\providecommand{\fluxv}[1]{\csname fluxv@#1\endcsname}     
\providecommand{\fluxsnr}[1]{\csname fluxsnr@#1\endcsname} 
\providecommand{\fluxew}[1]{\csname fluxew@#1\endcsname}   
\providecommand{\fluxfwhm}[1]{\csname fluxfwhm@#1\endcsname} 
\expandafter\gdef\csname flux@AN1OII3727\endcsname{$6.13^{+0.70}_{-0.69}$}
\expandafter\gdef\csname fluxv@AN1OII3727\endcsname{6.13}
\expandafter\gdef\csname fluxsnr@AN1OII3727\endcsname{8.8}
\expandafter\gdef\csname fluxew@AN1OII3727\endcsname{23.9}
\expandafter\gdef\csname fluxfwhm@AN1OII3727\endcsname{166}
\expandafter\gdef\csname flux@AN1OII3729\endcsname{$3.88^{+0.66}_{-0.64}$}
\expandafter\gdef\csname fluxv@AN1OII3729\endcsname{3.88}
\expandafter\gdef\csname fluxsnr@AN1OII3729\endcsname{6.0}
\expandafter\gdef\csname fluxew@AN1OII3729\endcsname{15.1}
\expandafter\gdef\csname fluxfwhm@AN1OII3729\endcsname{166}
\expandafter\gdef\csname flux@AN1Hdelta\endcsname{$4.47^{+0.69}_{-0.73}$}
\expandafter\gdef\csname fluxv@AN1Hdelta\endcsname{4.47}
\expandafter\gdef\csname fluxsnr@AN1Hdelta\endcsname{6.3}
\expandafter\gdef\csname fluxew@AN1Hdelta\endcsname{19.8}
\expandafter\gdef\csname fluxfwhm@AN1Hdelta\endcsname{148}
\expandafter\gdef\csname flux@AN1Hepsilon\endcsname{$2.74^{+0.44}_{-0.44}$}
\expandafter\gdef\csname fluxv@AN1Hepsilon\endcsname{2.74}
\expandafter\gdef\csname fluxsnr@AN1Hepsilon\endcsname{6.3}
\expandafter\gdef\csname fluxew@AN1Hepsilon\endcsname{11.6}
\expandafter\gdef\csname fluxfwhm@AN1Hepsilon\endcsname{148}
\expandafter\gdef\csname flux@AN1NeIII3869\endcsname{$9.79^{+0.78}_{-0.79}$}
\expandafter\gdef\csname fluxv@AN1NeIII3869\endcsname{9.79}
\expandafter\gdef\csname fluxsnr@AN1NeIII3869\endcsname{12.5}
\expandafter\gdef\csname fluxew@AN1NeIII3869\endcsname{40.0}
\expandafter\gdef\csname fluxfwhm@AN1NeIII3869\endcsname{162}
\expandafter\gdef\csname flux@AN1NeIII3968\endcsname{$2.95^{+0.24}_{-0.24}$}
\expandafter\gdef\csname fluxv@AN1NeIII3968\endcsname{2.95}
\expandafter\gdef\csname fluxsnr@AN1NeIII3968\endcsname{12.5}
\expandafter\gdef\csname fluxew@AN1NeIII3968\endcsname{12.5}
\expandafter\gdef\csname fluxfwhm@AN1NeIII3968\endcsname{162}
\expandafter\gdef\csname flux@AN1HeI3889\endcsname{$1.58^{+0.55}_{-0.48}$}
\expandafter\gdef\csname fluxv@AN1HeI3889\endcsname{1.58}
\expandafter\gdef\csname fluxsnr@AN1HeI3889\endcsname{3.1}
\expandafter\gdef\csname fluxew@AN1HeI3889\endcsname{6.5}
\expandafter\gdef\csname fluxfwhm@AN1HeI3889\endcsname{141}
\expandafter\gdef\csname flux@AN1Hgamma\endcsname{$7.38^{+0.90}_{-0.90}$}
\expandafter\gdef\csname fluxv@AN1Hgamma\endcsname{7.38}
\expandafter\gdef\csname fluxsnr@AN1Hgamma\endcsname{8.2}
\expandafter\gdef\csname fluxew@AN1Hgamma\endcsname{35.9}
\expandafter\gdef\csname fluxfwhm@AN1Hgamma\endcsname{140}
\expandafter\gdef\csname flux@AN1OIII4364\endcsname{$1.65^{+0.82}_{-0.74}$}
\expandafter\gdef\csname fluxv@AN1OIII4364\endcsname{1.65}
\expandafter\gdef\csname fluxsnr@AN1OIII4364\endcsname{2.1}
\expandafter\gdef\csname fluxew@AN1OIII4364\endcsname{8.1}
\expandafter\gdef\csname fluxfwhm@AN1OIII4364\endcsname{111}
\expandafter\gdef\csname flux@AN1Hgamma4364win\endcsname{$7.40^{+0.89}_{-0.94}$}
\expandafter\gdef\csname fluxv@AN1Hgamma4364win\endcsname{7.40}
\expandafter\gdef\csname fluxsnr@AN1Hgamma4364win\endcsname{8.1}
\expandafter\gdef\csname fluxew@AN1Hgamma4364win\endcsname{36.0}
\expandafter\gdef\csname fluxfwhm@AN1Hgamma4364win\endcsname{139}

\providecommand{\flux}[1]{\csname flux@#1\endcsname}       
\providecommand{\fluxv}[1]{\csname fluxv@#1\endcsname}     
\providecommand{\fluxsnr}[1]{\csname fluxsnr@#1\endcsname} 
\providecommand{\fluxew}[1]{\csname fluxew@#1\endcsname}   
\providecommand{\fluxfwhm}[1]{\csname fluxfwhm@#1\endcsname} 
\expandafter\gdef\csname flux@AN2OII3727\endcsname{$12.93^{+1.30}_{-1.28}$}
\expandafter\gdef\csname fluxv@AN2OII3727\endcsname{12.93}
\expandafter\gdef\csname fluxsnr@AN2OII3727\endcsname{10.0}
\expandafter\gdef\csname fluxew@AN2OII3727\endcsname{23.4}
\expandafter\gdef\csname fluxfwhm@AN2OII3727\endcsname{170}
\expandafter\gdef\csname flux@AN2OII3729\endcsname{$10.93^{+1.16}_{-1.17}$}
\expandafter\gdef\csname fluxv@AN2OII3729\endcsname{10.93}
\expandafter\gdef\csname fluxsnr@AN2OII3729\endcsname{9.4}
\expandafter\gdef\csname fluxew@AN2OII3729\endcsname{19.8}
\expandafter\gdef\csname fluxfwhm@AN2OII3729\endcsname{170}
\expandafter\gdef\csname flux@AN2Hdelta\endcsname{$10.76^{+1.37}_{-1.38}$}
\expandafter\gdef\csname fluxv@AN2Hdelta\endcsname{10.76}
\expandafter\gdef\csname fluxsnr@AN2Hdelta\endcsname{7.8}
\expandafter\gdef\csname fluxew@AN2Hdelta\endcsname{19.8}
\expandafter\gdef\csname fluxfwhm@AN2Hdelta\endcsname{151}
\expandafter\gdef\csname flux@AN2Hepsilon\endcsname{$6.61^{+0.85}_{-0.85}$}
\expandafter\gdef\csname fluxv@AN2Hepsilon\endcsname{6.61}
\expandafter\gdef\csname fluxsnr@AN2Hepsilon\endcsname{7.8}
\expandafter\gdef\csname fluxew@AN2Hepsilon\endcsname{12.1}
\expandafter\gdef\csname fluxfwhm@AN2Hepsilon\endcsname{151}
\expandafter\gdef\csname flux@AN2NeIII3869\endcsname{$20.64^{+1.45}_{-1.45}$}
\expandafter\gdef\csname fluxv@AN2NeIII3869\endcsname{20.64}
\expandafter\gdef\csname fluxsnr@AN2NeIII3869\endcsname{14.2}
\expandafter\gdef\csname fluxew@AN2NeIII3869\endcsname{37.5}
\expandafter\gdef\csname fluxfwhm@AN2NeIII3869\endcsname{162}
\expandafter\gdef\csname flux@AN2NeIII3968\endcsname{$6.21^{+0.44}_{-0.44}$}
\expandafter\gdef\csname fluxv@AN2NeIII3968\endcsname{6.21}
\expandafter\gdef\csname fluxsnr@AN2NeIII3968\endcsname{14.2}
\expandafter\gdef\csname fluxew@AN2NeIII3968\endcsname{11.3}
\expandafter\gdef\csname fluxfwhm@AN2NeIII3968\endcsname{162}
\expandafter\gdef\csname flux@AN2HeI3889\endcsname{$3.27^{+1.06}_{-0.92}$}
\expandafter\gdef\csname fluxv@AN2HeI3889\endcsname{3.27}
\expandafter\gdef\csname fluxsnr@AN2HeI3889\endcsname{3.3}
\expandafter\gdef\csname fluxew@AN2HeI3889\endcsname{6.0}
\expandafter\gdef\csname fluxfwhm@AN2HeI3889\endcsname{132}
\expandafter\gdef\csname flux@AN2Hgamma\endcsname{$16.01^{+1.71}_{-1.73}$}
\expandafter\gdef\csname fluxv@AN2Hgamma\endcsname{16.01}
\expandafter\gdef\csname fluxsnr@AN2Hgamma\endcsname{9.3}
\expandafter\gdef\csname fluxew@AN2Hgamma\endcsname{29.7}
\expandafter\gdef\csname fluxfwhm@AN2Hgamma\endcsname{143}
\expandafter\gdef\csname flux@AN2OIII4364\endcsname{$2.54^{+1.69}_{-1.46}$}
\expandafter\gdef\csname fluxv@AN2OIII4364\endcsname{2.54}
\expandafter\gdef\csname fluxsnr@AN2OIII4364\endcsname{1.6}
\expandafter\gdef\csname fluxew@AN2OIII4364\endcsname{4.7}
\expandafter\gdef\csname fluxfwhm@AN2OIII4364\endcsname{107}
\expandafter\gdef\csname flux@AN2Hgamma4364win\endcsname{$15.82^{+1.68}_{-1.70}$}
\expandafter\gdef\csname fluxv@AN2Hgamma4364win\endcsname{15.82}
\expandafter\gdef\csname fluxsnr@AN2Hgamma4364win\endcsname{9.3}
\expandafter\gdef\csname fluxew@AN2Hgamma4364win\endcsname{29.4}
\expandafter\gdef\csname fluxfwhm@AN2Hgamma4364win\endcsname{142}

\providecommand{\flux}[1]{\csname flux@#1\endcsname}       
\providecommand{\fluxv}[1]{\csname fluxv@#1\endcsname}     
\providecommand{\fluxsnr}[1]{\csname fluxsnr@#1\endcsname} 
\providecommand{\fluxew}[1]{\csname fluxew@#1\endcsname}   
\providecommand{\fluxfwhm}[1]{\csname fluxfwhm@#1\endcsname} 
\expandafter\gdef\csname flux@AN3OII3727\endcsname{$11.85^{+1.57}_{-1.60}$}
\expandafter\gdef\csname fluxv@AN3OII3727\endcsname{11.85}
\expandafter\gdef\csname fluxsnr@AN3OII3727\endcsname{7.5}
\expandafter\gdef\csname fluxew@AN3OII3727\endcsname{87.2}
\expandafter\gdef\csname fluxfwhm@AN3OII3727\endcsname{169}
\expandafter\gdef\csname flux@AN3OII3729\endcsname{$13.83^{+1.53}_{-1.52}$}
\expandafter\gdef\csname fluxv@AN3OII3729\endcsname{13.83}
\expandafter\gdef\csname fluxsnr@AN3OII3729\endcsname{9.0}
\expandafter\gdef\csname fluxew@AN3OII3729\endcsname{100.4}
\expandafter\gdef\csname fluxfwhm@AN3OII3729\endcsname{169}
\expandafter\gdef\csname flux@AN3Hdelta\endcsname{$12.76^{+1.86}_{-1.89}$}
\expandafter\gdef\csname fluxv@AN3Hdelta\endcsname{12.76}
\expandafter\gdef\csname fluxsnr@AN3Hdelta\endcsname{6.8}
\expandafter\gdef\csname fluxew@AN3Hdelta\endcsname{32.4}
\expandafter\gdef\csname fluxfwhm@AN3Hdelta\endcsname{149}
\expandafter\gdef\csname flux@AN3Hepsilon\endcsname{$7.84^{+1.15}_{-1.15}$}
\expandafter\gdef\csname fluxv@AN3Hepsilon\endcsname{7.84}
\expandafter\gdef\csname fluxsnr@AN3Hepsilon\endcsname{6.8}
\expandafter\gdef\csname fluxew@AN3Hepsilon\endcsname{25.8}
\expandafter\gdef\csname fluxfwhm@AN3Hepsilon\endcsname{149}
\expandafter\gdef\csname flux@AN3NeIII3869\endcsname{$18.33^{+1.82}_{-1.79}$}
\expandafter\gdef\csname fluxv@AN3NeIII3869\endcsname{18.33}
\expandafter\gdef\csname fluxsnr@AN3NeIII3869\endcsname{10.2}
\expandafter\gdef\csname fluxew@AN3NeIII3869\endcsname{78.4}
\expandafter\gdef\csname fluxfwhm@AN3NeIII3869\endcsname{158}
\expandafter\gdef\csname flux@AN3NeIII3968\endcsname{$5.52^{+0.54}_{-0.54}$}
\expandafter\gdef\csname fluxv@AN3NeIII3968\endcsname{5.52}
\expandafter\gdef\csname fluxsnr@AN3NeIII3968\endcsname{10.2}
\expandafter\gdef\csname fluxew@AN3NeIII3968\endcsname{18.3}
\expandafter\gdef\csname fluxfwhm@AN3NeIII3968\endcsname{158}
\expandafter\gdef\csname flux@AN3HeI3889\endcsname{$5.58^{+1.55}_{-1.50}$}
\expandafter\gdef\csname fluxv@AN3HeI3889\endcsname{5.58}
\expandafter\gdef\csname fluxsnr@AN3HeI3889\endcsname{3.7}
\expandafter\gdef\csname fluxew@AN3HeI3889\endcsname{22.6}
\expandafter\gdef\csname fluxfwhm@AN3HeI3889\endcsname{129}
\expandafter\gdef\csname flux@AN3Hgamma\endcsname{$15.33^{+2.31}_{-2.38}$}
\expandafter\gdef\csname fluxv@AN3Hgamma\endcsname{15.33}
\expandafter\gdef\csname fluxsnr@AN3Hgamma\endcsname{6.5}
\expandafter\gdef\csname fluxew@AN3Hgamma\endcsname{27.5}
\expandafter\gdef\csname fluxfwhm@AN3Hgamma\endcsname{139}
\expandafter\gdef\csname flux@AN3OIII4364\endcsname{$2.34^{+1.75}_{-1.46}$}
\expandafter\gdef\csname fluxv@AN3OIII4364\endcsname{2.34}
\expandafter\gdef\csname fluxsnr@AN3OIII4364\endcsname{1.5}
\expandafter\gdef\csname fluxew@AN3OIII4364\endcsname{4.1}
\expandafter\gdef\csname fluxfwhm@AN3OIII4364\endcsname{102}
\expandafter\gdef\csname flux@AN3Hgamma4364win\endcsname{$15.47^{+2.22}_{-2.34}$}
\expandafter\gdef\csname fluxv@AN3Hgamma4364win\endcsname{15.47}
\expandafter\gdef\csname fluxsnr@AN3Hgamma4364win\endcsname{6.8}
\expandafter\gdef\csname fluxew@AN3Hgamma4364win\endcsname{27.8}
\expandafter\gdef\csname fluxfwhm@AN3Hgamma4364win\endcsname{138}

\providecommand{\flux}[1]{\csname flux@#1\endcsname}       
\providecommand{\fluxv}[1]{\csname fluxv@#1\endcsname}     
\providecommand{\fluxsnr}[1]{\csname fluxsnr@#1\endcsname} 
\providecommand{\fluxew}[1]{\csname fluxew@#1\endcsname}   
\providecommand{\fluxfwhm}[1]{\csname fluxfwhm@#1\endcsname} 
\expandafter\gdef\csname flux@AN4OII3727\endcsname{$7.49^{+1.76}_{-1.64}$}
\expandafter\gdef\csname fluxv@AN4OII3727\endcsname{7.49}
\expandafter\gdef\csname fluxsnr@AN4OII3727\endcsname{4.4}
\expandafter\gdef\csname fluxew@AN4OII3727\endcsname{52.7}
\expandafter\gdef\csname fluxfwhm@AN4OII3727\endcsname{152}
\expandafter\gdef\csname flux@AN4OII3729\endcsname{$9.12^{+1.95}_{-1.84}$}
\expandafter\gdef\csname fluxv@AN4OII3729\endcsname{9.12}
\expandafter\gdef\csname fluxsnr@AN4OII3729\endcsname{4.8}
\expandafter\gdef\csname fluxew@AN4OII3729\endcsname{64.1}
\expandafter\gdef\csname fluxfwhm@AN4OII3729\endcsname{152}
\expandafter\gdef\csname flux@AN4Hdelta\endcsname{$10.40^{+2.42}_{-2.36}$}
\expandafter\gdef\csname fluxv@AN4Hdelta\endcsname{10.40}
\expandafter\gdef\csname fluxsnr@AN4Hdelta\endcsname{4.3}
\expandafter\gdef\csname fluxew@AN4Hdelta\endcsname{65.9}
\expandafter\gdef\csname fluxfwhm@AN4Hdelta\endcsname{136}
\expandafter\gdef\csname flux@AN4Hepsilon\endcsname{$6.38^{+1.47}_{-1.47}$}
\expandafter\gdef\csname fluxv@AN4Hepsilon\endcsname{6.38}
\expandafter\gdef\csname fluxsnr@AN4Hepsilon\endcsname{4.3}
\expandafter\gdef\csname fluxew@AN4Hepsilon\endcsname{41.9}
\expandafter\gdef\csname fluxfwhm@AN4Hepsilon\endcsname{136}
\expandafter\gdef\csname flux@AN4NeIII3869\endcsname{$10.53^{+2.35}_{-2.29}$}
\expandafter\gdef\csname fluxv@AN4NeIII3869\endcsname{10.53}
\expandafter\gdef\csname fluxsnr@AN4NeIII3869\endcsname{4.5}
\expandafter\gdef\csname fluxew@AN4NeIII3869\endcsname{71.1}
\expandafter\gdef\csname fluxfwhm@AN4NeIII3869\endcsname{150}
\expandafter\gdef\csname flux@AN4NeIII3968\endcsname{$3.17^{+0.70}_{-0.70}$}
\expandafter\gdef\csname fluxv@AN4NeIII3968\endcsname{3.17}
\expandafter\gdef\csname fluxsnr@AN4NeIII3968\endcsname{4.5}
\expandafter\gdef\csname fluxew@AN4NeIII3968\endcsname{20.8}
\expandafter\gdef\csname fluxfwhm@AN4NeIII3968\endcsname{150}
\expandafter\gdef\csname flux@AN4HeI3889\endcsname{$6.68^{+2.05}_{-1.87}$}
\expandafter\gdef\csname fluxv@AN4HeI3889\endcsname{6.68}
\expandafter\gdef\csname fluxsnr@AN4HeI3889\endcsname{3.4}
\expandafter\gdef\csname fluxew@AN4HeI3889\endcsname{44.9}
\expandafter\gdef\csname fluxfwhm@AN4HeI3889\endcsname{135}
\expandafter\gdef\csname flux@AN4Hgamma\endcsname{$9.58^{+2.56}_{-2.38}$}
\expandafter\gdef\csname fluxv@AN4Hgamma\endcsname{9.58}
\expandafter\gdef\csname fluxsnr@AN4Hgamma\endcsname{3.9}
\expandafter\gdef\csname fluxew@AN4Hgamma\endcsname{57.2}
\expandafter\gdef\csname fluxfwhm@AN4Hgamma\endcsname{111}
\expandafter\gdef\csname flux@AN4OIII4364\endcsname{$1.39^{+1.64}_{-0.97}$}
\expandafter\gdef\csname fluxv@AN4OIII4364\endcsname{1.39}
\expandafter\gdef\csname fluxsnr@AN4OIII4364\endcsname{1.1}
\expandafter\gdef\csname fluxew@AN4OIII4364\endcsname{8.3}
\expandafter\gdef\csname fluxfwhm@AN4OIII4364\endcsname{88}
\expandafter\gdef\csname flux@AN4Hgamma4364win\endcsname{$9.56^{+2.52}_{-2.55}$}
\expandafter\gdef\csname fluxv@AN4Hgamma4364win\endcsname{9.56}
\expandafter\gdef\csname fluxsnr@AN4Hgamma4364win\endcsname{3.8}
\expandafter\gdef\csname fluxew@AN4Hgamma4364win\endcsname{57.0}
\expandafter\gdef\csname fluxfwhm@AN4Hgamma4364win\endcsname{111}

\title[Density and abundance structure of GN-z11]{Nitrogen at the Heart: Extreme Multi-Density Structure and Steep Abundance Gradients at z=10.6 in GN-z11}

\author[M. Koller et al.]{Maria Koller$^{1,2}$\thanks{E-mail:mk2264@cam.ac.uk},
Roberto Maiolino$^{1,2,3}$,
Yuki Isobe$^{1,2}$, 
Francesco D'Eugenio$^{1,2}$,
\newauthor
Hannah Übler$^{4}$, 
Mingyu Li$^{5,1,2}$,
Michele Perna$^{6}$,
Xihan Ji$^{1,2}$, 
Jan Scholtz$^{1,2}$, 
\newauthor
Andrew J. Bunker$^{7}$,
Giovanni Cresci$^{8}$,
Mirko Curti$^{9}$,
Alessandro Marconi$^{10,8}$,
\newauthor
Urvi Thakurdesai$^{11,1}$, 
and Sandra Zamora$^{12}$
\\
$^{1}$Kavli Institute for Cosmology, University of Cambridge, Madingley Road, Cambridge, CB3 OHA, UK\\
$^{2}$Cavendish Laboratory, University of Cambridge, 19 JJ Thomson Avenue, Cambridge CB3 0HE, UK\\
$^{3}$Department of Physics and Astronomy, University College London, Gower Street, London WC1E 6BT, UK\\
$^{4}$Max-Planck-Institut f\"ur extraterrestrische Physik, Gie{\ss}enbachstra{\ss}e 1, 85748 Garching, Germany\\
$^{5}$Department of Astronomy, Tsinghua University, Beijing 100084, People’s Republic of China\\
$^{6}$Centro de Astrobiolog\'ia (CAB), CSIC--INTA, Cra. de Ajalvir Km.~4, 28850 -- Torrej\'on de Ardoz, Madrid, Spain\\
$^{7}$Department of Physics, University of Oxford, Denys Wilkinson Building, Keble Road, Oxford OX13RH, U.K.\\
$^{8}$INAF - Osservatorio Astrofisico di Arcetri, largo E. Fermi 5, 50127, Firenze, Italy\\
$^{9}$INAF – Osservatorio di Astrofisica e Scienza dello Spazio di Bologna, Via Piero Gobetti 93/3, I-40129 Bologna, Italy\\
$^{10}$Dipartimento di Fisica e Astronomia, Università di Firenze, Via G. Sansone 1, 50019, Sesto F.no (Firenze), Italy\\
$^{11}$Institute of Astronomy, University of Cambridge, Madingley Road, Cambridge CB3 0HA, UK\\
$^{12}$Scuola Normale Superiore, Piazza dei Cavalieri 7, I-56126 Pisa, Italy\\
}

\date{Accepted XXX. Received YYY; in original form ZZZ}

\pubyear{\the\year{}}

\begin{document}
\label{firstpage}
\pagerange{\pageref{firstpage}--\pageref{lastpage}}
\maketitle 

\begin{abstract}
JWST has revealed a population of compact, ultraviolet-luminous, nitrogen-enhanced galaxies at $z>5$, of which GN-z11 is one of the best-studied and most distant examples ($z=10.6$).
Using deep JWST/NIRSpec IFU and MSA observations, we combine global and spatially resolved measurements to jointly characterise the chemical enrichment and density structure of GN-z11. We derive electron densities using a suite of UV and optical diagnostics, which reveal densities spanning several orders of magnitude, from $n_e\sim10^{3}$--$10^{5}\,\rm cm^{-3}$ traced by \ciii, \siiii, \oiii, and \oii, and up to $n_e\sim10^{6}$--$10^{10}\,\rm cm^{-3}$, traced by the nitrogen transitions \niv and \niii. The highest densities revealed by the nitrogen lines ($\sim 10^{10}\,\rm cm^{-3}$) are consistent with the Broad Line Region of an AGN. We also measure the radial \no, \co, and \cn\ abundance gradients. We find that \no declines steeply with radius, from highly super-solar values in the centre ($<$100~pc) to near-solar in the outskirts ($\sim$600~pc), while \co and \oh remain approximately constant. 
We conclude that GN-z11 has a highly stratified ISM, with gas spanning several orders of magnitude in density. Nitrogen emission is more compact than carbon and oxygen emission, and \no is highest in the core and associated with the highest densities. These results are consistent with scenarios in which nitrogen enhancement is associated with proto-star clusters forming out of very dense gas in the cores of galaxies, where the same dense environment may also favour the formation and growth of an accreting black hole.
\end{abstract}




\section{Introduction}

The advent of the James Webb Space Telescope \citep[JWST;][]{gardner_james_2023, rigby_science_2023} has revealed a diversity of high-redshift galaxies, with several unexpected results. Before JWST, high-z observations with the Hubble Space Telescope (HST) suggested that the galaxy population at $\rm z\gtrsim 10$ was dominated by extremely faint galaxies; however, JWST has revealed a high abundance of UV-luminous ($\rm M_{UV} < -20$) galaxies out to $\rm z \simeq 14$ \citep[][]{castellano_early_2022, naidu_two_2022, adams_discovery_2023, finkelstein_ceers_2023, harikane_comprehensive_2023, donnan_jwst_2024, robertson_earliest_2024, whitler_deep_2026, naidu_cosmic_2026}. In addition to being unexpectedly UV-luminous, a substantial fraction of these high-redshift galaxies are also remarkably compact, with effective radii of only $\sim$100--150~pc and correspondingly high stellar and star-formation-rate surface densities ($\Sigma_{\rm SFR} \gtrsim 10\,\rm M_\odot\,yr^{-1}\,kpc^{-2}$), a trend that appears to strengthen toward higher redshift \citep[e.g.,][]{baggen_sizes_2023, morishita_enhanced_2024, ormerod_epochs_2024, ward_evolution_2024}. 

Additionally, a growing number of high-redshift ($\rm z \gtrsim 5$) galaxies shows strong Nitrogen enhancement \citep[e.g.,][]{cameron_nitrogen_2023, isobe_jwst_2023, larson_ceers_2023, ubler_ga-nifs_2023, bunker_jades_2023,castellano_jwst_2024, ji_ga-nifs_2024, schaerer_discovery_2024, topping_metal-poor_2024, navarro-carrera_interstellar_2025, topping_deep_2025, zhang_potential_2026, ji_connecting_2026, rusakov_diverse_2026, thakurdesai_tiny_2026, tang_jwst_2026, morel_discovery_2026}. In these cases, \no is close to or above the solar value ($\mathrm{[N/O]} \gtrsim 0$, where $\mathrm{[N/O]} \equiv \log(\mathrm{N/O}) - \log(\mathrm{N/O})_\odot$). This lies well above typical local star-forming galaxies and Galactic H\,{\sc ii} regions at comparably low gas-phase metallicity  ($\equiv$ \oh) \citep{izotov_chemical_2006, garcia-rojas_abundance_2007,maiolino_re_2019,berg_characterizing_2021}, but overlaps with the abundance pattern seen in individual stars within local globular clusters \citep{carretta_abundances_2005, abdurrouf_seventeenth_2022}. Globular clusters are known to host chemically anomalous stellar populations, with nitrogen enhancement and oxygen depletion relative to field stars at the same metallicity \citep[e.g.,][]{bastian_multiple_2018, gratton_what_2019,belokurov_-situ_2023,charbonnel_n-enhancement_2023}. This has motivated a possible evolutionary link between nitrogen-enhanced high-$z$ galaxies and globular-cluster formation \citep{senchyna_gn-z11_2024, ji_connecting_2026}.
The possible enrichment mechanisms that have been proposed include: asymptotic giant branch (AGB) stars
\citep{dantona_gn-z11_2023,dantona_dating_2025,mcclymont_globular_2026},
Wolf-Rayet stellar winds \citep{cameron_nitrogen_2023, fukushima_impacts_2024, kobayashi_rapid_2024, watanabe_empress_2024, watanabe_chemical_2026, liu_no-enhanced_2026}, supermassive ($>10^4\ M_{\odot}$) stars \citep{charbonnel_n-enhancement_2023, nagele_multiple_2023, nandal_100010000_2025, ebihara_nitrogen_2026, watanabe_chemical_2026}, or tidal disruption events \citep{cameron_nitrogen_2023, watanabe_chemical_2026}. One should note that, in some of these scenarios, such enrichment is short-lived, since the core-collapse supernovae that inevitably follow inject large amounts of oxygen and would rapidly erase an enhanced \no ratio; sustaining the observed signature therefore requires additional mechanisms such as dual starbursts \citep{kobayashi_rapid_2024}, chemically differential outflows \citep{rizzuti_high_2025,mcclymont_globular_2026}, or direct collapse of the enriching star onto a black hole without a supernova \citep{watanabe_empress_2024, watanabe_chemical_2026}. 

A further interesting finding is the association between nitrogen enhancement and black hole accretion. Indeed, through the stacking of the spectra of high-z broad line active galactic nuclei (AGN), \cite{isobe_jades_2025} found that these are on average nitrogen rich. High nitrogen enhancement has also been revealed in several individual AGN at high-z, including Little Red Dots and Little Blue Dots \citep{ji_ga-nifs_2024,ji_connecting_2026,tang_spurs_2026, torralba_little_2026}. When connected to the chemical association with proto-globular clusters, this finding may point to dense environments in the cores of galaxies that favour black hole growth, for example through black hole seeding in merging clusters \citep{partmann_importance_2025, rantala_frost-clusters_2026, mayer_situ_2025}.

Many \no-enhanced galaxies are reported to have high surface densities \citep[e.g.][]{schaerer_discovery_2024, ji_connecting_2026} and/or high electron densities \citep[e.g.][]{senchyna_gn-z11_2024, maiolino_small_2024, topping_metal-poor_2024}. Compactness and nitrogen enhancement may also be connected: stacked spectra from the JADES survey \citep[PID 1181; PI D.Eisenstein;][]{eisenstein_overview_2026} show that compact galaxies at $4<z<7$ have higher \no and \co, higher $\Sigma_{\rm SFR}$ and burstier star formation histories than extended galaxies at the same redshifts \citep{thakurdesai_tiny_2026}, consistent with the finding that bursty galaxies at $z\geq4$ are more compact than those undergoing declines in star formation \citep{baker_oasis_2026}. Stacked spectra, however, cannot test this connection directly. 

Electron density is traditionally derived from a single density-sensitive line ratio, most commonly the rest-optical \oiilambda or \siilambda doublets, and treated as representative of the bulk ionised ISM. JWST/NIRSpec has substantially expanded this picture by giving access to a much wider set of density diagnostics simultaneously at $z\gtrsim6$, spanning rest-UV semi-forbidden transitions such as \nivlambda, N~{\sc iii}]$\lambda\lambda$1747,1749,1750,1752,1754 (hereafter \niiilambda refers to the full quintet, unless stated within a flux ratio), \ciiilambda, and \siiiilambda, alongside the more traditional rest-optical and far-infrared tracers. Applied to statistical samples at $z\gtrsim2$, these diagnostics do not converge on a single value: while optical/FIR tracers indicate a modest increase in typical ISM densities relative to $z\sim0$ \citep[e.g.,][]{isobe_redshift_2023, li_early_2025}, UV-based diagnostics, particularly those relying on higher critical density transitions, systematically suggest substantially higher densities in the same systems \citep[e.g.,][]{topping_aurora_2025, harikane_jwst_2025-1,ji_connecting_2026,pascale_nitrogen-enriched_2023}. This discrepancy is increasingly interpreted as direct evidence that different tracers probe physically distinct gas: the interstellar medium of high-$z$ galaxies is not well described by a single characteristic density, but by a stratified, multi-phase structure. \citet{martinez_under_2025} show that if the true density of the emitting gas is higher than assumed, collisional effects on the [O~{\sc iii}]$\lambda$4364/$\lambda$5008 ratio bias the inferred electron temperature towards higher values. Since the \oh abundance derived with the direct, $T_e$-based method (from a measured electron temperature, typically from this auroral-to-strong line ratio, and ionic abundances from collisionally excited lines) decreases with increasing $T_e$, this underestimates O/H by up to $\sim$0.67~dex, while modestly inflating the inferred \no ratio (by $\sim$0.16~dex), once the correct density regime is adopted. \citet{moreschini_one_2026} reach similar conclusions from multi-cloud photoionisation modelling of integrated spectra: a small fraction of unresolved, high-density clumps embedded within an otherwise more diffuse medium can dominate the observed auroral-line flux while barely registering in standard density indicators, biasing direct-method metallicities low by $\sim$0.15--0.3~dex. 

Detailed analyses of individual nitrogen-rich galaxies, especially in the very early universe, can provide precious insights into the physical conditions and enrichment processes behind their unusual abundance patterns. One such example is GN-z11 at z=10.6, which was first discovered using HST data \citep{oesch_remarkably_2016}. GN-z11 is a compact \citep[$\rm r_{eff} = 64 \pm 20$ pc;][]{tacchella_jades_2023}, UV luminous \citep[$\rm M_{UV} = -21.6$;][]{bunker_jades_2023} galaxy at $\rm z = 10.6$ exhibiting strong high-ionisation UV emission lines \citep{bunker_jades_2023, maiolino_small_2024}, alongside a strongly detected Ly$\alpha$ emission line \citep{bunker_jades_2023,scholtz_gn-z11_2024}. The strong detection of \niii and \niv, has revealed a high nitrogen-enhanced abundance pattern, reflecting in unusually high \no ($\mathrm{[N/O]} \gtrsim 0.5$, i.e.\ $\gtrsim 3\times$ solar) and low $\rm N/C$ ($\log(\mathrm{C/N}) \approx -0.65$) abundance ratios \citep[e.g.;][]{bunker_jades_2023, cameron_nitrogen_2023, isobe_jwst_2023, senchyna_gn-z11_2024}. This makes GN-z11 one of the most distant nitrogen-rich galaxies known. As already mentioned, the nitrogen-enhanced abundance pattern of GN-z11, as for other N-enhanced galaxies, closely resembles that seen in the multiple stellar populations of local globular clusters \citep[e.g.,][]{cameron_nitrogen_2023, senchyna_gn-z11_2024, ji_connecting_2026}, motivating scenarios in which GN-z11 is currently forming, or recently formed, compact star clusters at its core.

The morphology is characterised by a resolved component, with half-light radius of 200~pc, and a nuclear component, consistent with being unresolved \citep{tacchella_jades_2023}. The extended component is most likely a galactic disc (S\'ersic index $\sim$1), contributing to 1/3 of the integrated rest-frame UV light (F200W, $\lambda_{\rm rest}\approx1700$~\AA), while the nature of the nuclear source is more debated, as discussed below.

The electron densities inferred from the UV lines of GN-z11 are extreme, reaching $\rm n_e > 10^6\,cm^{-3}$ from multiple density-sensitive line ratios \citep[e.g.,][]{senchyna_gn-z11_2024, maiolino_small_2024, nakane_why_2026, chen_spurs_2026}, with some estimates reaching as high as $\rm n_e > 10^9\,cm^{-3}$ \citep{maiolino_small_2024}, which is comparable to densities typically associated with AGN Broad Line Regions \citep[BLRs;][]{osterbrock_astrophysics_2006}. However, it is important to note that the \niii density inferred in \citet{maiolino_small_2024} is based on the $I(1754)/I(\rm total)$ line ratio, and that their results are inconsistent with those from \citet{nakane_why_2026} based on $I(1750)/I(\rm total)$ and \citet{chen_spurs_2026} based on $I(1750)/I(1752)$. If this discrepancy remains, it would indicate that a single density cannot reproduce the observed \niii line ratios, motivating multi-zone modelling. This, together with other emission lines typical of AGN, namely \ciistarlambda\ emission, evidence for fast outflows, luminous and extended Ly$\alpha$ emission (consistent with those observed in quasars), led \citet{maiolino_small_2024} and \citet{scholtz_gn-z11_2024} to argue that GN-z11 hosts an accreting black hole \citep[see also analysis in][]{maiolino_jades_2024}. Further support was provided by \citet{ji_jades_2025}, who identify a continuum excess at rest-frame $3000$--$3550$\,\AA\ in the NIRSpec prism spectrum reminiscent of the small blue bump seen in low-redshift quasars, and by \citet{fabian_possible_2026}. However, this interpretation is challenged by other works: JWST/MIRI medium-resolution spectroscopy does not detect the broad H$\alpha$ component expected from a classical BLR \citep{alvarez-marquez_insight_2025}, although the upper limit on the broad H$\alpha$ is still consistent with the UV rest-frame observations.

Evidence for a predominantly stellar origin of the UV continuum (beyond the $\sim$30\% inferred from the morphological extension) comes from deep spectroscopy: \citet{nakane_why_2026} identify P-Cygni stellar wind profiles in \nv, \siiv, and \civ. They also find broad \niv 1486 emission which they argue to be consistent with the wind component of N-sequence Wolf-Rayet (WN) stars, although they do not detect the corresponding \nivperm 1718 emission typically seen in WN stars. Overall, they find that models including WN stars reproduce the observed line ratios much better than AGN models. \citet{chen_spurs_2026-1}, reach a similar conclusion using the same data, illustrating that the observed emission features are reproduced by a population of very massive stars ($>100\,\rm M_\odot$) at low metallicity and young ($\lesssim3$\,Myr) age, with the broad \niv\ component plausibly arising from dense Wolf-Rayet winds or luminous blue variable (LBV)-like outbursts rather than AGN activity. 

However, \citet{crespo_gomez_miri_2026} find an upturn of continuum emission at $\rm \lambda _{rest}>0.66\mu m$, which they ascribe to a type 2 AGN, although also broadly consistent with the broad range of SEDs typical of type 1 AGN \citep[e.g.,][]{richards_spectral_2006, elvis_spectral_2012, scott_spectral_2014, garnica_spectral_2025}; they also suggest that an obscured starburst population is not excluded. Finally, detailed photoionisation modelling shows that GN-z11's nebular emission is consistent with excitation of the nebular lines being contributed by both AGN and star formation (Marconi et al. in prep.). Therefore, the relative role of a possible AGN and star formation in shaping the observed spectral properties of GN-z11 remains an open problem.

A key limitation of previous studies is that nearly all of the density, abundance, and ionising-source constraints discussed above have so far come from integrated or single-aperture spectra of GN-z11, which by construction cannot distinguish between a spatially extended property of the galaxy and a compact, localised feature. Spatially resolved gas-phase metallicity gradients have now been measured out to $z\sim6$--9, where they are mostly flat or flat within the uncertainties \citep[e.g.,][]{venturi_gas-phase_2024, koller_metal_2026}; however, these trace only \oh, and not the ratios \no, \co, and \cn that are most sensitive to the source of enrichment, and none of these measurements reach $z\gtrsim10$. With deeper and more extensive NIRSpec/IFU observations now available across both the G235H and G395H gratings, it is possible for the first time to combine two complementary views of GN-z11: the unresolved, high-signal-to-noise density diagnostics that have revealed its extreme, stratified gas conditions, and spatially resolved measurements of its abundance pattern. In this paper, we bring these two components together, using the full depth of the available NIRSpec/IFU data and by creating a medium-resolution integrated stacked spectrum of all existing data (including MSA data) to jointly characterize the density stratification and abundance gradients of GN-z11. To our knowledge, this represents among the first measurements of spatially resolved abundance gradients in a galaxy at $z\gtrsim10$ and, together with the multiple density measurements, offering a direct test of whether the extreme nitrogen enhancement and density structure of GN-z11 are localised to a compact region or distributed across the full extent of the source.

\begin{figure*}
    \centering
    \includegraphics[width=\linewidth]{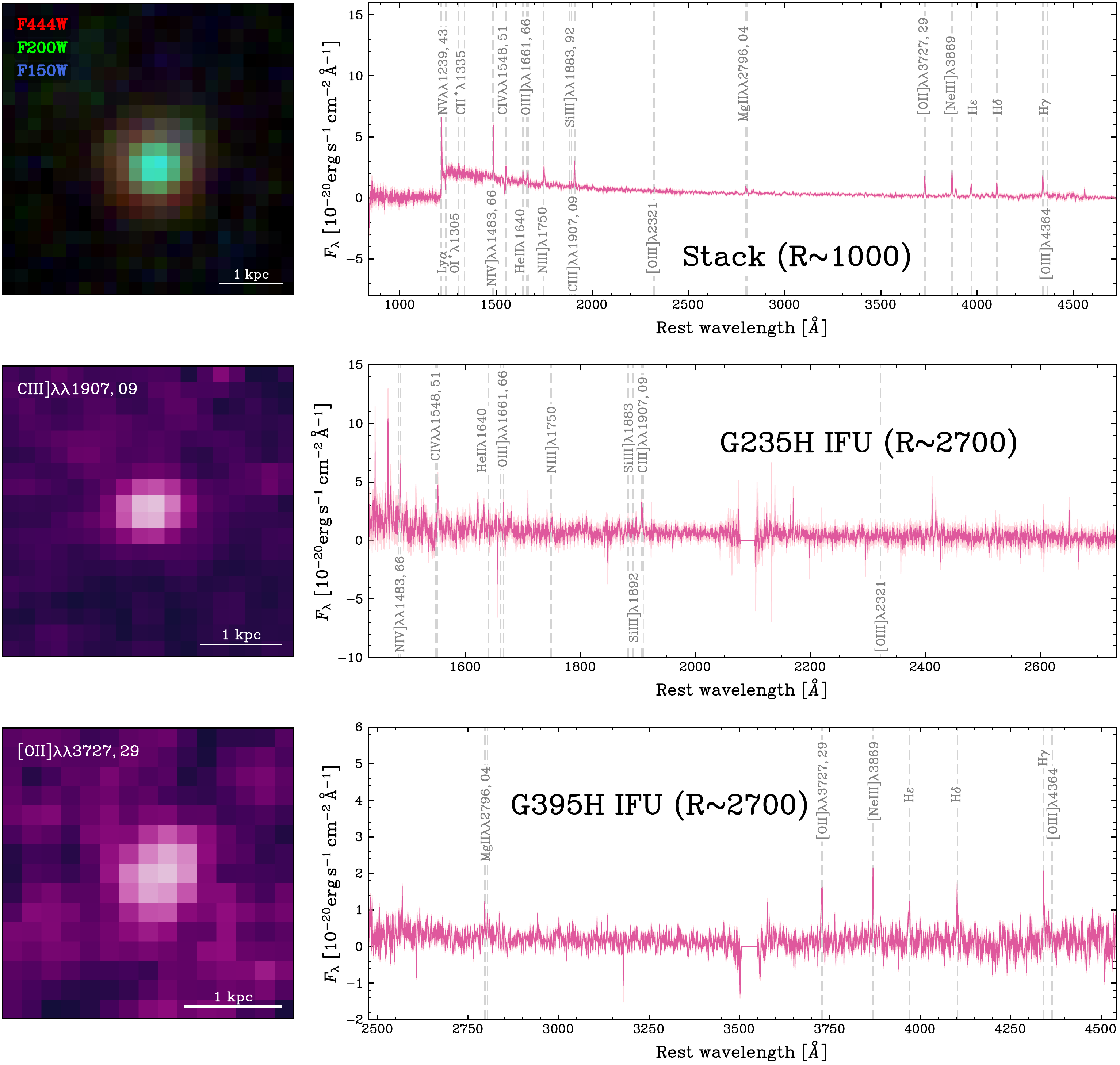}
    \caption{Multi-wavelength imaging and spectroscopic overview of GN-z11. \textit{Left column, top}: JWST/NIRCam RGB composite (F444W, F200W, F150W) image. \textit{Left column, middle and bottom}: white-light images formed by collapsing the IFU cube around the \ciiilambda\ and \oiilambda\ emission lines, respectively. All three image panels are shown on the same 1~kpc physical scale (marked in white). \textit{Right column}: Extracted 1D rest-frame spectra of GN-z11, from top to bottom: the combined medium-resolution stack (R$\sim$1000, spanning the full observed wavelength range from Ly$\alpha$ to H$\gamma$), the G235H IFU spectrum (R$\sim$2700, rest-UV coverage), and the G395H IFU spectrum (R$\sim$2700, rest-optical coverage). Shaded regions indicate the $1\sigma$ uncertainty. Key emission features are marked with vertical dashed lines and labelled.}
    \label{fig:data}
\end{figure*}

This paper is structured as follows. In Section~\ref{sec:data} we describe the NIRSpec IFU observations and reduction (Section~\ref{sec:data_IFU}) and the creation of the medium-resolution stacked spectrum (Section~\ref{sec:data_stack}). Section~\ref{sec:props_EL} presents the emission-line fitting routine. In Section~\ref{sec:densities} we derive electron densities from single-density diagnostics (Section~\ref{sec:props_density}), present the wide range of densities measured here (Section~\ref{sec:results_density}), and give more in-depth analyses for \niii (Sections~\ref{sec:density_niii}) and \oiiiion (Section~\ref{sec:density_oiii}). We present radial density gradients in Section~\ref{sec:density_grad}. In Section~\ref{sec:grads} we derive the \no, \co and \cn abundance ratios and the gas-phase metallicity (Sections~\ref{sec:props_ratios}--\ref{sec:props_metals}) and present their radial gradients (Section~\ref{sec:results_grads}). In Section~\ref{sec:AGN} we discuss the possible presence of an AGN and in Section~\ref{sec:discussion} the physical implications of our findings. Lastly, and we summarise our main results in Section~\ref{sec:conclusions}.

Throughout this paper, we adopt a flat $\mathrm{\Lambda CDM}$ cosmology with $\mathrm{H_0 = 67.4 \ km s^{-1} Mpc^{-1}}$, $\mathrm{\Omega_m = 0.315}$, and $\mathrm{\Omega_{b} = 0.0492}$ \citep{planck_collaboration_planck_2020}. We assume a solar metallicity value of $\rm 12+log(O/H)_{\odot} = 8.69$ and solar abundance ratios of $\rm log(N/O)_{\odot} = -0.86$, $\rm log(C/O)_{\odot} = -0.23$, and $\rm log(C/N)_{\odot} = 0.63$ \citep{asplund_chemical_2021}. We apply the atomic data from the CHIANTI database Version 11 \citep{dufresne_chiantiatomic_2024} \footnote{\url{https://chiantidatabase.org/}}.

\section{Data}\label{sec:data}

In this section, we introduce and describe both the IFU and integrated spectra utilised in this paper. Figure~\ref{fig:data} shows an RGB construction of GN-z11, emission line maps in both the UV and optical, as well as 1D spectra extracted from the IFU cubes alongside the medium-resolution stacked spectrum.

\subsection{IFU Data}\label{sec:data_IFU}

Observations for the G235H and G395H IFU gratings (R$\sim$2700) were carried out under JWST programmes ID GO-5086 (PI: Maiolino) and GO-4528 (PIs: S. Arribas, R. Maiolino, K. Isaak) as part of GA-NIFS\footnote{\url{https://ga-nifs.github.io/}}, respectively, using the NIRSpec IFU \citep{jakobsen_near-infrared_2022, boker_near-infrared_2022, boker_-orbit_2023}, which provides a 3$\arcsec$ $\times$ 3$\arcsec$ field of view.

The G235H observations were taken over May 15--17, 2025, across two visits, using the NRSIRS2 readout pattern with 25 groups and 2 integrations, and a 39-point medium-cycling dither pattern. Dither position 18 was discarded after the guide camera locked onto a hot pixel, leaving a final exposure time of 38.8~h. The G395H/F290LP observations, covering GN-z11 and its environment out to $\sim$6~pkpc, were taken on April 9, 2025, with an 8-point medium-cycling dither pattern and a total integration time of 6.9~h, covering $2.87$--$5.27\,\mu$m.

Both datasets were processed with the \textit{JWST} Science Calibration pipeline version 1.15.0 and CRDS context jwst\_1293.pmap. In addition to the standard pipeline, we applied the custom reduction steps described in \cite{perna_ga-nifs_2023}: correction for $1/f$ (pink) noise, and flagging/removal of residual cosmic-ray snowballs and signal from failed-open MSA shutters. For G235H, bad pixels were further identified through the bad-pixel self-calibration implemented in Stage~2 of the standard pipeline, using all exposures on a given detector. Outlier rejection followed \cite{deugenio_fast-rotator_2024}, with a 98th-percentile threshold for G235H and a 95th-percentile threshold for G395H. Cubes were combined with the `drizzle' method and resampled to a common pixel scale of $0.05''$.

For both cubes, we additionally performed a background subtraction. The background seen in NIRSpec data is known to show a pattern that is aligned with the direction of the slices. To accurately model this pattern, we do not consider a uniform background for the whole cube, but infer it by collapsing the cube into slices 31 spectral channels wide ($\sim 0.012 \mu m$ wide), after masking known sources (GN-z11, the HeII emitter Hebe, and the foreground galaxy at $\rm z=2.028$). The background is described by a two-dimensional surface, built from a cubic B-spline across the slices (knots every 20 spaxels) combined with a quadratic polynomial along them. For each wavelength plane, we rescale this spatial template to the background level of that plane and subtract it, together with the uniform background component measured in the same plane.

As noted in previous works, the `{\sc err}' extension of the combined cube underestimates the true noise; following \cite{ubler_ga-nifs_2023}, we rescaled the formal uncertainties to match the rms in feature-free regions when considering integrated spectra. 

\subsection{Stacked spectrum}\label{sec:data_stack}
We construct a stacked spectrum of GN-z11 using all existing NIRSpec MSA R1000 data and NIRSpec IFU data, whose details will be presented in Isobe et al. (in prep.). Here, we briefly describe the data and stacking procedures.

We use the G140M, G235M, and G395M MSA data taken from the two epochs of JADES observations \citep[PID 1181; PI D.Eisenstein;][]{eisenstein_overview_2026} and the SPURS programme \citep[PID 9214; PIs C. Mason and D. Stark;][]{chen_spurs_2026-1}. The JADES spectra of GN-z11 were first presented in \citet{bunker_jades_2023}.
These MSA data were self-consistently processed by the NIRSpec Guaranteed Time Observations (GTO) Team with the pipeline constructed by the European Space Agency (ESA) NIRSpec Science Operations Team \citep{ferruit_near-infrared_2022} and the NIRSpec GTO Team \citep{alves_de_oliveira_preparing_2018}.
These MSA data have a common wavelength grid.
We adopt a 3-pixel (0.3'') box-car aperture, whose reduction procedure is presented in the JADES Data Release 4 (DR4) paper \citep{scholtz_jades_2026}.

Regarding the IFU data, we use the G140M and G235M IFU data taken by the JWST DDT programme (PID 4426; PI R.Maiolino) processed as in \citet{maiolino_jades_2024} in addition to the G235H and G395H data presented in Section \ref{sec:data_IFU}.
We use the circular apertures with a diameter of 0.3'' to extract 1D spectra from the IFU cubes consistent with the MSA spectra.
We rescale the `\textsc{err}' extensions of these 1D spectra in the same manner as in Section \ref{sec:data_IFU}.

We resample the 1D spectra to the wavelength grid of the MSA data using \texttt{spectres} \citep{carnall_spectres_2017}.
For aperture-loss corrections, we match the fluxes of individual spectra with the JADES Data Release 5 (DR5) NIRCam photometry \citep{johnson_jwst_2026,robertson_jwst_2026} measured within a 0.3''-diameter circular aperture.
This offers a direct comparison with the aperture-loss-corrected flux measurements of the MIRI data \citep{alvarez-marquez_insight_2025}.

To maximise the S/N ratios, we calculate a mean flux value of individual spectra weighted by their inverse variances at each wavelength, which we define as a stacked spectrum of GN-z11.
We regard the error on the stacked spectrum as the standard deviation of 1000 realisations of the stacked spectrum at each wavelength, generated by perturbing the individual spectra based on their measurement uncertainties.

\section{Emission Line Fitting}\label{sec:props_EL}

\begin{table*}
  \centering
  \small
  \setlength{\tabcolsep}{6pt}
  \renewcommand{\arraystretch}{1.5}
  \caption{Emission-line fluxes relevant for this study measured from the stacked spectrum, the integrated IFU cube, and
  the radial annuli. Fluxes are in units of $10^{-20}$\,erg\,s$^{-1}$\,cm$^{-2}$. Line fluxes are the median of the MCMC posterior; uncertainties are the 68\% credible interval (16th--84th percentile). For the integrated IFU apertures, we report fluxes a four pixel radius extraction for all lines except nitrogen for which we rely on a two pixel aperture. $n_{\rm crit}$ is the critical density of the upper level of each line, computed with PyNeb (CHIANTI 11.0.2 atomic data) at $T_e=10^4$\,K for [O\,\textsc{ii}], O\,\textsc{iii}], N\,\textsc{iii}] and [Ne\,\textsc{iii}], and at $T_e=1.5\times10^4$\,K for C\,\textsc{iii}], Si\,\textsc{iii}] and N\,\textsc{iv}]; lines sharing an upper level share one value. $^\dagger$ Denote lines that are theoretically tied to another line via a fixed ratio. $^\ddagger$ Is taken from the MIRI IFU data presented in \citet{alvarez-marquez_insight_2025} using a 0.25$\arcsec$ (i.e. 5 pixel) aperture extraction. Note the Nitrogen lines are consistent with being unresolbed, therefore they do not really trace a gradient in surface brightness but primarily the PSF profile. Within the same context, the line fluxes of the other lines are not deconvolved for the PSF.}
  \label{tab:fluxes}

   \begin{tabular}{l c | ccc | cccc}
\hline
    & & \multicolumn{3}{c|}{Integrated} & \multicolumn{4}{c}{IFU radial apertures ($r$ in kpc)} \\
    \cline{3-5} \cline{6-9}
    Line & $n_{\rm crit}$ & Stack & IFU (4pix) & IFU (2pix) & Annulus 1 & Annulus 2 & Annulus 3 & Annulus 4 \\
    & (cm$^{-3}$) & (R$\sim$1000) & \multicolumn{2}{c|}{(R$\sim$2700)} & $r\leq 0.1$ & $r=0.1-0.3$ & $r=0.3-0.5$ & $r=0.5-0.7$ \\
    \hline

       N\,\textsc{iv}]\,$\lambda$1483            & \NIVOneFourEightThreeNCrit        & \flux{mrNIV1483}       & -   & \flux{hr2pxNIV1483}    & -       & -       & -       & -       \\
    N\,\textsc{iv}]\,$\lambda$1486 (narrow)   & \NIVOneFourEightSixNCrit          & \flux{mrNIV1486}       & -    & \flux{hr2pxNIV1486}   & -       & -       & -       & -       \\
    N\,\textsc{iv}]\,$\lambda$1486 (broad)    & \NIVOneFourEightSixNCrit          & \flux{mrNIV1486broad}  & - & \flux{hr2pxNIV1486broad}  & -  & -  & -  & -  \\
    N\,\textsc{iv}]\,$\lambda$1486 (total)    & \NIVOneFourEightSixNCrit          & \flux{mrNIV1486total}  & - & \flux{hr2pxNIV1486total} &-  & -  & -  & -  \\[4pt]
    O\,\textsc{iii}]\,$\lambda$1661           & \OIIIOneSixSixOneNCrit            & \flux{mrOIII1661}      & \flux{hr4pxOIII1661}    & -  & \flux{AN1OIII1661}      & \flux{AN2OIII1661}      & \flux{AN3OIII1661}      & \flux{AN4OIII1661}      \\
    O\,\textsc{iii}]\,$\lambda$1666$^\dagger$ & \OIIIOneSixSixSixNCrit            & \flux{mrOIII1666}      & \flux{hr4pxOIII1666}   & -   & \flux{AN1OIII1666}      & \flux{AN2OIII1666}      & \flux{AN3OIII1666}      & \flux{AN4OIII1666}      \\[4pt]
    N\,\textsc{iii}]\,$\lambda$1747$^\dagger$ & \NIIIOneSevenFourSevenNCrit       & \flux{mrNIII1746}      & -  & \flux{hr2pxNIII1746}   & -      & -      & -      & -      \\
    N\,\textsc{iii}]\,$\lambda$1749$^\dagger$ & \NIIIOneSevenFourNineNCrit        & \flux{mrNIII1748}      & -   & \flux{hr2pxNIII1748}  & -      & -      & -      & -      \\
    N\,\textsc{iii}]\,$\lambda$1750           & \NIIIOneSevenFiveZeroNCrit        & \flux{mrNIII1749}      & - & \flux{hr2pxNIII1749}    & -      & -      & -      & -      \\
    N\,\textsc{iii}]\,$\lambda$1752           & \NIIIOneSevenFiveTwoNCrit         & \flux{mrNIII1752}      & -   & \flux{hr2pxNIII1752}   & -      & -      & -      & -      \\
    N\,\textsc{iii}]\,$\lambda$1754           & \NIIIOneSevenFiveFourNCrit        & \flux{mrNIII1754}      & -    & \flux{hr2pxNIII1754}    & -      & -      & -      & -      \\
        N\,\textsc{iii}]\,total           & -    &  \flux{mrNIIItotal}  & -&\flux{hr2pxNIIItotal}         & \flux{AN1NIIItotal}     & \flux{AN2NIIItotal}      & \flux{AN3NIIItotal}      & \flux{AN4NIIItotal}      \\[4pt]
    Si\,\textsc{iii}]\,$\lambda$1883          & \SiIIIOneEightEightThreeNCrit     & \flux{mrSiIII1883}     & \flux{hr4pxSiIII1883}  & -   & -    & -     & -     & -  \\
    Si\,\textsc{iii}]\,$\lambda$1892          & \SiIIIOneEightNineTwoNCrit        & \flux{mrSiIII1892}     & \flux{hr4pxSiIII1892}  & -   & -     & -     & -     & -     \\[4pt]
    C\,\textsc{iii}]\,$\lambda$1907           & \CIIIOneNineZeroSevenNCrit        & \flux{mrCIII1906}      & \flux{hr4pxCIII1906}  & -    & \flux{AN1CIII1906}      & \flux{AN2CIII1906}      & \flux{AN3CIII1906}      & \flux{AN4CIII1906}      \\
    C\,\textsc{iii}]\,$\lambda$1909           & \CIIIOneNineZeroNineNCrit         & \flux{mrCIII1909}      & \flux{hr4pxCIII1909}  & -    & \flux{AN1CIII1909}      & \flux{AN2CIII1909}      & \flux{AN3CIII1909}      & \flux{AN4CIII1909}      \\[4pt]
    [O\,\textsc{ii}]\,$\lambda$3727           & \OIIThreeSevenTwoSevenNCrit       & \flux{mrOII3727}       & \flux{hrOII3727}   & -    & \flux{AN1OII3727}       & \flux{AN2OII3727}       & \flux{AN3OII3727}       & \flux{AN4OII3727}       \\
    $\text{[O\,\textsc{ii}]}\,\lambda3729$    & \OIIThreeSevenTwoNineNCrit        & \flux{mrOII3729}       & \flux{hrOII3729}   & -    & \flux{AN1OII3729}       & \flux{AN2OII3729}       & \flux{AN3OII3729}       & \flux{AN4OII3729}       \\[4pt]
    [Ne\,\textsc{iii}]\,$\lambda$3869         & \NeIIIThreeEightSixNineNCrit      & \flux{mrNeIII3869}     & \flux{hrNeIII3869}  & -   & \flux{AN1NeIII3869}     & \flux{AN2NeIII3869}     & \flux{AN3NeIII3869}     & \flux{AN4NeIII3869}     \\
    H$\epsilon$$^\dagger$                     & -                                 & \flux{mrHepsilon}      & \flux{hrHepsilon}  & -    & \flux{AN1Hepsilon}      & \flux{AN2Hepsilon}      & \flux{AN3Hepsilon}      & \flux{AN4Hepsilon}      \\
    H$\delta$                                 & -                                 & \flux{mrHdelta}        & \flux{hrHdelta}    & -    & \flux{AN1Hdelta}        & \flux{AN2Hdelta}        & \flux{AN3Hdelta}        & \flux{AN4Hdelta}        \\
    H$\gamma$                                 & -                                 & \flux{mrHgamma}        & \flux{hrHgamma}    & -    & \flux{AN1Hgamma}        & \flux{AN2Hgamma}        & \flux{AN3Hgamma}        & \flux{AN4Hgamma}        \\[4pt]
    [O\,\textsc{iii}]\,$\lambda$4364          & \OIIIFourThreeSixFourNCrit        & \flux{mrOIII4364}      & \flux{hrOIII4364}   & -   & \flux{AN1OIII4364}      & \flux{AN2OIII4364}      & \flux{AN3OIII4364}      & \flux{AN4OIII4364}      \\
    {[O\,\textsc{iii}]}\,$\lambda$5008$^\ddagger$ & \OIIIFiveZeroZeroEightNCrit   & - & $1360^{+140}_{-140}$ & - & - & - & - & - \\
    
    \hline
  \end{tabular}
\end{table*}

Emission-line fluxes and kinematics are measured by fitting Gaussian profiles to groups of one or more spectral lines, rather than fitting the full spectrum simultaneously. We fit the continuum once for the whole spectrum using emission-line free windows around the emission lines of interest (we mask emission lines and their $\pm$1500\ $\rm km\ s^{-1}$ surroundings) using a power-law for the UV and a linear fit for the optical range. The continuum-subtracted spectrum is then used for our emission line fitting. For each group, a model is constructed consisting of one Gaussian per physically independent line in the group, all sharing a single narrow-component width (FWHM, in \,km\,s$^{-1}$). Some lines within a group are not fit as independent free amplitudes but are instead tied to another line in the same group by a fixed flux ratio (see below), reducing the number of free parameters and stabilizing blended or low signal-to-noise features. The systemic redshift is held fixed at a fiducial value for each group by default. Each group's model is fit using the \texttt{emcee} ensemble Markov Chain Monte Carlo sampler \citep{foreman-mackey_emcee_2013}, initialized from a preliminary least-squares fit; the resulting posterior distributions are used to report the median and asymmetric (16th--84th percentile) uncertainty on every free parameter, including line flux and width, and equivalent width, which are computed analytically from the Gaussian amplitude, width, and redshift for each posterior sample rather than through a separate error-propagation step.

In the UV region of the stacked spectrum and the G235H IFU cube we measure the following emission lines: \nivlambda, \oiiiuvlambda, \niiilambda, \siiiilambda, and \ciiilambda. In the optical spectrum we fit the following emission lines: \oiilambda, \neiiilambda, \hd, \hg, and \oiiiauroral. The stacked spectrum and IFU cubes are fit independently from each other. 

Several emission-line groups include lines whose flux is fixed to a constant ratio of another line within the same group, based on the atomic physics of the transitions involved, rather than being fit as an independent free parameter. Unless stated otherwise, we derive the fixed line flux ratios using \texttt{PyNeb} ourselves. For the \oiiiuvlambda doublet, $\lambda$1666 is tied to $\lambda$1661 with a fixed ratio of 2.489. Within the \ion{N}{3}]$\lambda\lambda$1746--1754 complex, $\lambda$1746 is tied to $\lambda$1752 with a ratio of 0.146, and $\lambda$1748 is tied to $\lambda$1754 with a ratio of $1/1.05$ \citep{maiolino_small_2024}. For the Balmer/auroral blend, H$\epsilon$ is tied to H$\delta$ with a ratio of 0.614, and [\ion{Ne}{3}]$\lambda$3968 is tied to [\ion{Ne}{3}]$\lambda$3869 with a ratio of 0.301 \citep{jones_ga-nifs_2026}. The [\ion{Fe}{2}]$\lambda$4360 contaminant near [\ion{O}{3}]$\lambda$4364 is tied to [\ion{Fe}{2}]$\lambda$4288 with a ratio of $1/1.25$. 

An optional broad component can be added to any line to capture kinematically distinct (e.g.\ outflowing or AGN-driven) emission underlying the narrow line profile. When multiple lines within the same group are assigned a broad component (e.g.\ both members of a doublet), they share a single broad-component width, reflecting their common physical origin, while each retains an independent broad-component amplitude. The broad width can either be fit freely, subject to a lower bound set by a multiple of the local instrumental line-spread function (to ensure the broad and narrow components remain statistically distinguishable) and an upper bound of 10,000\,km\,s$^{-1}$. For each broad component, the Bayesian Information Criterion is used to compare the broad-plus-narrow fit against a narrow-only fit of the same data ($\Delta\mathrm{BIC} \equiv \mathrm{BIC}_{\rm broad} - \mathrm{BIC}_{\rm narrow}$, with more negative values favouring inclusion of the broad component), and the broad amplitude's significance is computed as the ratio of its posterior median to its posterior standard deviation. 

We include such a broad component for N\,\textsc{iv}]$\lambda$1486. We recover a broad component with $\rm FWHM = 6511^{+2063}_{-1764}$\,km\,s$^{-1}$ in the medium-resolution stack, with $\Delta{\rm BIC} = -27.2$ in favour of its inclusion. Given the large uncertainty on the width and the dependence of $\Delta{\rm BIC}$ on the adopted error spectrum and continuum, we regard this component as tentative and do not use it to draw conclusions - a more thorough analysis will be presented in a separate paper (\"Ubler et al. in prep.). A broad component for \hg will be discussed in \"Ubler et al. (in prep.); here, we only consider a narrow component as we use \hg only for determining the metallicity (see Sec.~\ref{sec:props_metals}). 

We additionally include a subtractive Gaussian component to model known blueshifted absorption features that would otherwise bias the emission-line fit if left unmodelled. Near \ion{O}{3}], the potential low-ionisation \Aliilambda ISM/outflow absorption line \citep{shapley_rest-frame_2003}, which sits only $\sim$4\,\AA\ redward of [\ion{O}{3}]$\lambda$1666, is fit simultaneously with the \oiiiion emission. In our analysis we merely include this as a simple absorption feature and do not give constraints on the actual absorption; this will be discussed in detail in Isobe et al. (in prep.). 
The absorption component has its own fully free velocity offset (since outflow/ISM absorption is commonly blueshifted relative to the systemic redshift and is not expected to sit exactly at either the rest wavelength or the emission-line redshift), its own free width, and a free depth, all constrained simultaneously with the emission-line parameters in the same posterior fit.

Before measuring emission line fluxes, we re-measure the redshift of GN-z11 using the two high-resolution IFU cubes, giving its established redshift of 10.603 \citep{bunker_jades_2023} as a prior. We derive a UV-redshift based on the \nivlambda and \ciiilambda lines of \zUVResults\ and an optical redshift based on the \oiilambda, \neiiilambda, and \hg emission lines of \zOptResults. The slight difference may be due to small intercalibration issues between the dispersers, or to the two sets of lines probing different regions of the galaxy. For what we are concerned here, we use the UV-based redshift for measuring and fitting the UV emission lines, while the optical redshift is applied for deriving optical emission line fluxes and for fitting them.

The resulting emission line fluxes are compiled in Table~\ref{tab:fluxes}, for integrated aperture IFU spectra, medium stacked spectrum, and annuli within the IFU and their fits are shown in Appendix~\ref{app:maps_fits}.
We note that the fluexes reported in the annuli are not deconvolved for PSF; in cases like the NIII] lines, which are consistent with being spatially unresolved, the flux in the annuli likely traces mostly the PSF profile. In principle one could deconvolve the flux from the central PSF contribution, but it is very difficult as the latter is not well determined. We will discuss the implications of this issue when discusing the results.

Previous analyses have found little to no dust detection in GN-z11 \citep[e.g.,][]{bunker_jades_2023,alvarez-marquez_insight_2025}, hence we do not apply any dust correction to our emission line fluxes for the following analyses. 

\graphicspath{{figures/densities/}}

\begin{figure*}
  \centering

  \includegraphics[width=0.49\textwidth]{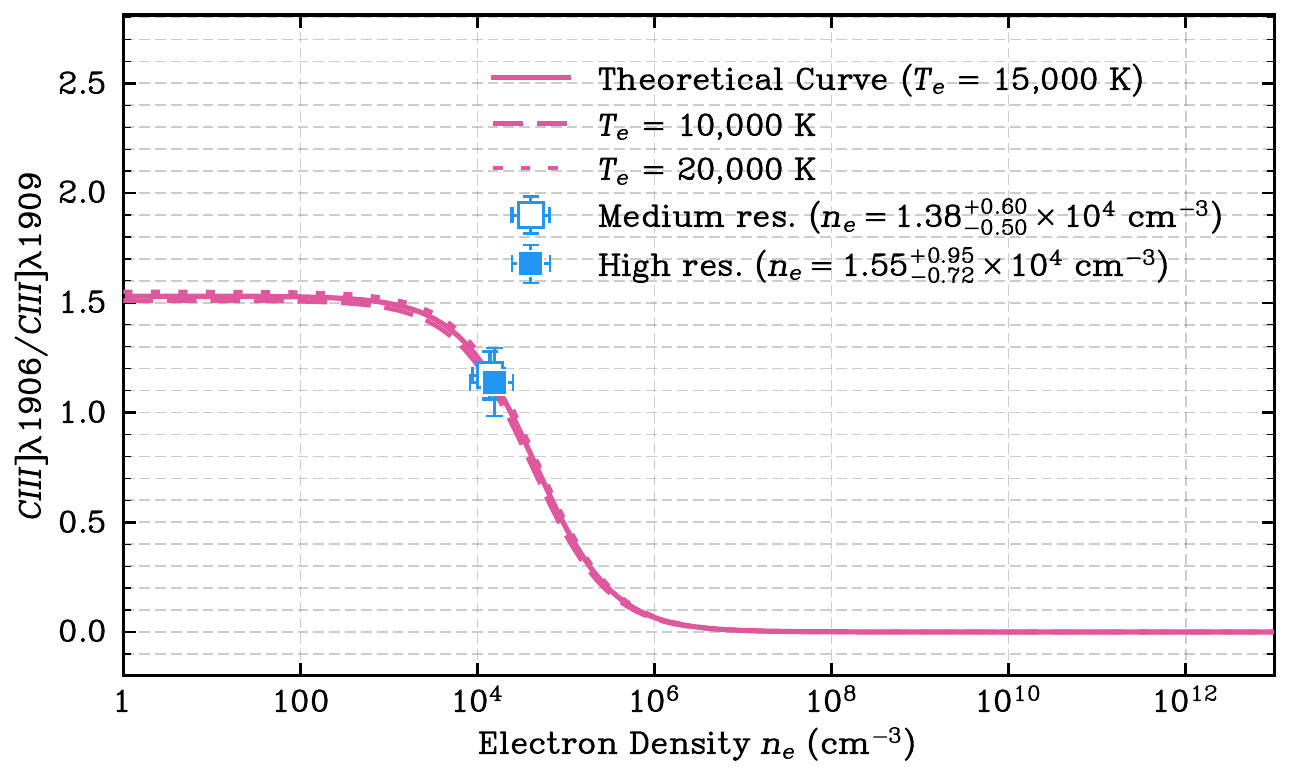}\hfill
  \includegraphics[width=0.49\textwidth]{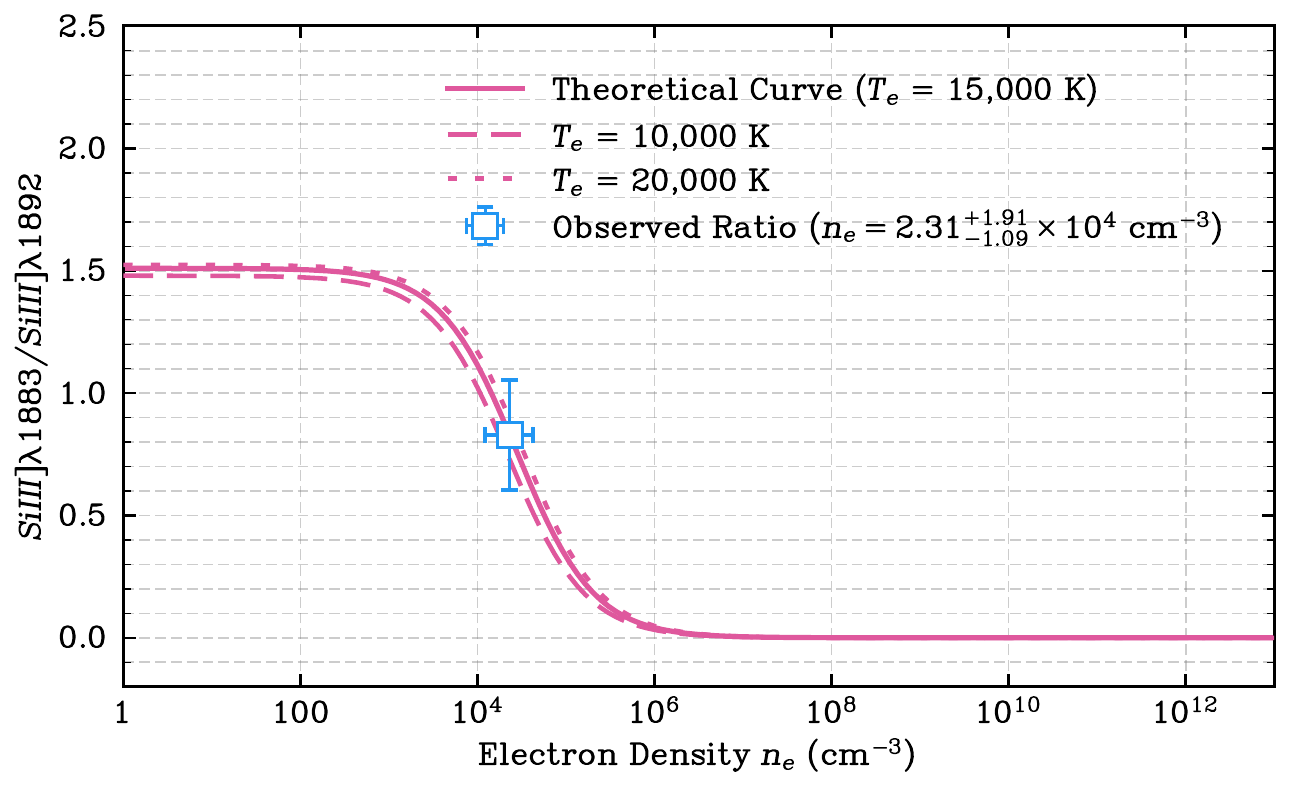}

  \vspace{4pt}

  \includegraphics[width=0.49\textwidth]{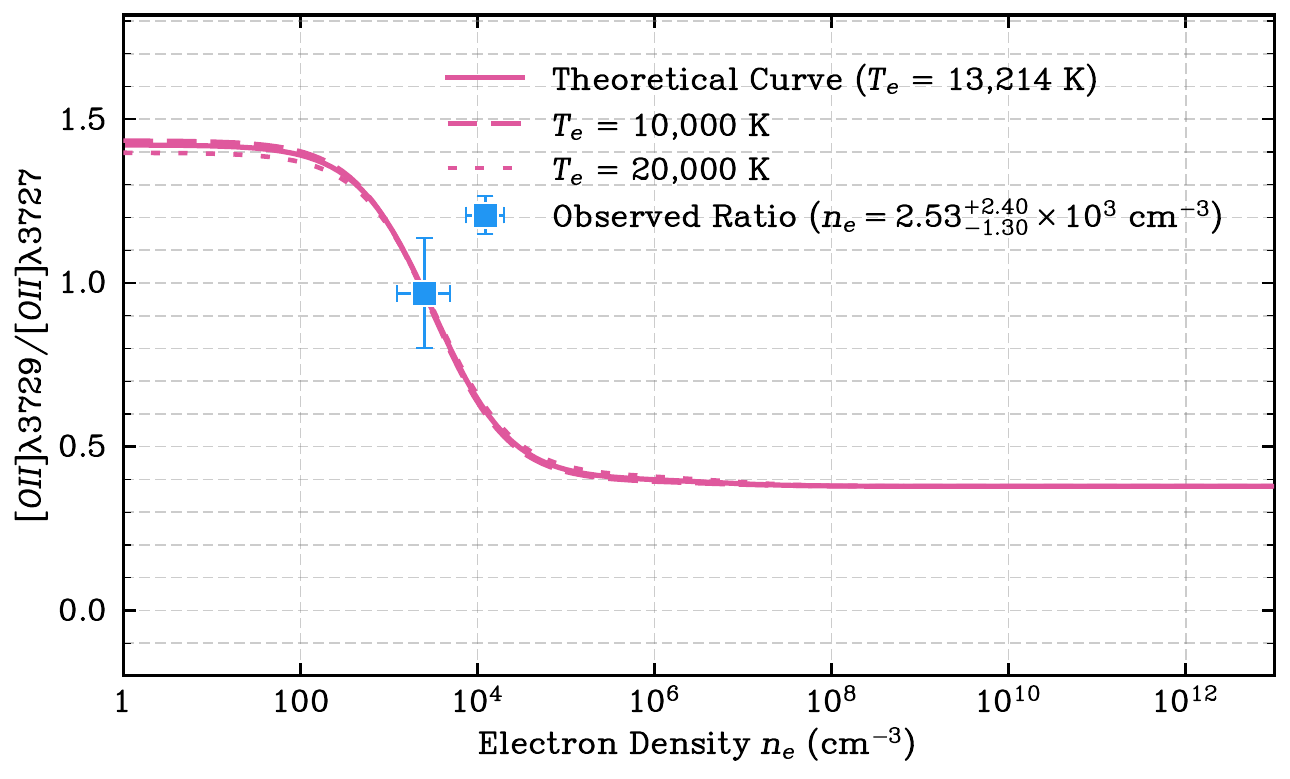}\hfill
  \includegraphics[width=0.49\textwidth]{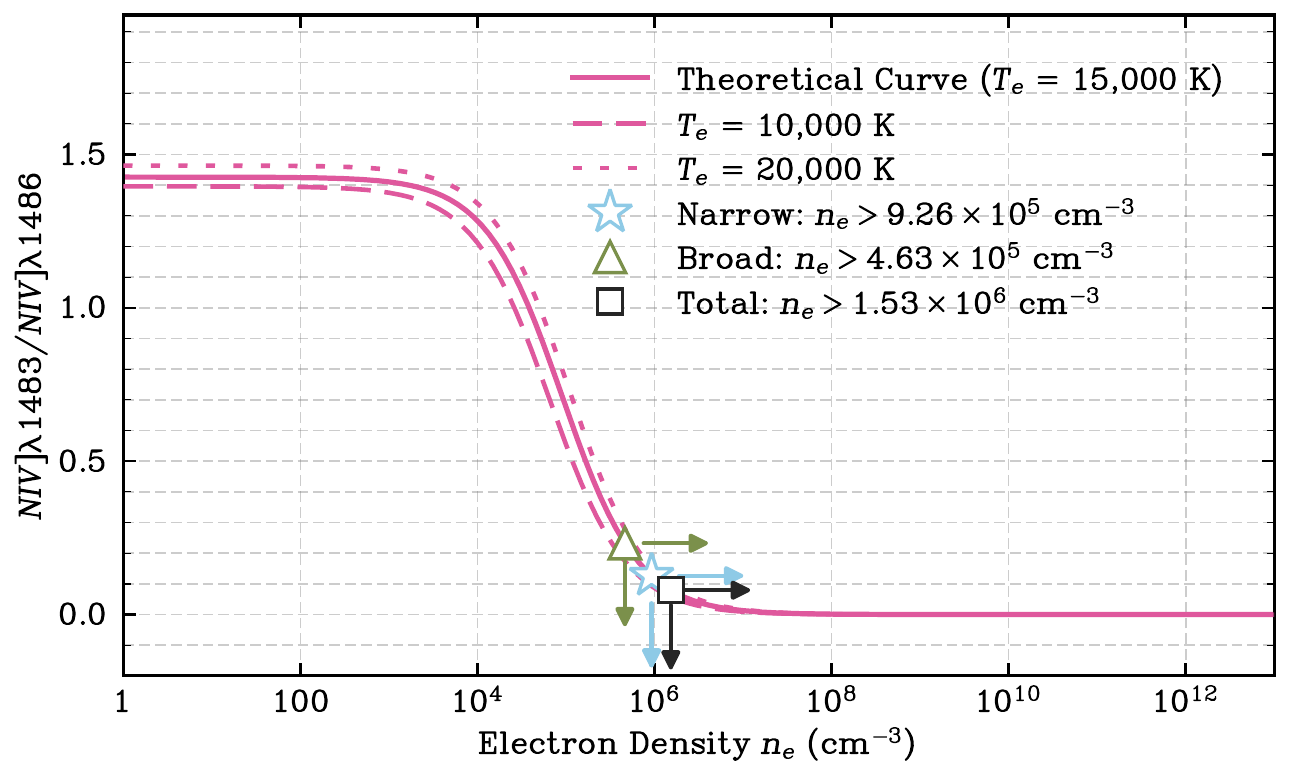}

  \caption{Electron density diagnostics used in Section~\ref{sec:results_density}:
  \ciiilambda (medium and high   resolution), \siiiilambda (medium), \oiilambda   (high), and the   \nivlambda (narrow, broad and total components; medium). \niv is shown as lower/upper limits, indicating that our measurements are upper limits on the ratio and, conversely, lower limits on the electron densities. Each panel shows the theoretical line-ratio curve at the adopted $T_e$ and the measured ratio(s) with $1\sigma$ errors, while upper/lower limits are at 3$\sigma$; hollow markers are medium-resolution measurements and filled markers high-resolution ones. Per theoretical curve, we include two additional curves with different $T_e$ to highlight that these measurements are independent from the assumed temperature.}
  \label{fig:densities}
\end{figure*}

\section{Electron densities in GN-z11}\label{sec:densities}

\subsection{Density diagnostics}\label{sec:props_density}

The UV \niv\ doublet, \niii\ multiplet, \ciii\ doublet, and \siiii\ doublet, together with the optical \oii\ doublet, are widely used as diagnostics of electron density $n_e$ \citep[e.g.,][]{mingozzi_classy_2022, senchyna_gn-z11_2024, topping_aurora_2025, maiolino_small_2024, topping_deep_2025}, since the flux ratios within each doublet/multiplet depend sensitively on electron density through the differing critical densities of the transitions involved, while being less sensitive to temperature. For each diagnostic, we use \textsc{PyNeb} \citep{luridiana_pyneb_2015} to compute the theoretical emissivity ratio as a function of $n_e$ at a fixed electron temperature, and derive $n_e$ by interpolating the observed line ratio, together with its uncertainty, onto this curve. For the inferred \oii density we derive the \oii temperature from the measured \oiii temperature using the relation from \citet{cataldi_marta_2025} (see Section~\ref{sec:simcloud_oiii}). \ciii, \siiii, \niii, and \niv all assume a fixed electron temperature of $T_e = 15,000$~K, consistent with the \TempOIIIBest \ measured for \oiii in Section~\ref{sec:simcloud_oiii} and with previous estimates of $13{,}000$--$14{,}000$~K \citep{alvarez-marquez_insight_2025, chen_spurs_2026, nakane_why_2026}; the inferred densities do not change significantly assuming different temperatures within these ranges.

We will note that assuming that the transitions from the same ionic species, but with different critical densities, come from the same regions is most likely inadequate. Therefore, in Section~\ref{sec:simclouds_niii} we will also derive densities for \niii by implementing a more realistic scenario in which clouds of different densities contribute to the observed ratios.

In Section~\ref{sec:simcloud_oiii} 
we will also treat separately the determination of the densities for the \oiiiion transition, given their simultaneous dependence on temperature.

\subsection{A broad range of densities from \oii, \ciii, \siiii, and \niv}\label{sec:results_density}

In this section, we describe the different results for density measurements, which provide varying values depending on which ion and emission line ratio is used. In the next section, we discuss transitions that require a more complex analysis.

The bottom-left panel of Fig.\ref{fig:densities} shows the \oiilambda doublet ratio, measured from the high-resolution IFU data, as a function of density. The measured value gives \OIIHighDensity $\rm cm^{-3}$, which is one of the lowest densities measured in this analysis. 

For the \ciiilambda, we can use either the medium-resolution or the high-resolution grating data. The former has higher S/N, but the doublet is only marginally resolved, while the latter allows the doublet to be fully resolved, but at the expense of S/N. In any case, as illustrated in the upper-left panel of Fig.\ref{fig:densities}, we obtain consistent densities from the two measurements; specifically: \CIIIMediumDensity $\rm cm^{-3}$ from the medium resolution data, and \CIIIHighDensity $\rm cm^{-3}$ from the high resolution data. It is already clear that these values are substantially larger than those inferred from \oii. We will see in Section~\ref{sec:density_grad} that the \ciii density can be spatially resolved, with a mild, potential gradient. 

As shown in the upper-right panel of Fig.\ref{fig:densities}, the \siiiilambda\ doublet gives a density similar to that inferred from the \ciii doublet, albeit slightly higher; specifically: \SiIIIMediumDensity $\rm cm^{-3}$.

Finally, for the \niv doublet, which is extremely compact and spatially unresolved, we are only able to estimate a lower limit on the ratio (using the medium-resolution stack), due to the undetected $\rm N\ \text{\sc iv}] \lambda 1483$ line, which results in a lower limit on the density (bottom-right panel of Fig.\ref{fig:densities}). As mentioned, the NIV] has a weak broad component, so the inferred lower limit on the  density depends on whether this component is included or not. However, the 3$\sigma$ lower limit is always around $10^6\rm~cm^{-3}$.

The results obtained in this section are also summarised in Table~\ref{tab:results}.

\subsection{\niii: Both extremely high and very low densities}\label{sec:density_niii}

\begin{figure}
    \centering
    \includegraphics[width=\linewidth]{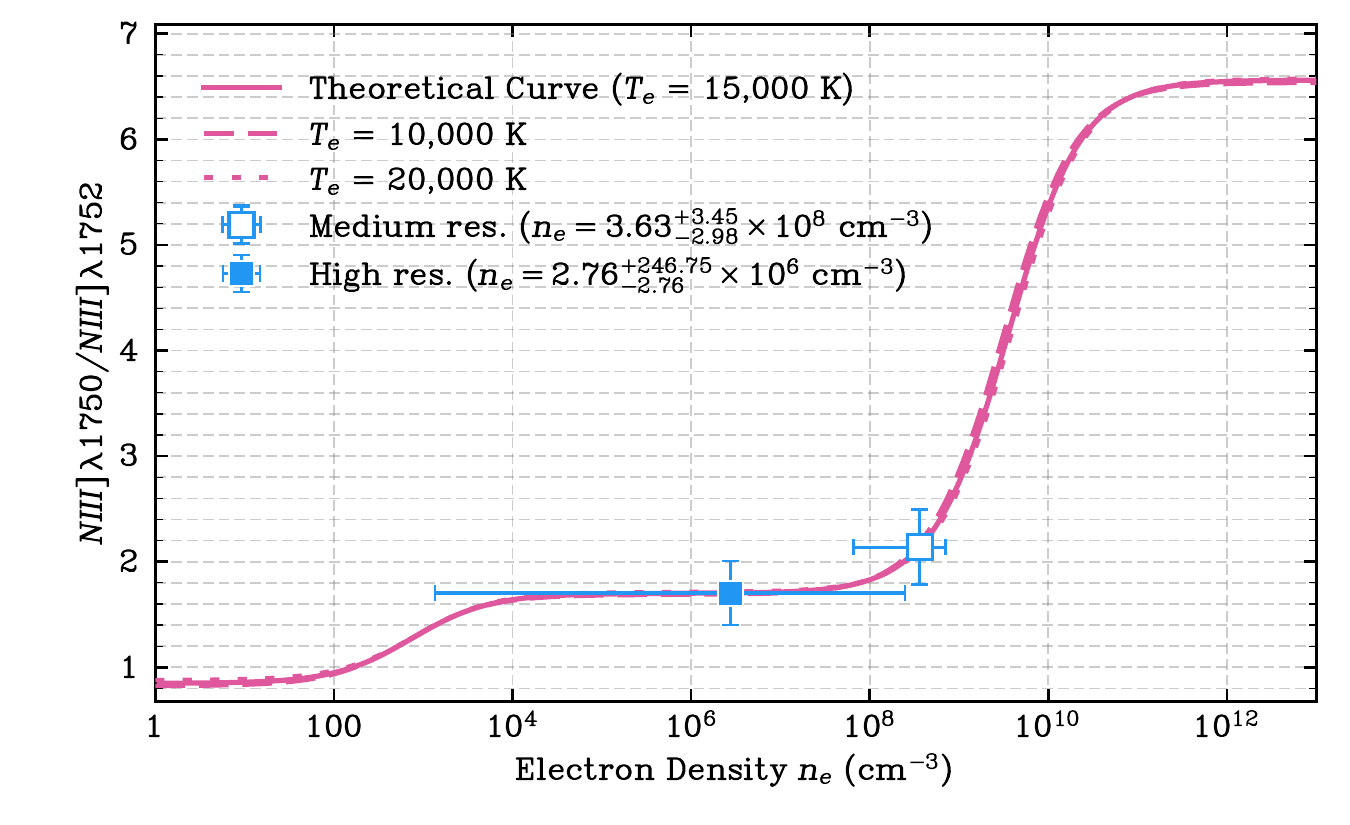}
    \includegraphics[width=\linewidth]{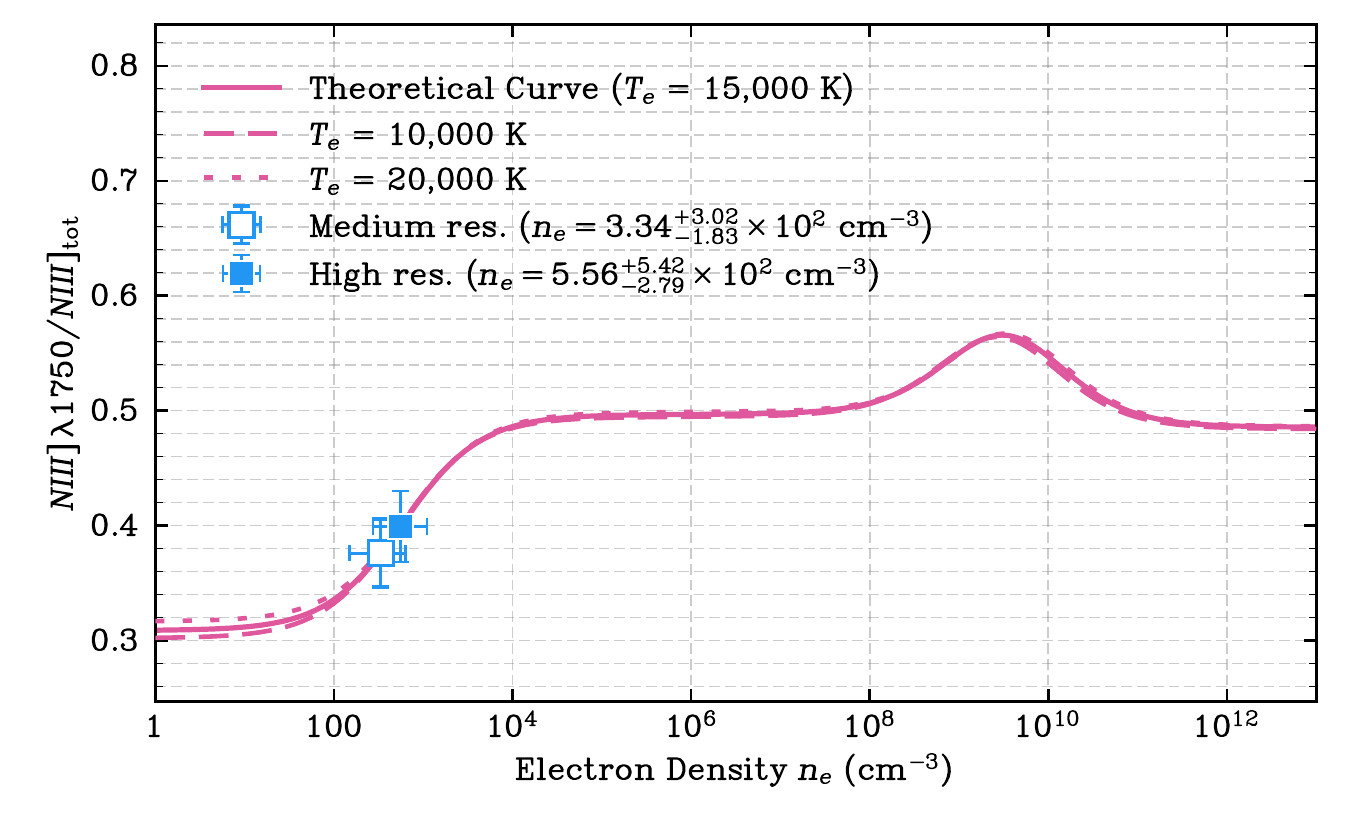}
    \includegraphics[width=\linewidth]{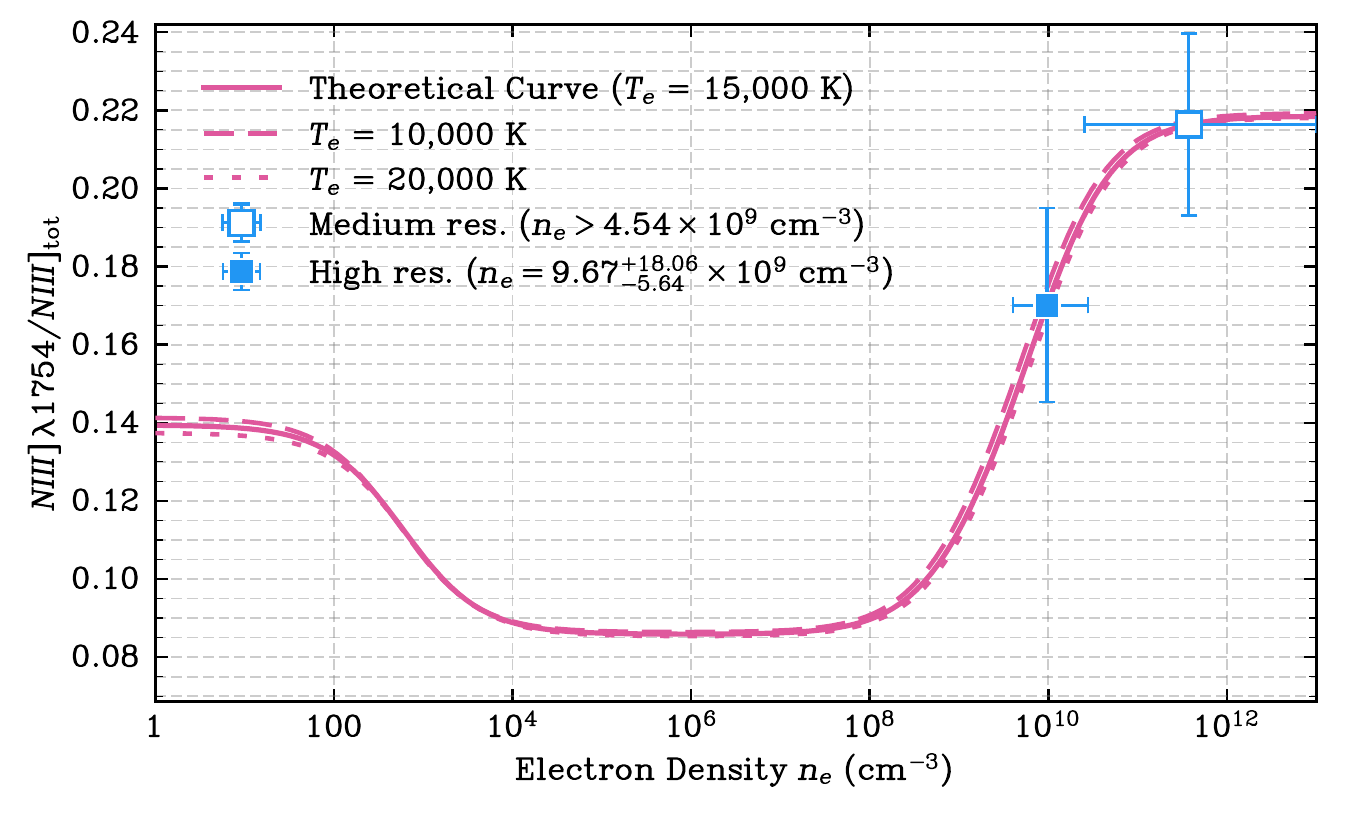}
    \caption{Electron density diagnostics for the three different (and independent) \niii ratios: $I(1750)/I(1752)$, $I(1750)/I(\rm total)$, and $I(1754)/I(\rm total)$. Each panel shows the theoretical line-ratio curve at a $T_e = 15,000$~K and the measured ratios from medium (hollow squares) and high (filled squares) resolution data with their associated 1$\sigma$ errors. For each theoretical curve, we include two additional curves with different $T_e$ to highlight that these measurements are independent of the assumed temperature. The medium resolution $I(1754)/I(\rm total)$ result is shown as the 3$\sigma$ lower limit.}
    \label{fig:NIII_densities}
\end{figure}

\begin{figure}
    \centering
    \includegraphics[width=\linewidth]{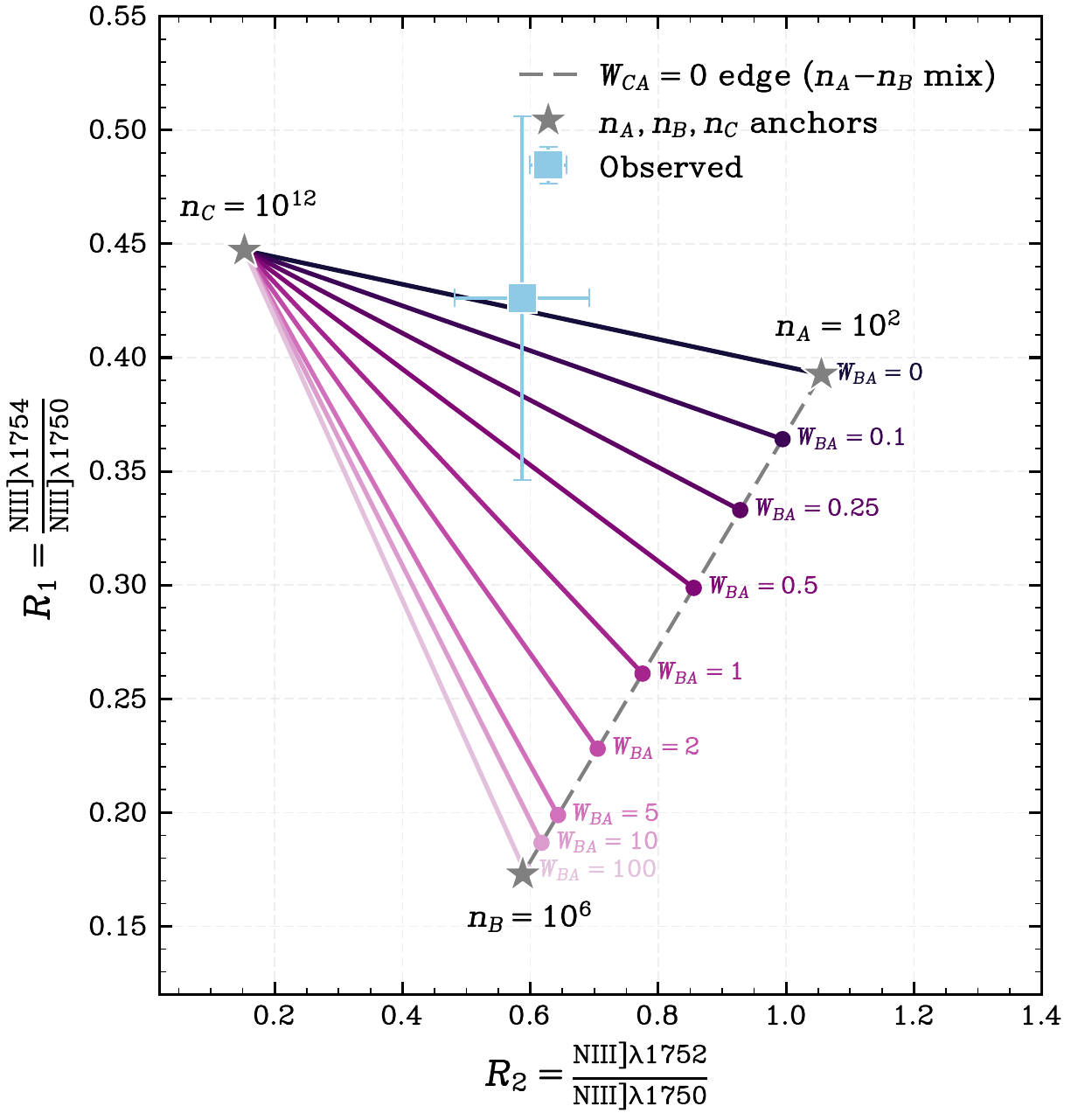}
    \caption{Diagnostic diagram using $\rm R_1={\rm N\textsc{iii}}]\lambda1754/{\rm N\textsc{iii}}]\lambda1750$ and $\rm R_2={\rm N\textsc{iii}}]\lambda1752/{\rm N\textsc{iii}}]\lambda1750$ to explore the mixing of clouds with different densities. Gray stars mark the three reference densities, $\rm n_A=10^2$, $\rm n_B=10^6$, and $\rm n_C=10^{12}\,{\rm cm^{-3}}$. Solid curves trace the ratios predicted by the mixture model for a fixed value of the clouds' weights ratio $w_{BA}=w_B/w_A$ (see text), while $w_{CA}=w_C/w_A$ is ranged from zero to a large value. All curves converge to the $n_C$ anchor as $\rm w_{CA}\to\infty$. The dashed line marks the $w_{CA}=0$ edge, meaning mixtures of $n_A$ and $n_B$ gas alone. The observed ratios from the high-resolution spectrum (light blue square, with $1\sigma$ error bars) fall outside the region bounded by the $w_{CA}=0$ curve, indicating that contribution of very high density gas (along with low density gas) is needed to explain the NIII] multiplet.}
    \label{fig:NIII_R1R2_simclouds}
\end{figure}

\begin{figure*}
    \centering
    \includegraphics[width=\linewidth]{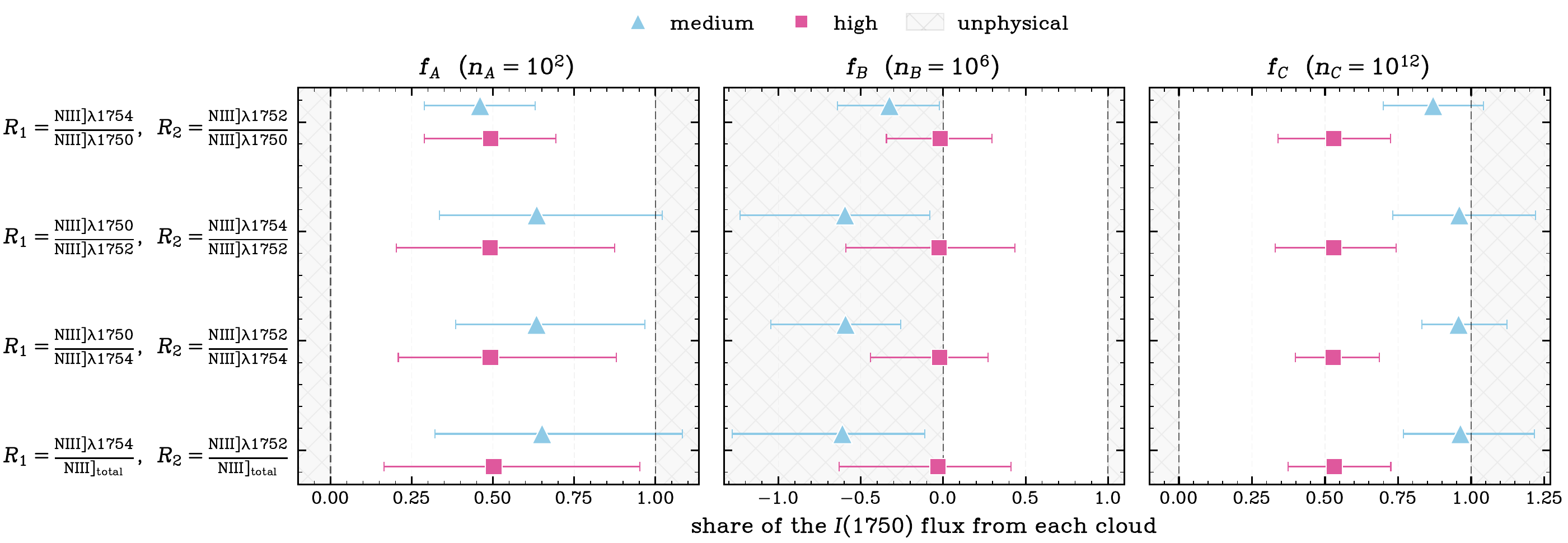}
    \caption{Fraction of the $I(1750)$ flux contributed by each simulated cloud,
    for $n_A=10^2$ (left), $n_B=10^6$ (middle) and $n_C=10^{12}\,\mathrm{cm^{-3}}$ (right). Rows show the results using the four possible ratio pairings, and colours and markers show the medium (blue triangles) and high (pink squares) resolution data. Points are the Monte Carlo medians and error bars the 16th--84th percentile ranges. A physical mixture requires $0\le f_X\le1$, so the hatched regions outside this range are unphysical. These results confirm that the NIII] multiplet requires significant contribution from both low and very high density gas clouds.}
    \label{fig:NIII_flux_simclouds}
\end{figure*} 

\subsubsection{Multiple density measurements}

The \niiilambda\ quintet, which is also extremely compact and spatially unresolved, highlights most starkly how sensitive the inferred density is to which pair of transitions is used. 

As mentioned, out of the five transitions in the \niii multiplet only three are independent. N\,{\sc iii}]$\lambda$1754 and N\,{\sc iii}]$\lambda$1748 arise from the same upper level, hence their ratio is fixed, and this is also the case for the N\,{\sc iii}]$\lambda$1752 and N\,{\sc iii}]$\lambda$1746 transitions.

We separately use the high- and medium-resolution spectra, illustrating that they independently provide consistent results. Note that, for the high-resolution gratings we chose an aperture of $\rm r=2$ pix (opposed to the standard 4 pix aperture we use otherwise), to maximize the S/N given the compactness of the \niii emission.

As illustrated in Figure~\ref{fig:NIII_densities},
the different lines in this multiplet give drastically different densities, as discussed below.
Using the $I(1750)/I(\rm total)$ ratio, we obtain a comparatively low and well-constrained density of \NIIIMediumDensityLow and \NIIIHighDensityLow $\rm cm^{-3}$, from medium- and high-resolution gratings, respectively, as illustrated in Fig.~\ref{fig:NIII_densities}; this is consistent with the value inferred from the same ratio by \citet{nakane_why_2026}, and consistent with the low-density regime traced by \oii above.  In contrast, the $I(1750)/I(1752)$ ratio implies a substantially higher density: \NIIIHighDensityIntermediate $\rm cm^{-3}$ from the high resolution grating. The $I(1754)/I(\rm total)$ ratio pushes the inferred density to even higher values: \NIIIHighDensityTotal from the high resolution grating, and \NIIIMediumDensityHigh ($3\sigma$ lower limit)\footnote{This lower limit does not actually come from a lower limit on the $I(1754)/I(\rm total)$ ratio, as the latter is actually a measurement with errobars, enclosing the density saturation limit; we have therefore taken the latter value minus three times the $1\sigma$ error on ratio, to estimate the $3\sigma$ lower limit on the density.} from the medium resolution grating; these are densities typical of the Broad Line Region (BLR) of AGN. We note that the $I(1754)/I(\rm total)$-based measurement is consistent with the extreme densities independently implied by \nivlambda. We note that \cite{chen_spurs_2026} report a value of the $I(1754)/I(\rm total)$ ratio that is lower than obtained by us both with the high- and medium- resolution gratings; this is likely because they used the redshift based on the optical \neiii and \hg lines (from G395M) -- as discussed in Section~\ref{sec:props_EL}, the optical-derived redshift is likely inadequate for fitting the UV lines in G235H and G235M.

The physical origin for the inferred orders-of-magnitude spread in densities within a single multiplet is likely a direct consequence of each line pair having a different critical density, and therefore a different range of $n_e$ over which it is actually sensitive. As shown in Figure~\ref{fig:NIII_densities}, the $I(1754)/I(\mathrm{total})$ ratio saturates at high density, which is why the observed flux ratio constrains only a lower limit opposed to a precise value. However, this alone does not explain the spread: $I(1750)/I(\mathrm{total})$ lies on the sensitive part of its curve and gives a density orders of magnitude below that lower limit, so the lines appear to trace gas of different densities. In the next section we develop a more realistic, multi-density modelling of the \niii emission, which can constrain the contribution by different clouds to the multiplet transitions.

\subsubsection{Multi-density mixture model}\label{sec:simclouds_niii}

The typical assumption of a single electron density is a simplification. The actual emission we observe from a galaxy, or a region within a galaxy, is the luminosity-weighted sum over gas spanning a range of densities.
In order to test how much this influences results for our density diagnostics, we apply a simplified approach of modelling the observed fluxes as a mixture of three simulated clouds of three fixed, separate densities ($n_A < n_B < n_C$). Each associated fixed density is accompanied by a line emissivity $\varepsilon_\lambda(n)$, which we compute using \textsc{PyNeb} \citep{luridiana_pyneb_2015}, and the total flux of that line can be expressed as: 
\begin{equation}
    F_\lambda = \sum_{X=A,B,C} W_X \, \varepsilon_\lambda(n_X),
\end{equation}
where $W_X$ is the weight of cloud at density $X$. Dividing by $W_A$, two observed line ratios $R_1$ and $R_2$ give two linear equations for the two unknown weight ratios $W_B/W_A$ and $W_C/W_A$, which we solve, propagating the uncertainties via MCMC. The mixture is physically meaningful only if both weights are non-negative. If the observed ratios lie outside the region constrained by any non-negative mixture, no combination of these clouds reproduces them. We use this to investigate (i) whether the data require a dense component beyond a single-density solution, and (ii) how much of each line's flux that component contributes.

For each ratio combination, we compute the emissivity of each line at a fixed electron temperature and at three representative densities, chosen to span the low-density limit, an intermediate density, and the high-density limit of the diagnostic, in our case $10^2$, $10^6$, and $10^{12}$ $\rm cm^{-3}$ at an electron temperature of 15,000 K. All lines of the \niii ion arise from the same upper term and are therefore independent of temperature: adopting different $T_e$ does not change the reported results. We refer to gas at each of these three densities as three separate clouds, labelled A (lowest density), B (intermediate), and C (highest). 

Figure~\ref{fig:NIII_R1R2_simclouds} shows the line ratio diagnostic plane in the case of $R_1 = I(\text{N\,{\sc iii}]}\,\lambda1754)/I(\text{N\,{\sc iii}]}\,\lambda1750)$ versus $R_2 = I(\text{N\,{\sc iii}]}\,\lambda1752)/I(\text{N\,{\sc iii}]}\,\lambda1750)$, together with a sparser example of the mixture grid we employ in our analysis. The three grey stars indicate the ratios predicted for each simulated cloud (A, B, C). A mixture of these clouds produces ratios that are a weighted combination of these clouds; every non-negative mixture lies within the triangle grid and the position within the triangle is set by the weight ratios $W_{BA}=W_B/W_A$ and $W_{CA}=W_C/W_A$. The dashed gray line connects $n_A$ to $n_B$ for the case $w_{CA} = 0$, meaning that there is no contribution from the highest density gas. Each coloured line holds $w_{BA}$ fixed while increasing $w_{CA}$ from 0 to infinity. $w_{BA}=0$ would indicate a mixture of the lowest and highest density clouds.

The observed flux ratios of GN-z11 (blue square) are located within the triangle; a non-negative mixture of the three clouds can reproduce our observations, however, uncertainties are large. The observational point sits close to the $w_{BA}=0$ line and between $n_C$ and $n_A$, meaning that the \niii multiplet clearly indicates the presence of both low and very high density clouds, while the intermediate density clouds provide a secondary contribution, possibly even consistent with not contributing at all. We have repeated the same test for the other \niii ratios combinations, and verified that the inferred density structure of the gas remains consistent regardless of which \niii lines are used to probe it. 

Because the weight ratios depend on the chosen anchor densities, we also express the solution as the fractional contribution to the \niiilambda line flux from each family of clouds. Figure~\ref{fig:NIII_flux_simclouds} shows this fractional contribution for each family of clouds, for both the medium and high resolution measurements, and indicating negative solutions and solutions requiring contribution larger than one, i.e. non-physical solutions, as hatched regions. In the high-resolution data, which we consider as better constrained as the \niii quintet is not well resolved in the medium resolution data, we find consistent results for all tested ratio parts: there is a near equal contributions from $n_A$ and $n_C$, while $n_B$ does not contribute significantly, although a contribution of up to $\sim 30\%-40\%$ would still be consistent with the data (i.e. within its 1$\sigma$ uncertainty). Thus, it appears, that the Nitrogen emission in GN-z11 can essentially be explained using only a combination of low ($10^2\rm~cm^{-3}$) and high ($\sim10^{12}\rm~cm^{-3}$) densities. 

We have repeated the same analysis but with $n_C = 10^{10}$ in Appendix~\ref{sec:app_sim_clouds} and again find that a mixture of low and high density gas is needed while the intermediate density does not give any physical weights. Nonetheless, Figure~\ref{fig:sim_clouds_example_app} highlights, that with $n_C=10^{10}$, the observed flux ratios lie outside the non-negative weight solution grid, indicating that an even higher density is needed, which is consistent with our $n_C = 10^{12}$ results.

\subsection{\oiii: Temperature and Density}\label{sec:density_oiii}

In contrast to \niii, the OIII lines we use arise from levels with very different excitation energies. Their ratios therefore scale roughly as $\exp(-\Delta E/kT_e)$ and change by about an order of magnitude between 10,000~K and 30,000~K, much more than they respond to density. We therefore cannot adopt a fixed $T_e$ here, and instead repeat the mixture analysis over a grid of temperatures and ask which $T_e$ allows a physical mixture to reproduce the observed ratios.

\subsubsection{Self-consistent Method}\label{sec:selfdensity_oiii}

\begin{figure}
    \centering
    \includegraphics[width=\linewidth]{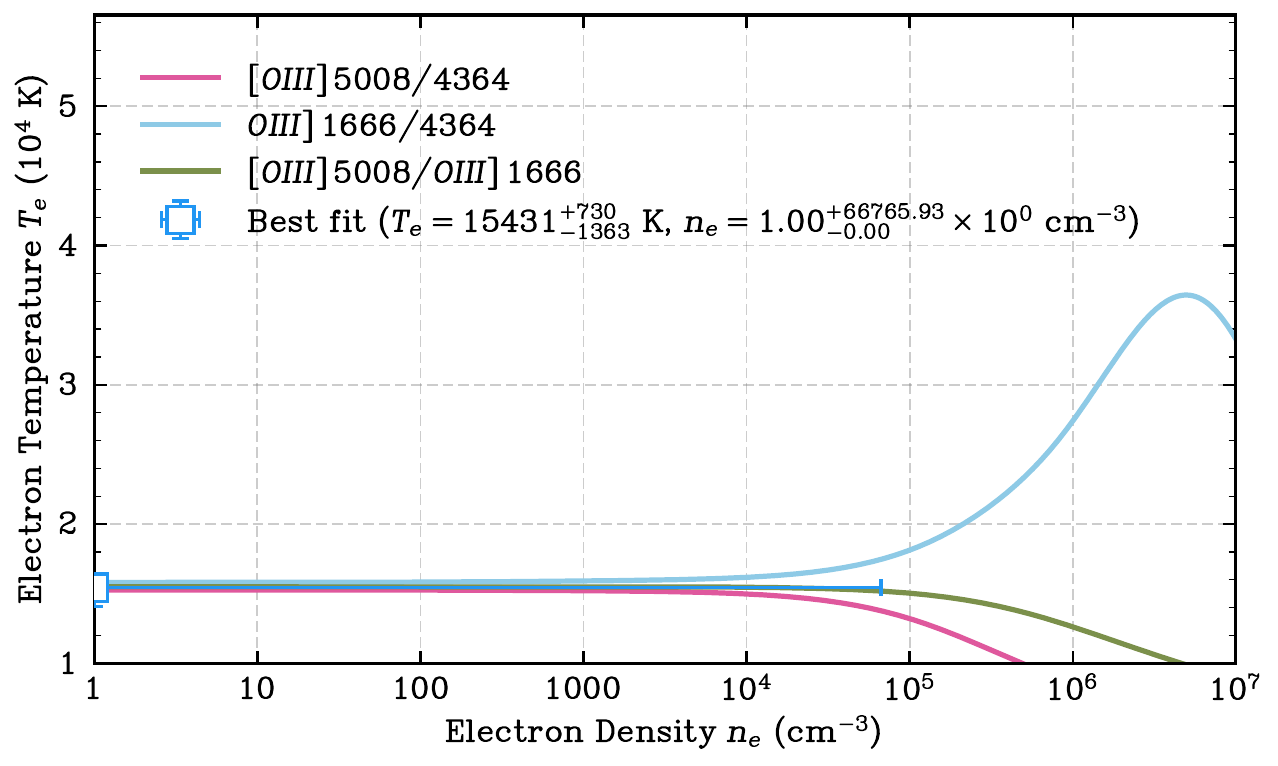}
    \caption{Self-consistent method presented in \citet{arellano-cordova_self-consistent_2026, hsiao_optical_2026} using \oiiicombilambda to constrain $n_e$ and $T_e$ simultaneously. Our fit does not converge on a best fit $n_e$: we can only give a $1\sigma$ limit. Nonetheless, the fit converges to a temperature of \TempOIIIIHsiao.}
    \label{fig:OIII_density}
\end{figure}

Via the self-consistent method from \citet{arellano-cordova_self-consistent_2026,hsiao_optical_2026} applied using \oiiicombilambda, we are able to only constrain an electron temperature of \TempOIIIIHsiao, but the fit does not converge on a meaningful solution for $n_e$ and we can only provide a 1$\sigma$ upper limit of $\sim 7 \times 10^{4}\rm~cm^{-3}$ (Fig.~\ref{fig:OIII_density}). Therefore, we also constrain both $T_e$ and $n_e$ via our approach of three clouds of varying densities as presented in Section~\ref{sec:simcloud_oiii}.

\subsubsection{Density and Temperature Modelling}\label{sec:simcloud_oiii}

\begin{figure}
    \centering
    \includegraphics[width=\linewidth]{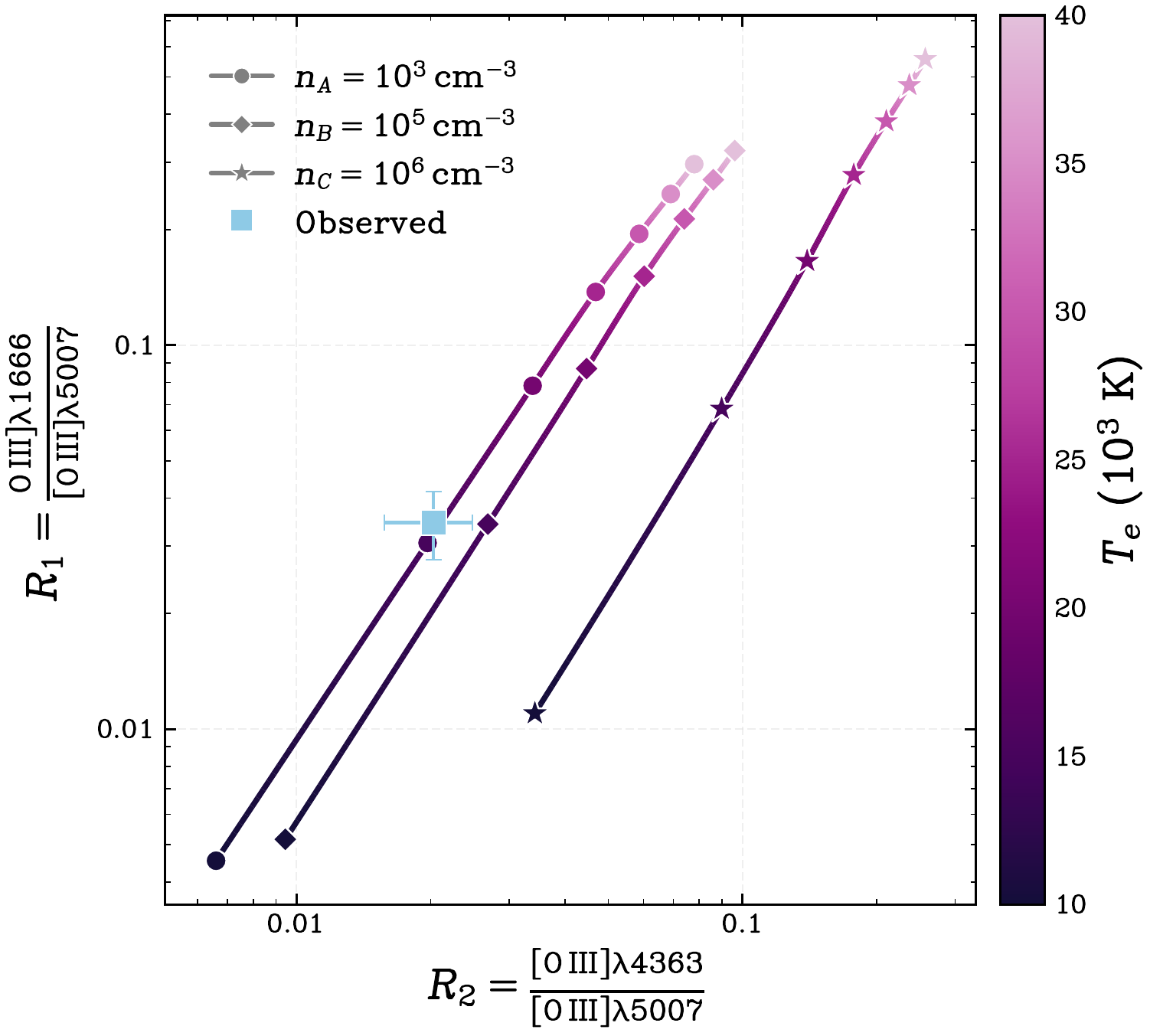}
    \caption{Line-ratio diagram for $R_1 = I(OIII]1666)/I([OIII]5007)$ versus $R_2 = I([OIII]4363)/I([OIII]5007)$. Each curve is the prediction for a single-density gas as the electron temperature varies over $T_e = 10$--$40$\,kK (colour). Line style and marker represent the density: the three anchor densities of the simulated clouds, $n_A = 10^3$, $n_B = 10^5$, and $n_C = 10^6\,\mathrm{cm^{-3}}$. Markers indicate $T_e = 10$, 15, 20, 25, 30, 35, and 40\,kK along each curve. The $10^3$ and $10^5\,\mathrm{cm^{-3}}$ curves nearly coincide because both ratios are insensitive to density below the critical density of \oiiilambda. Our observed ratios are shown as the blue square with $1\sigma$ uncertainties. This plot highlights that our measurements lie on the low-density curves at $T_e \approx 15,000$\,K.}
    \label{fig:OIII_simclouds_R1R2}
\end{figure}

We adopt a method similar as that adopted for the \niii modelling, but in this case we also vary the temperature. Specifically, we adopt temperatures ranging between 10--40 kK and electron densities of $n_A =  10^3$, $n_B = 10^5$, and $n_C = 10^6 \ \mathrm{cm^{-3}}$, but otherwise adopt the same methodology as for \niii. We set the highest-density anchor, $n_C$, to approximately the critical density of \oiiilambda, the lowest among the oxygen lines used here. Figure~\ref{fig:OIII_simclouds_R1R2} shows the line-ratio plane. Each track represents a different density anchor ($n_A$, $n_B$, and $n_C$)  and covers the whole range of temperatures. 

Our observed ratios are most compatible around a temperature of $T_e \approx 15,500$ K, and sits closely to the $n_A$ track. At the best temperature, the observed point is far from the $n_C$ anchor, meaning that only a small fraction of the emission can come from the $n_C =  10^7\ \mathrm{cm^{-3}}$ component. Since anything below $n_A$ becomes indistinguishable in this plane, the data constrain the density only through an upper limit. 

Next, we ask which temperatures allow a physical mixture of the three clouds to reproduce the observed ratios. At each test temperature we compute the predicted ratios $R_1$ and $R_2$ for every non-negative combination of the three clouds, parametrised by the emission-measure fractions $f_A + f_B + f_C = 1$ (in steps of 0.005), as in how much gas is in each density clouds, and compare them to the observed values,
\begin{equation}
\chi^2 = \left(\frac{R_1^{\rm model} - R_1^{\rm obs}}{\sigma_{R_1}}\right)^2 + \left(\frac{R_2^{\rm model} - R_2^{\rm obs}}{\sigma_{R_2}}\right)^2 .
\end{equation}
At each $T_e$ we keep the model with the smallest value over all mixtures, $\chi^2_{\min}(T_e)$, which measures how well the best physical mixture at that temperature can reproduce the data. As only two ratios are measured, the fractions themselves are not fully determined, and the temperature presented here is merely constrained by checking whether the observed point lies inside the region reachable by the three clouds.

\begin{figure*}
    \centering
    \includegraphics[width=\linewidth]{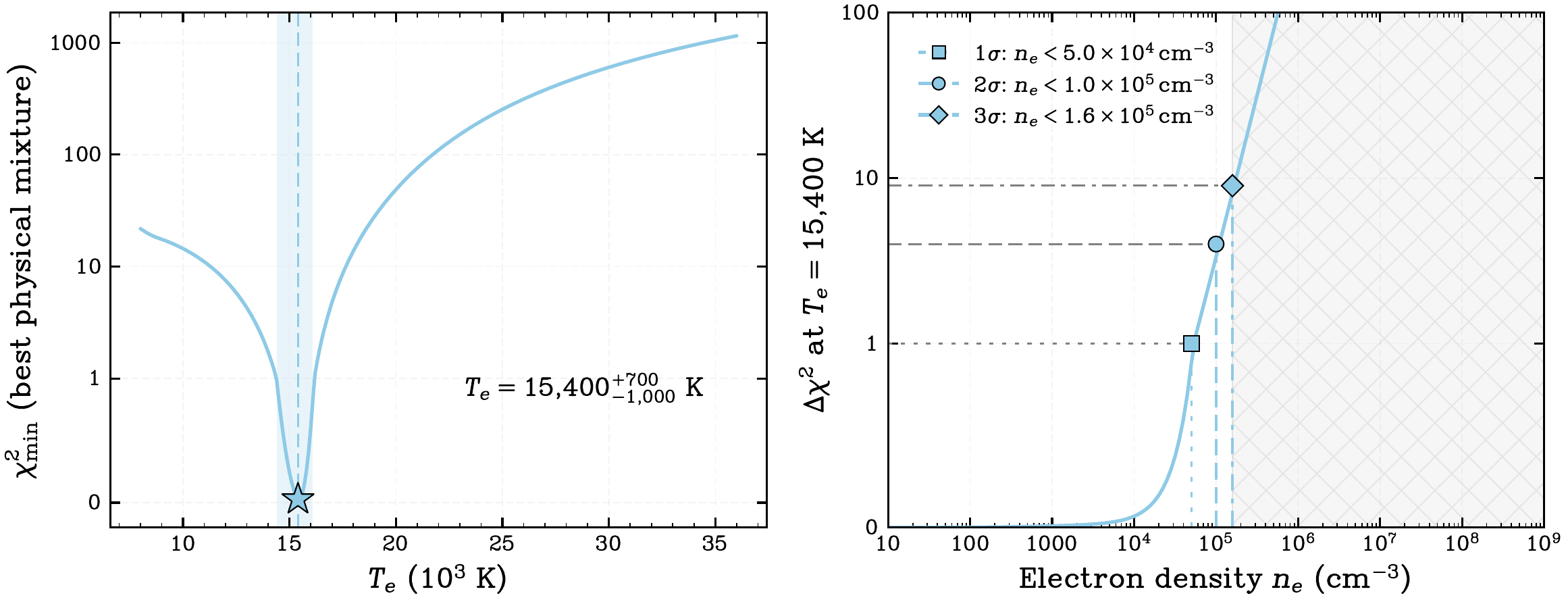}
    \caption{Constraints on the electron temperature and density from the ratios $I(OIII]1666)/I([OIII]5007)$ and $I([OIII]4363)/I([OIII]5007)$. \textit{Left:} minimum $\chi^2$ between the observed ratios and the best non-negative mixture of the three simulated clouds ($n=10^3$, $10^5$ and $10^6\,\mathrm{cm^{-3}}$), as a function of $T_e$. The star marks the minimum ($T_e=15{,}400$\,K) with the shaded band showing range with $\Delta\chi^2<1$ ($15{,}400^{+700}_{-1{,}100}$\,K). \textit{Right:} $\Delta\chi^2$ for a single-density gas as a function of $n_e$, at the best-fit temperature $T_e=15{,}600$\,K. Dotted, dashed and dash-dotted lines mark the $1\sigma$, $2\sigma$ and $3\sigma$ limits ($\Delta\chi^2=1$, 4 and 9), corresponding to $n_e<5.0\times10^4$, $1.0\times10^5$ and $1.6\times10^5\,\mathrm{cm^{-3}}$. The hatched region is excluded at $>3\sigma$. The data do not constrain $n_e$ below $\sim10^4\,\mathrm{cm^{-3}}$, so only an upper limit is obtained.}
    \label{fig:OIII_T_and_density}
\end{figure*}

The left panel of Figure~\ref{fig:OIII_T_and_density} shows $\chi^2_{\min}$ as a function of $T_e(\text{[O\,{\sc iii}]})$. There is a clear minimum at $T_e = 15{,}600$\,K, where the observed ratios are reproduced almost exactly ($\chi^2_{\min} \approx 0$), meaning that a combination of temperature and densities can reproduce the observed O\,{\sc iii} line ratios. At cooler temperatures the $R_2$ values of all three clouds lie below the observed value, and at hotter temperatures above it, meaning that the observed point lies outside the region spanned by the three clouds and no non-negative mixture can reproduce the data. The range with $\Delta\chi^2 = \chi^2_{\min} - \chi^2_{\min,{\rm best}} < 1$ (i.e. the $1\sigma$ interval) gives $T_e = 15{,}600^{+700}_{-1{,}100}$\,K. Our measurement is consistent within 1$\sigma$ with previous measurements of $13,000-14,000\ \rm K$  \citep{alvarez-marquez_insight_2025, chen_spurs_2026} and with the $16,100\ \rm K$ of \citet{nakane_why_2026}. At this temperature the best-fitting mixture contains no emission from the $n_C = 10^7\,\mathrm{cm^{-3}}$ cloud ($f_C = 0$), meaning the observed ratio can be explained by the two lower-density clouds. The data cannot, however, determine how it is divided between them. Both $n_A = 10^3$ and $n_B = 10^5\,\mathrm{cm^{-3}}$ lie below the critical density of \oiiilambda, and the line ratios they predict at this temperature differ by less than our measurement uncertainties. Any split between the two is therefore acceptable, and only their sum $f_A + f_B$ is constrained. Nonetheless, a small contribution from a dense component is allowed by the data but not required to reproduce the observed ratios, consistent with the upper limits on a single density derived below.

\suppressfloats[t]

To constrain the density, we then consider what single electron density reproduces the observed ratios. The right panel of Figure~\ref{fig:OIII_T_and_density} shows $\Delta\chi^2$ for a single-density gas at the best fit $T_e = 15{,}600$\,K as a function of $n_e$, relative to its minimum. For $n_e \lesssim 10^4\,\mathrm{cm^{-3}}$ the curve is flat: both ratios are insensitive to density below the critical density of \oiiilambda, meaning that we cannot distinguish between those densities. At higher densities, collisional de-excitation of the \oiiilambda line raises both ratios above the observed values and $\Delta\chi^2$ rises steeply. The $1\sigma$, $2\sigma$ and $3\sigma$ limits ($\Delta\chi^2 = 1$, 4 and 9) correspond to $n_e$ \OIIIDensityOneSigmaValue, \OIIIDensityTwoSigmaValue, and \OIIIDensityThreeSigmaValue\ $\rm cm^{-3}$, respectively. The data therefore give only an upper limit on the density, and we adopt the $3\sigma$ limit when deriving the direct metallicity. Although the upper limits suggest low density gas, we cannot fully exclude a small contribution from higher density gas component. In contrast to \niii, the \oiii\ line ratios show no evidence for multiple density components: they are well described by a single-density zone. The contribution of the highest density gas ($10^6\rm~cm^{-3}$) is negligible in this case, and the observed line ratios can be explained via a singular low density. 

Comparing these results to those using the self-consistent method from \citet{hsiao_optical_2026} presented in Section~\ref{sec:selfdensity_oiii}, shows that the temperature is well constrained: both methods overwhelmingly agree at $T_e \approx 15{,}400$~K. The self-consistent method places no lower limit on the electron density: the best fit lies at the edge of the grid and the solution is flat below $\sim10^{4}\,\mathrm{cm^{-3}}$. We can utilise its uncertainty as a $1\sigma$ upper limit of $n_e < 7.2\times10^{4}\,\mathrm{cm^{-3}}$. Our simulated three-cloud approach gives a similar upper limit of $n_e < 5\times10^{4}\,\mathrm{cm^{-3}}$. Therefore, the simulated three-cloud approach is more than is needed here: a single density zone describes the \oiii\ lines equally well.

\begin{figure*}
    \centering
    \includegraphics[width=\linewidth]{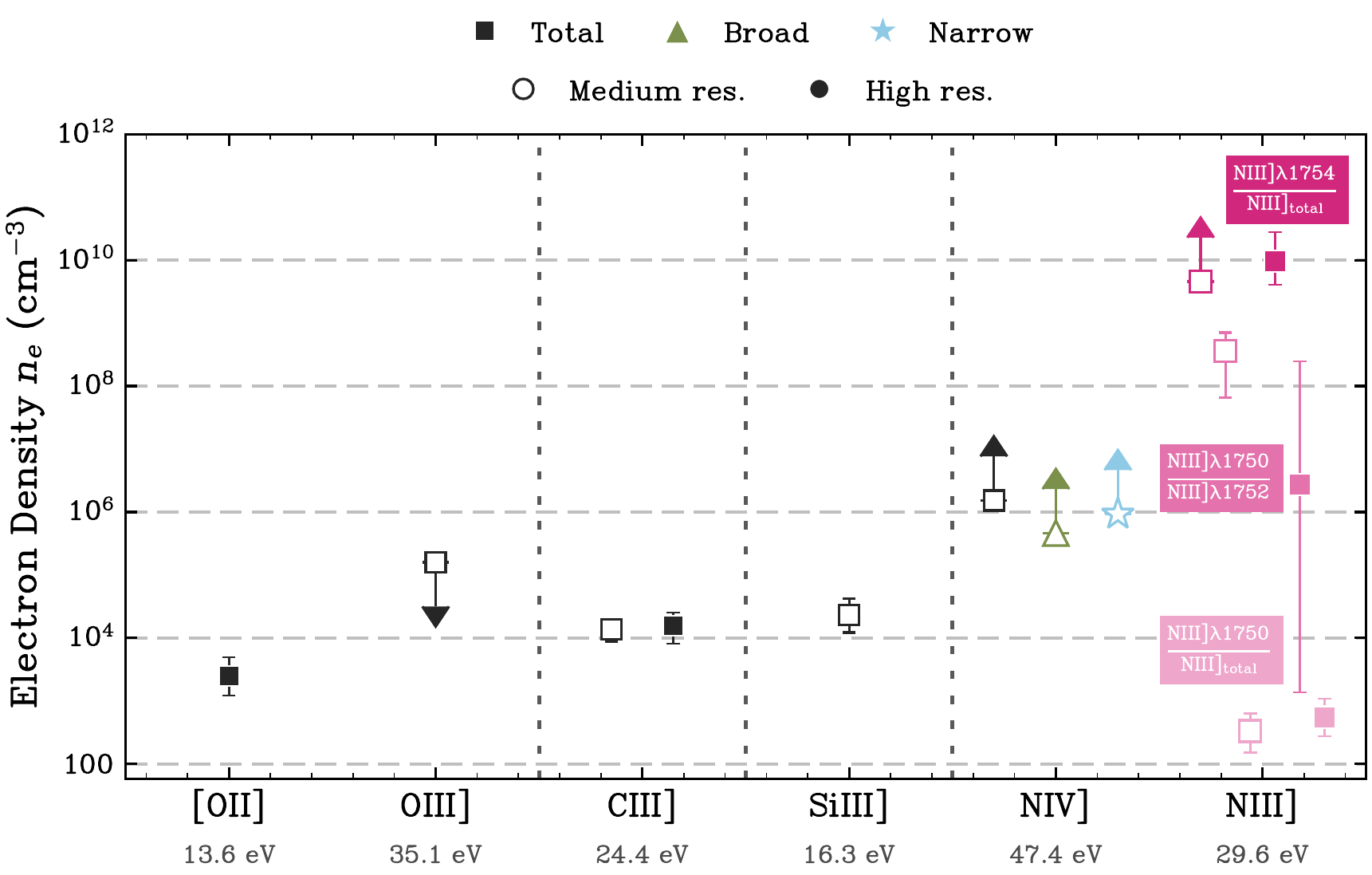}
    \caption{Electron densities derived from the full set of UV and optical density diagnostics available for GN-z11: \ciiilambda, \siiiilambda, \oiilambda, \oiiiuvlambda, \nivlambda, and the \niiilambda\ multiplet. The markers shape indicates which flux component the density was measured from: squares for the total line flux, triangles for the broad component, and stars for the narrow component.  Open and filled markers distinguish densities derived from the medium-resolution stacked spectrum and high-resolution IFU gratings, respectively. For the \niv and \niii $I(1754)/I(\rm total)$ ratio, using the medium resolution data, we show the 3$\sigma$ lower limits while for \oiii we include the 3$\sigma$ upper limit. For \niiilambda, which offers several density-sensitive line-pair combinations within the same multiplet, we show results from three different ratios (labelled within the plot), illustrating how the inferred density depends strongly on which transitions are used. Additionally, we report the ionisation potentials of each ion at the very bottom. The resulting densities span more than eight orders of magnitude across the different ions and diagnostics, underscoring that no single characteristic electron density describes the ionised gas in GN-z11, instead, distinct tracers probe physically distinct, density-stratified gas components.}
    \label{fig:density_results}
\end{figure*}

\subsection{GN-z11: a density-stratified system}\label{sec:density_summary}

Figure~\ref{fig:density_results} presents an overview of all derived electron densities within this study, with the numerical values summarized in Table~\ref{tab:results}. Densities are grouped alongside the same atoms, and groups are separated via the grey dotted vertical lines. Within the groups we order the densities according to the maximum $\rm n_{crit}$ among the lines. We present results from both the stacked spectrum (medium resolution; empty marker) and the IFU cubes (high resolution; filled marker) when deemed necessary. As already discussed, in some cases, we only use one spectrum (medium or high resolution), as the other either does not have the spectral resolution to resolve the doublet, or does not have enough S/N. We refer to Table~\ref{tab:fluxes} for a comparison to the critical densities. 

Clearly, the different transitions illustrate the presence of clouds spanning a broad range of densities, from low-density ISM (a few times $10^2\rm~cm^{-3}$) to extremely high densities, typical of the AGN BLR.

It is interesting to note that the highest densities are only associated with the nitrogen transitions. This is suggests that the strong nitrogen enrichment is associated with the densest regions of the galaxy.

\subsection{Radial Density Profile}\label{sec:density_grad}

All UV nitrogen transitions for which we have inferred very high densities are spatially unresolved in the IFU data (see Fig.~\ref{app:PSF} of the appendix). This indicates that the densest gas clouds are only found in the core of the galaxy. Given the modest PSF in the IFU data \citep[see Section~\ref{app:PSF} and ][]{deugenio_fast-rotator_2024, jones_blackthunder_2026, jones_blackthunder_2025, zamora_ga-nifs_2025, pascalau_ga-nifs_2026}. Because the \niii\ emission is not spatially resolved beyond the PSF (FWHM $\approx0.16''\approx0.64$~kpc at $z=10.6$), we can only place an upper limit on the radius of the region containing the densest gas, $r\lesssim300$~pc, corresponding to the PSF half-width at half-maximum. In the case of the highest densities ($\sim 10^{10}\rm~cm^{-3}$) this is not too surprising given that these are probably tracing the (sub-parsec scale) BLR of an AGN. It is however interesting that, based on the \niii density decomposition, the central region hosts both extremely high densities and also very low gas densities, further highlighting the complex-multiphase properties of the central region.

The \oiiiuvlambda doublet is spatially resolved in the IFU (Fig.~\ref{app:PSF} of the appendix), but the limited signal-to-noise prevents us from inferring a gradient. The \siiiilambda doublet is only detected in the stacked MSA spectrum, so for this we cannot explore its extension nor infer a gradient.

On the contrary, both \ciii and \oii \ are extended (Fig.~\ref{app:PSF} of the appendix) and in this case we can measure $n_e$ in concentric radial bins (the same as used for the abundance ratio gradients presented in Section~\ref{sec:results_grads}), allowing a spatially resolved look into the density distribution of GN-z11. 

\begin{figure}
    \centering
    \includegraphics[width=\linewidth]{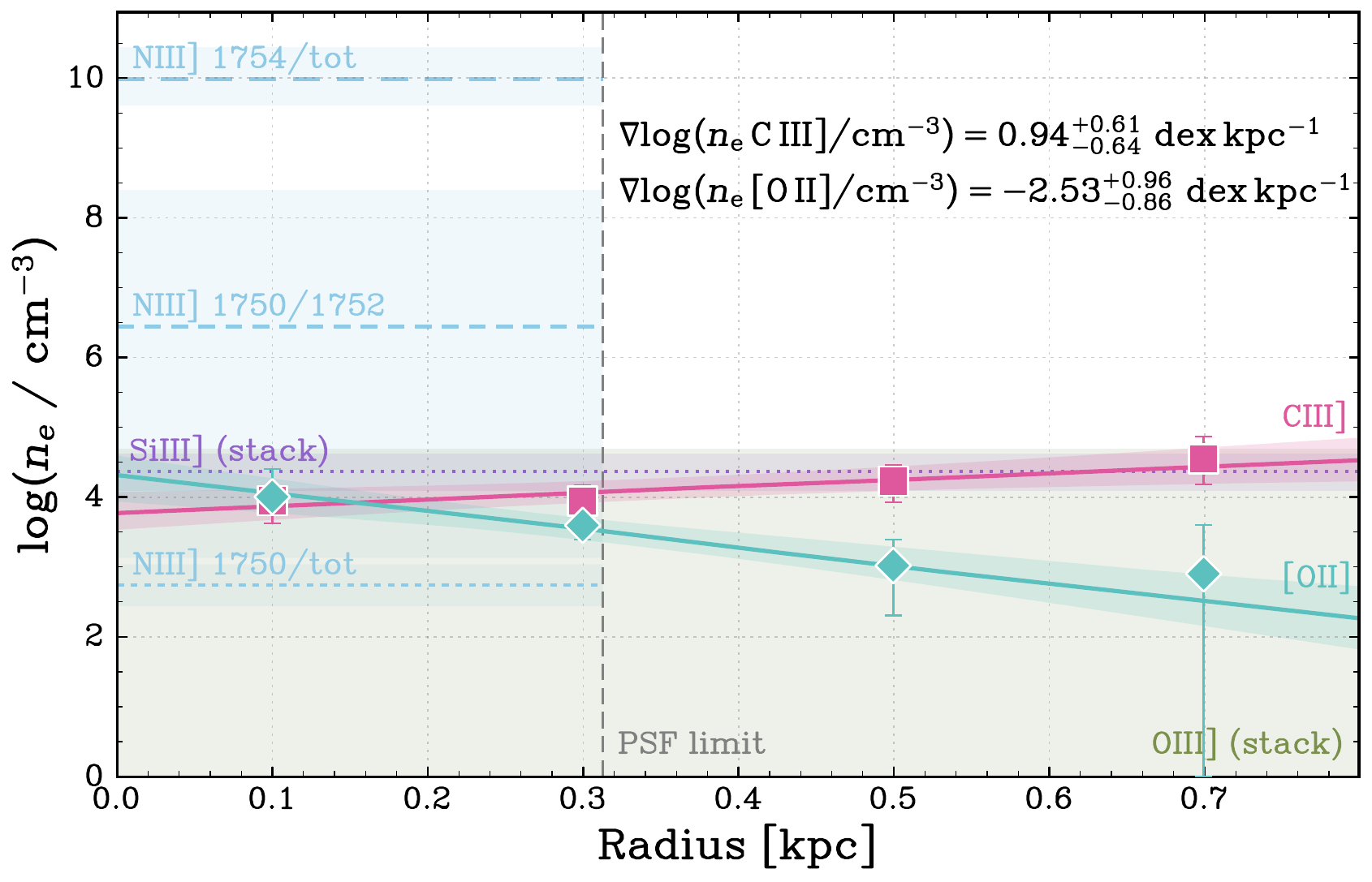}
    \caption{Radial profile of the electron density traced by the \ciiilambda and \oiilambda ratios. Points (pink squares for \ciii and teal diamonds for \oii) show $\log(n_e)$ in concentric annuli of the IFU cubes, plotted at the mid-radius of each annulus, with 1$\sigma$ uncertainties propagated from the line flux errors. The solid lines indicate the median of the MCMC linear fit to the densities, and the shaded band is the corresponding $16$th--$84$th percentile range. The fitted gradients (i.e. the slope of the MCMC linear fit) are \CIIIDensGradResult and \OIIDensGradResult, indicating that the \ciii density rises with radius but is still consistent with a flat profile at $\lesssim 1.5\ \sigma$ while the \oii density declines steeply with radius. Additionally, we show the integrated densities for the three different \niii measurements (light-blue dashed lines), \niv (dark-blue dash-dotted line), \siiii (purple dotted line), and the upper limit of \oiii as one large shaded band. The radius of the PSF of \niii is shown as a vertical gray dashed line (see Section~\ref{app:PSF}).} 
    \label{fig:density_gradient}
\end{figure}

The resulting \ciii density gradient  is shown in Fig.~\ref{fig:density_gradient}. Although the detected shallow gradient has a marginally significant positive slope (\CIIIDensGradResult), it does not span a large range of densities when compared to the broad range of densities spanned by the other tracers (\niii, \niv, \siiii, \oii and \oiii) as indicated by Fig.~\ref{fig:density_gradient}.

\oii shows a steep radial gradient, in this case negative (\OIIDensGradResult), which is also shown in Fig.~\ref{fig:density_gradient}. It also encompasses a larger range of density values with the innermost value being consistent with the integrated density inferred from \siiii and the outermost annulus exhibiting low densities comparable to that from \niii inferred via the $I(1750)/I(\rm total)$ ratio. 

These results overall show that GN-z11 is characterised by a very complex multiphase structure, with a broad range of densities at all radii, although the densest components ($10^6-10^{10}\rm~cm^{-3}$) are only seen in the central regions.

\section{Chemical Abundance Ratio gradients}\label{sec:grads}

In this section, we leverage the high-resolution IFU data to explore gradients in the relative chemical abundances, and discuss how these may be connected with the density stratification.

\subsection{Deriving Relative chemical abundances}\label{sec:props_ratios}

We first measure emission-line fluxes in the IFU spectra extracted from four concentric annuli, each one pixel wide, corresponding to 0.05$\arcsec$ or $\rm \sim0.2\ kpc$. We then derive radial gradients in \no, \co, and \cn\ by combining the resulting flux-ratio gradients with theoretical emissivity ratios computed using \textsc{PyNeb}, following the standard relation between an observed flux ratio and the underlying ionic abundance ratio, which holds when the two ions are cospatial and thus share the same electron temperature and density,
\begin{equation}
    \rm \frac{X^{+i}}{Y^{+j}} = \frac{I(X)}{I(Y)} \times \frac{\varepsilon_{Y}(T_e, n_e)}{\varepsilon_{X}(T_e, n_e)},
\end{equation}
where $I(X)/I(Y)$ is the observed flux ratio and $\varepsilon_X$, $\varepsilon_Y$ are the \textsc{PyNeb} emissivities of the relevant transitions, evaluated at the electron temperature and density appropriate for each ion, usually those we consistently derive ourselves unless stated otherwise. 

For the UV multiplets, we sum the emissivities of all individual transitions contributing to each blended feature: the \niiilambda\ multiplet ($\lambda1747,1749,1750,1752,1754$) and the \oiiiuvlambda\ doublet, each evaluated at a fixed $T_e$ (15,000~K for \niii and \ciii, and our inferred 15,400~K for \oiii) and at the electron density measured from the same ion's integrated density diagnostic (see Section~\ref{sec:props_density}): the \ciii\ doublet for C$^{2+}$, the \niii\ $I(1754)/I(\rm total)$ line ratio from the high-resolution data for N$^{2+}$, and the 3$\sigma$ solution of \oiii\ for O$^{2+}$ from the multi-density mixture model. As we measure a wide range of densities for \niii, we also considered the low density measured from $I(1750)/I(\rm total)$ of \NIIIHighDensityLow, which would result in about $\sim 0.15$ dex lower \no values overall. The relevant ionic ratios are then

\begin{equation}
    \frac{\rm N^{2+}}{\rm O^{2+}} = \frac{I(\rm N\,\text{\sc iii}]\,\lambda1750)}{I(\rm O\,\text{\sc iii}]\,\lambda\lambda1661,1666)} \times \frac{\varepsilon_{\rm OIII]}(\lambda1661{+}1666)}{\varepsilon_{\rm NIII]}(\Sigma\lambda1746{-}1754)},
\end{equation}

\begin{equation}
    \frac{\rm C^{2+}}{\rm O^{2+}} = \frac{I(\rm C\,\text{\sc iii}]\,\lambda\lambda1907,1909)}{I(\rm O\,\text{\sc iii}]\,\lambda\lambda1661,1666)} \times \frac{\varepsilon_{\rm OIII]}}{\varepsilon_{\rm CIII]}}.
\end{equation}

Since only a single ionisation stage of N, C, and O is observed, we apply ionisation correction factors (ICFs) to recover the total \no\ and \co\ abundance ratios, following \citet{martinez_under_2025} for \no and \citet{berg_chemical_2019} for \co. In both cases the ICF is parameterised as a function of the ionisation parameter $\log U$ and metallicity $Z/Z_\odot$ (the latter from our direct-method $\rm 12+\log(O/H)$, relative to $\rm 12+\log(O/H)_\odot = 8.69$; \citealt{asplund_chemical_2021}), via the bicubic surface fits of \citet{martinez_under_2025}.

For \no, we compute the high-ionisation ionisation parameter $\log U_{\rm high}$ from the observed $\rm N_{43} = ([N\,IV]\lambda1483{+}1486)/[N\,III]_{tot}$ ratio using the \citet{martinez_under_2025} $\rm N_{43}$--$\log U_{\rm high}$ calibration, and apply the corresponding $\rm ICF(N^{2+}/O^{2+})$ from the same work, such that
\begin{equation}
    \log(\rm N/O) = \log\left[\frac{\rm N^{2+}}{\rm O^{2+}} \times \rm ICF(N^{2+}/O^{2+})\right].
\end{equation}

For \co, since the observed rest-optical coverage does not include a reliable \oiiiion measurement, we adopt the measured \oiiilambda from \citet{alvarez-marquez_insight_2025} using MIRI IFU data 
and combine this with the measured \oiilambda\ flux, $I_{\rm OII}$ (in this case measured within an aperture consistent with the one reported in \citealt{alvarez-marquez_insight_2025}: 0.25$\arcsec$), to form $\rm O_{32} = F_{\rm MIRI}(5007)/I_{\rm OII}$. We then compute $\log U_{\rm int}$ from this $\rm O_{32}$ ratio using the \citet{martinez_under_2025} $\rm O_{32}$--$\log U_{\rm int}$ calibration ($n_e = 10^4\,\rm cm^{-3}$ column), and apply the \citet{berg_chemical_2019} $\rm ICF(C^{2+}/O^{2+})(\log U)$ calibration to this value of $\log U$ to obtain
\begin{equation}
    \log(\rm C/O) = \log\left[\frac{\rm C^{2+}}{\rm O^{2+}} \times \rm ICF(C^{2+}/O^{2+})\right].
\end{equation}

\subsection{Gas-phase metallicity}\label{sec:props_metals}

Via the emission lines inferred as detailed above we are able to derive gas-phase metallicities using the strong-line and direct-$T_e$ based methods. To derive new global gas-phase metallicity measurements, we first consider the medium resolution stack. Metallicities are computed via the strong-lines method by using the $\mathrm{Ne3O2} = \log ([\mathrm{Ne\,III}]\lambda3869 / [\mathrm{O\,II}]\lambda3728)$, $\mathrm{RO2Ne3} = \log \left( ([\mathrm{O\,II}]\lambda3728 + [\mathrm{Ne\,III}]\lambda3869) / \mathrm{H}\delta \right)$, $\mathrm{Ne3} = \log ([\mathrm{Ne\,III}]\lambda3869 / \mathrm{H}\gamma)$, $\widehat{\mathrm{RNe}} = 0.47 \log ([\mathrm{O\,II}]\lambda3728 / \mathrm{H}\gamma) + 0.88 \log ([\mathrm{Ne\,III}]\lambda3869 / \mathrm{H}\gamma)$ diagnostics, and calibrations based on the stacks of high-z galaxies \citep{isobe_jades_2026}. Metallicity values are combined from different indices following the methodology presented in \citet{curti_jades_2024}. We do not include a broad component for \hg, which will be presented in Übler et al. (in prep.). Our measurement results in a global metallicity of \OHStackResult. 

Additionally, we infer the gas-phase metallicity via the direct $T_e$-based method. We utilise the derived \oiiiuvlambda\ temperature and 3$\sigma$ upper limit of the density presented in Section~\ref{sec:simcloud_oiii}. Using the \citet{cataldi_marta_2025} $T_e$(O~{\sc iii})--$T_e$(O~{\sc ii}) relation, we derive an electron temperature appropriate for the low-ionisation (O$^{+}$) zone and adopt the electron density independently derived from the \oiilambda\ doublet, $n_e(\rm O^{+})$. 

The ionic abundances of $\rm O^{2+}$ and $\rm O^{+}$ relative to $\rm H^+$ are computed from the observed \oiiiauroral and \oiilambda\ fluxes, each divided by their respective \textsc{PyNeb} emissivity, and normalized by the observed H$\gamma$ flux divided by its own emissivity evaluated at the same zone's temperature and density,
\begin{equation}
    \frac{\rm O^{2+}}{\rm H^{+}} = \frac{I(\rm [O\,\text{\sc iii}]\,\lambda4364)\, /\, \varepsilon_{\rm [OIII]}\left(T_e[\rm O^{2+}], n_e[\rm O^{2+}]\right)}{I(\rm H\gamma)\, /\, \varepsilon_{\rm H\gamma}\left(T_e[\rm O^{2+}], n_e[\rm O^{2+}]\right)},
\end{equation}
\begin{equation}
    \frac{\rm O^{+}}{\rm H^{+}} = \frac{I(\rm [O\,\text{\sc ii}]\,\lambda\lambda3727,3729)\, /\, \varepsilon_{\rm [OII]}\left(T_e[\rm O^{+}], n_e[\rm O^{+}]\right)}{I(\rm H\gamma)\, /\, \varepsilon_{\rm H\gamma}\left(T_e[\rm O^{+}], n_e[\rm O^{+}]\right)}.
\end{equation}
We use \oiiiauroral because it is close in wavelength to H$\gamma$, so that their ratio is largely insensitive to dust attenuation and flux calibration. The emissivities of the Balmer lines depend only weakly on the electron temperature and density. However, the integrated H$\gamma$ flux does not reveal what fraction of the emission arises from gas with the same $T_e$ and $n_e$ as the $\rm O^{2+}$ region, and we therefore adopt the total H$\gamma$ flux for both ions. The total gas-phase oxygen abundance is then given by the sum of the two ionic abundances,
\begin{equation}
    \frac{\rm O}{\rm H} = \frac{\rm O^{+}}{\rm H^{+}} + \frac{\rm O^{2+}}{\rm H^{+}}.
\end{equation}
This results in a gas-phase metallicity of \OHDirectStackResult.

On spatially resolved scales, we infer the gas-phase metallicity gradient by computing the strong-line based metallicity within each annulus. 

Because the ionisation structure of the gas affects both strong-line gas-phase metallicity diagnostics \citep{kewley_understanding_2019}, and the ionisation corrections used for the abundance ratios \citep{berg_chemical_2019, martinez_under_2025}, we also infer how the ionisation state changes across the galaxy. 
We use \mbox{Ne3O2} as a proxy for the ionisation parameter, as it traces $\log U$ like O32, but is insensitive to reddening because the two lines lie close in wavelength \citep{levesque_ne_2014,witstok_assessing_2021}. We measure a \mbox{Ne3O2} gradient using the same annuli as done for the abundance ratio gradients.

\begin{table}
    \centering
    \renewcommand{\arraystretch}{1.5}
    \caption{Derived integrated properties of GN-z11.}
    \begin{tabular}{cc}
    \hline
    \hline
      Property & Value \\
      \hline
        $\rm z_{UV}$  & \zUVResultsValue  \\
        $\rm z_{opt}$ & \zOptResultsValue \\
        $\rm 12+\log(O/H)_{direct}$ & \OHDirectStackResultValue \\
        $\rm 12+\log(O/H)_{strong-line}$ & \OHStackResultValue \\
        $\rm T_e (\text{O\,\textsc{iii}})\ /\ K$ & \TempOIIIBestValue \\
        $\rm T_e (\text{O\,\textsc{ii}})\ /\ K$ & \TempOIICataldiValue \\
        $\rm n_e(\text{C\,\textsc{iii}}])_{medium}\ /\ cm^{-3}$ & \CIIIMediumDensityValue \\
        $\rm n_e(\text{C\,\textsc{iii}}])_{high}\ /\ cm^{-3}$ & \CIIIHighDensityValue \\
        $\rm n_e(\text{Si\,\textsc{iii}}])_{medium}\ /\ cm^{-3}$ & \SiIIIMediumDensityValue \\
        $\rm n_e([\text{O\,\textsc{ii}}])_{high}\ /\ cm^{-3}$ & \OIIHighDensityValue \\
        $\rm n_e(\text{O\,\textsc{iii}}])_{medium}\ /\ cm^{-3}$ & \OIIIDensityThreeSigmaValue \\
        $\rm n_e(\text{N\,\textsc{iv}}])_{medium,total}\ /\ cm^{-3}$ & \NIVMediumDensityTotalValue \\
        $\rm n_e(\text{N\,\textsc{iv}}])_{medium,broad}\ /\ cm^{-3}$ & \NIVMediumDensityBroadValue \\
        $\rm n_e(\text{N\,\textsc{iv}}])_{medium,narrow}\ /\ cm^{-3}$ & \NIVMediumDensityNarrowValue \\
        $\rm n_e(\text{N\,\textsc{iii}}])_{medium, 1754/total}\ /\ cm^{-3}$ & \NIIIMediumDensityHighValue \\
        $\rm n_e(\text{N\,\textsc{iii}}])_{high, 1754/total}\ /\ cm^{-3}$ & \NIIIHighDensityTotalValue\\
        $\rm n_e(\text{N\,\textsc{iii}}])_{medium, 1750/1752}\ /\ cm^{-3}$ & \NIIIMediumDensityIntermediateValue\\
        $\rm n_e(\text{N\,\textsc{iii}}])_{high, 1750/1752}\ /\ cm^{-3}$ & \NIIIHighDensityIntermediateValue\\
        $\rm n_e({N\,\textsc{iii}}])_{medium, 1750/total}\ /\ cm^{-3}$ & \NIIIMediumDensityLowValue\\
        $\rm n_e(\text{N\,\textsc{iii}}])_{high, 1750/total}\ /\ cm^{-3}$ & \NIIIHighDensityLowValue\\
        \hline
    \end{tabular}
    \label{tab:results}
\end{table}

\subsection{Radial Abundance Gradients}\label{sec:results_grads}

\begin{figure}
    \centering
    \includegraphics[width=0.8\linewidth]{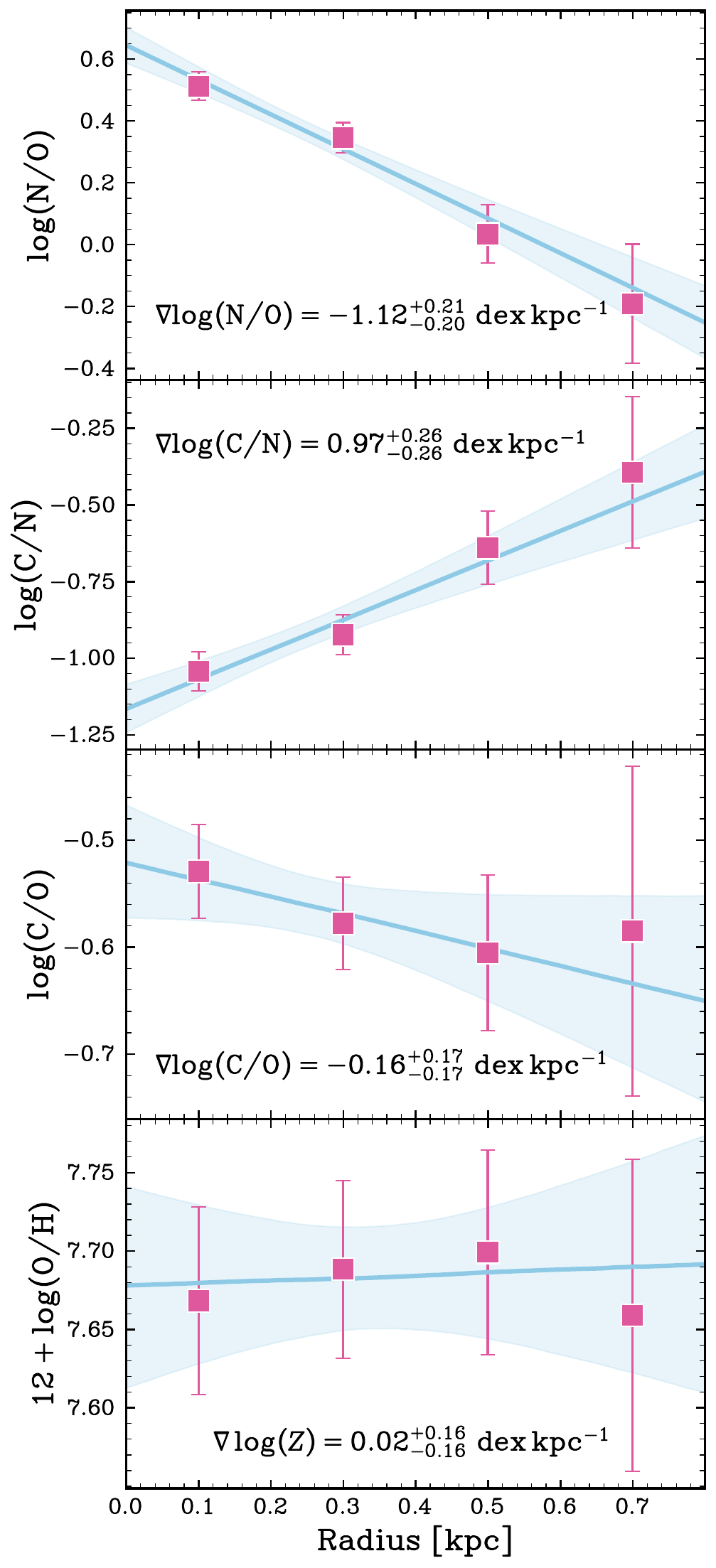}
    \caption{Radial profiles of \no, \cn, \co, and the gas-phase metallicity (top to bottom). Pink squares show the values measured in each annulus and their 1$\sigma$ uncertainties. The blue line and shaded region indicate the median and 16th-84th percentile range from the MCMC linear fit. For each gradient, the best fit and its 1 $\sigma$ uncertainties is indicated in each panel.}
    \label{fig:ab_rad_grad}
\end{figure}

\begin{figure*}
    \centering
    \includegraphics[width=\linewidth]{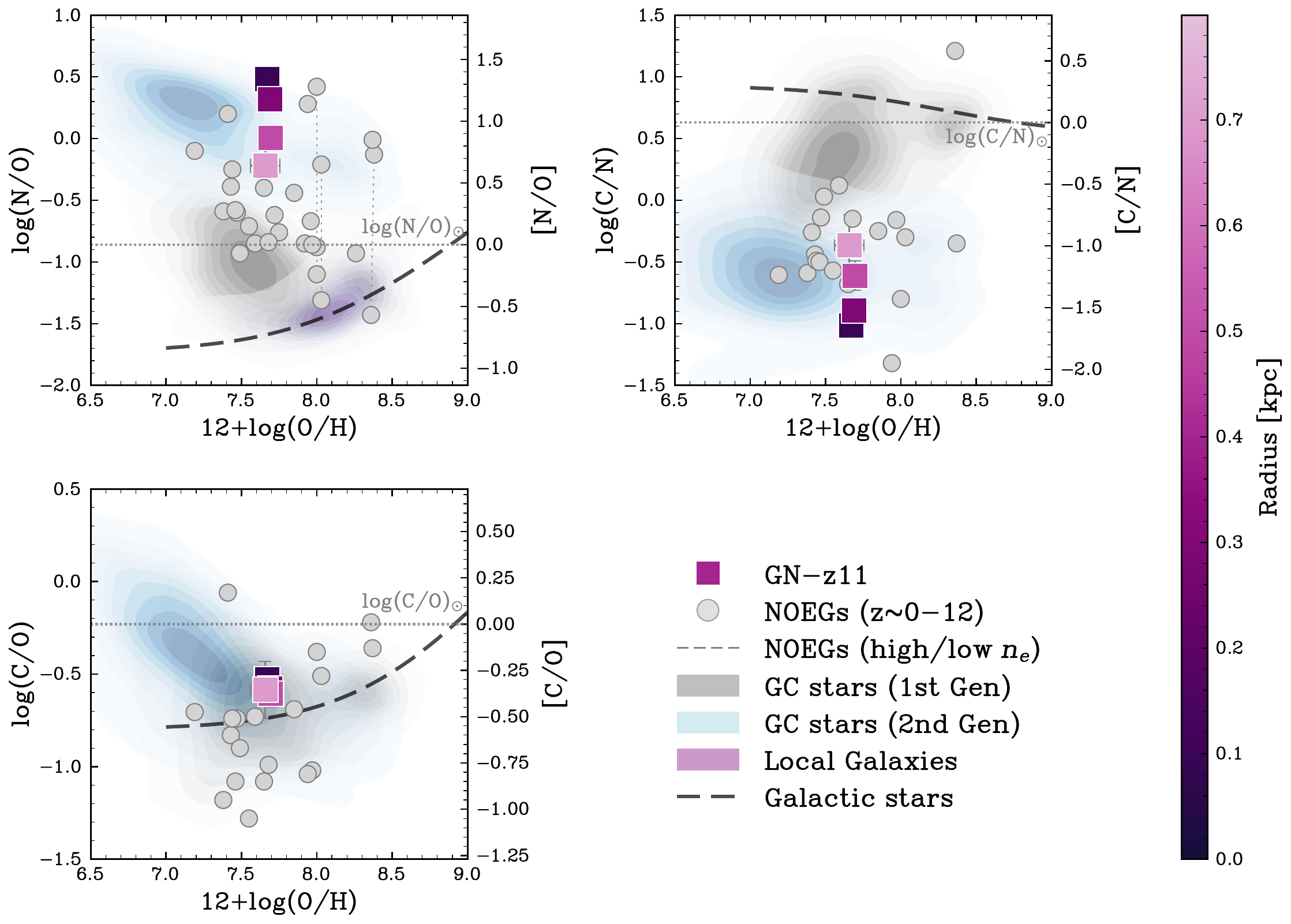}
    \caption{The chemical abundance ratios of GN-z11: \no\ (top left), \cn\ (top right), and \co\ (bottom left), as a function of gas-phase metallicity. GN-z11 is shown as filled squares color-coded by galactocentric radius (colorbar, right), with one point per radial annulus. For comparison, we show the compilation of nitrogen/oxygen-enhanced galaxies (NOEGs) spanning $z\sim0$--$12$ \citep[grey circles;][]{castellano_jwst_2024, schaerer_discovery_2024, isobe_jwst_2023, larson_ceers_2023, topping_deep_2025, topping_aurora_2025, ji_ga-nifs_2024, ji_connecting_2026, ubler_ga-nifs_2023, pascale_nitrogen-enriched_2023, james_vlt_2009, arellano-cordova_jwst_2025, napolitano_seven_2025, navarro-carrera_constraints_2024, stiavelli_what_2025, zhang_potential_2026}, kernel density estimates of first- and second-generation Galactic globular cluster stars from APOGEE \citep[grey and blue shaded contours, respectively;][]{abdurrouf_seventeenth_2022}, and a kernel density estimates of local star-forming galaxies \citep[purple shaded contours;][]{izotov_chemical_2006, pilyugin_abundance_2012}. The dashed black line shows the empirical Galactic stellar abundance track of \citet{nicholls_abundance_2017}, and the dotted grey horizontal line in each panel marks the solar value \citep[][]{asplund_chemical_2021}. NOEGs with more than one abundance ratio measurement are connected via dashed gray lines. Across all three panels, GN-z11 lies well above the bulk of the NOEG population and local star-forming galaxies at comparable metallicity, instead falling closer to the locus of second-generation globular cluster stars.}
    \label{fig:gradients}
\end{figure*}

Figure~\ref{fig:ab_rad_grad} shows the inferred radial abundance gradients and
Figure~\ref{fig:gradients} shows \no, \co, and \cn\ as a function of gas-phase metallicity for GN-z11, with each point corresponding to one of the four radial annuli, colour-coded by galactocentric radius.

The metallicity itself remains approximately constant with radius, $12+\log(\rm O/H) \approx 7.66$--$7.70$, showcasing a very weak positive gradient, consistent with being flat, of \OHGradResult \citep[not uncommon among distant galaxies,][]{cresci_gas_2010,maiolino_re_2019,koller_metal_2026}, indicating that the trends described below are not driven by an underlying metallicity gradient. 

However, one should consider that the metallicity strong-line diagnostics that are used for estimating the gradient are all at long wavelengths ($\lambda _{obs}>3.5\mu m$), where the PSF is significantly larger. Therefore, the inferred weak metallicity gradient may simply reflect a poorly resolved gradient. The same issue applies to some extent to the lines used to measure the \no and \co gradients, although at the wavelengths of these lines the PSF is substantially better, and the adopted annuli probe beyond the PSF's radius. However, there is certainly cross-contamination between the line fluxes in a given annulus and the lines fluxes from the inner (stronger) regions. Given that the adopted lines are close in wavelengths, the effect is similar for all of them, hence not introducing systematics in the derived abundances. However, the PSF effects imply that the inferred gradients are a smeared version of the (potentially steeper) real gradients. This is certainly a significant issue for the nitrogen abundance gradient. Indeed, the nitrogen lines' radial profiles are essentially consistent with the profiles of the PSF (although the latter is poorly characterised), as illustrated in Appendix~\ref{app:PSF}; therefore, the \niii flux measurements in different annuli are likely dominated by the \niii central flux, convolved with the PSF. On the contrary, the \oiii and \ciii profiles are resolved, although still contaminated by the central region. The implication is that the \no and \cn radial gradients are certainly steeper than inferred in this analysis. One could in principle attempt to deconvolve the central PSF from the radial surface brightness distribution; however, we have refrained from doing so because the PSF is poorly constrained and therefore the decomposition would be highly uncertain. 

While being aware of these caveats, Figure~\ref{fig:ab_rad_grad}
shows a clear and steep decline in \no\ with increasing radius, from $\log(\rm N/O) \approx 0.48$ in the innermost annulus ($r<0.1$~kpc) to $\log(\rm N/O) \approx -0.22$ in the outermost annulus ($r\sim0.7$~kpc). A linear fit to this trend yields a gradient of \NOGradResult, a strong negative decline, far steeper than observed in local galaxies of any mass \citep{belfiore_sdss_2017}. Once again, the real (PSF-deconvolved) gradient is certainly steeper. \co\ is consistent with being flat across the radial bins, corresponding to a gradient of \COGradResult. Since \cn\ is computed as the difference of \co\ and \no, the steeper decline in \no\ dominates its behaviour, and \cn\ instead increases with radius, from $\log(\rm C/N) \approx -1.01$ in the core to $\log(\rm C/N) \approx -0.36$ in the outskirts, a gradient of \CNGradResult. Lastly, we also infer a negative \mbox{Ne3O2} gradient of \NeOGradResult \ (not plotted), which likely traces a radial gradient in the ionisation parameter. 

As a comparison, Figure~\ref{fig:gradients} also shows the compilation of nitrogen/oxygen-enhanced galaxies (NOEGs) spanning $z\sim0$--$12$ \citep{castellano_jwst_2024, schaerer_discovery_2024, isobe_jwst_2023, larson_ceers_2023, topping_deep_2025, topping_aurora_2025, ji_ga-nifs_2024, ji_connecting_2026, ubler_ga-nifs_2023, pascale_nitrogen-enriched_2023, james_vlt_2009, arellano-cordova_jwst_2025, napolitano_seven_2025, navarro-carrera_constraints_2024, stiavelli_what_2025, zhang_potential_2026}, local star-forming galaxies \citep{izotov_chemical_2006, pilyugin_abundance_2012}, the empirical Galactic stellar track from \citet{nicholls_abundance_2017}, and the distributions of first- and second-generation Galactic globular cluster stars from APOGEE \citep{abdurrouf_seventeenth_2022}. At fixed metallicity, all four GN-z11 annuli lie above both the bulk of the NOEG population and the local star-forming galaxy locus in \no, with only the outermost annulus approaching the solar ratio; taking into consideration the PSF smearing effects discussed above, it is likely that the intrinsic \no in the outskirts drops below the solar value and becomes closer to normal, low-metallicity galaxies. The observed nitrogen enrichment is fully consistent with the abundance pattern seen in the second-generation stars of Globular Clusters, especially in the innermost regions, while approaching the first generation Globular Clusters in the outer regions.

\section{AGN signatures}\label{sec:AGN}

Although beyond the scope of this paper, we shortly discuss also the implications of our findings regarding the nature of GN-z11, while a more detailed assessment of this aspect is deferred to a future paper. 

The finding that the \niii multiplet requires, at high confidence, densities around $10^{10}\rm~cm^{-3}$, strongly suggests the presence of an AGN, since such extreme densities are characteristic of BLRs \citep[e.g.,][]{osterbrock_astrophysics_2006, netzer_physics_2013}. This confirms the earlier finding by \cite{maiolino_small_2023} based on a lower S/N spectrum. 

Further evidence for the presence of an AGN is the confirmation, in the stacked high S/N spectrum, of the \ciistarlambda emission. This transition in emission is regularly seen in the BLR of AGN \citep[e.g.,][]{vanden_berk_composite_2001, grazian_agn_2020, wu_catalog_2022}, while it is never seen in star forming galaxies, unless, rarely, accompanied by deep \ciilambda absorption, not seen in this case \citep{berg_cos_2022}.

The spatially resolved component observed in the GN-z11 images clearly reveals that at least 1/3 of the UV light is associated with a star forming host \citep{tacchella_jades_2023}. The deep UV spectra recently obtained by the SPURS programme suggest that the stellar contribution could be much higher \citep{nakane_why_2026,chen_spurs_2026}, although one should be careful about interpreting P-Cygni-like features, as these are also very common in Broad Absorption Line (BAL) quasars, and especially taking into account that at such high redshifts the fraction of BAL quasars is 50\% \citep{maiolino_extreme_2004, bischetti_fraction_2023}, while the interpretation of potential Wolf-Rayet (WR) features is also debated. However, even if the UV emission were dominated by star formation, this does not preclude the presence of an accreting AGN, which can dominate some of the emission lines.

A more thorough assessment will be presented in Marconi et al. (in prep.), where the detailed spectral analysis will show that the spectrum of GN-z11 requires the presence of both star formation and an AGN.

\section{Discussion}\label{sec:discussion}

Our integrated spectra show that the ionised gas in GN-z11 is not described by a single density. The low-ionisation and intermediate tracers, \oiilambda, \siiiilambda\, and \ciiilambda, give $n_e\sim10^{3}$--$10^{4}\,\rm cm^{-3}$, typical of dense H\,{\sc ii} regions at high redshift \citep{topping_aurora_2025, harikane_jwst_2025-1}. Also our derived upper limit on the electron density via \oiiicombilambda of $n_e$\OIIIDensityThreeSigmaValue\ $\rm cm^{-3}$ indicate a lower density regime. On the contrary, \nivlambda\ give $n_e > 10^{6}\,\rm cm^{-3}$. The \niiilambda\ ratios cannot be reconciled with any single density: the $\lambda1750/\lambda_{\rm total}$ ratio gives $\sim10^{2}$--$10^{3}\,\rm cm^{-3}$, whereas the other pairings give higher densities, up to $\gtrsim10^{10}\,\rm cm^{-3}$, and the simple mixture model of Appendix~\ref{sec:app_sim_clouds} matches them with a combination of low- and very-high-density gas (possibly up to $\sim10^{12}\,\rm cm^{-3}$). This is what is found in larger samples, where UV tracers return systematically higher densities than rest-optical ones, attributed to physically distinct gas phases \citep{topping_aurora_2025, harikane_jwst_2025-1,moreschini_one_2026}.

The radial distribution of these multiple densities is not trivial to infer from our data. However, it is clear that gas with multiple densities, at least in the range between a few times $10^2\rm~cm^{-3}$ and a few times $10^4\rm~cm^{-3}$ are present at all radii, while the extremely high densities ($10^{6}-10^{10}\rm~cm^{-3}$) are only seen in the central region.

The resolved abundance ratios add another spatial and physical dimension.
The nitrogen-emitting gas is more compact (unresolved) than the carbon- and oxygen-emitting gas, which is spatially resolved (Appendix~\ref{app:PSF}). This translates into abundance gradients.
\no steeply declines radially outward. The rise in \cn with radius therefore reflects nitrogen alone, while \co is  only very weakly varying with radius, and its gradient is consistent with being flat. Even the outermost annulus retains \no above solar and \cn about 1\,dex below solar, so the gas at all radii shows the signature of CN-cycle-processed material. The metallicity, $12+\log({\rm O/H})$, does not show radial variations, within the uncertainties. The negative \mbox{Ne3O2} gradient shows that also the ionisation parameter falls outward, as expected if the radiation field is dominated by a central source and dilutes with distance.

Combined with the extreme compactness of GN-z11 \citep[$r_{\rm eff}=64\pm20$\,pc;][]{tacchella_jades_2023}, these results indicate nitrogen enhancement, dense gas and high ionisation together in a small region. Such a picture fits the correlation between high \no, high $n_e$ and high $\Sigma_{\rm SFR}$ in other nitrogen-rich galaxies \citep{martinez_under_2025, arellano-cordova_jwst_2025}, and the higher \no and $\Sigma_{\rm SFR}$ of compact galaxies at $4<z<7$ relative to extended ones \citep{thakurdesai_tiny_2026}. 

Any explanation to these abundances, and especially the nitrogen enhancement, must reproduce three properties: (i) \no above solar and \cn far below solar, indicating CNO-cycle (hydrogen-burning) processed material \citep[e.g.,][]{charbonnel_n-enhancement_2023,isobe_jwst_2023}; (ii) nitrogen concentrated within the centre, and a flat O/H distribution; and (iii) \no above solar out to ~0.7 kpc, although PSF-limited. A compact stellar population producing nitrogen that has not yet mixed into the surrounding ISM fits (i) and (ii). Examples are self-enrichment by AGB ejecta from the first stellar generation of proto-star clusters \citep{dantona_gn-z11_2023}, enrichment by a supermassive star in a proto-globular cluster \citep{charbonnel_n-enhancement_2023},  and Wolf-Rayet winds \citep{gunawardhana_jades_2025}. The globular-cluster-like abundances \citep{cameron_nitrogen_2023, senchyna_gn-z11_2024,ji_connecting_2026,abazajian_seventh_2009,dantona_dating_2025} and second-generation-like \no and \cn in Fig.~\ref{fig:gradients} support this scenario. Obviously, these proto-stellar clusters will not result in regular globular clusters as those found in the halo of the MW, they will most likely merge to form the nuclear star cluster of the galaxy.

We note that the merging of stars within dense star clusters, and the merging of star clusters themselves, have been proposed in several models as a route to the rapid formation and growth of massive black hole \citep[e.g.,][]{partmann_coupled_2026, rantala_rapid_2025, rantala_frost-clusters_2026, purohit_binary_2024, mestichelli_pebbles_2026, mayer_situ_2025}. Such a scenario would fit nicely with the evidence for an accreting black hole in GN-z11, as discussed above, as well as in other N-rich galaxies at high redshift \citep{isobe_jades_2025,ji_ga-nifs_2024,ji_connecting_2026, tang_spurs_2026}.

Because core-collapse supernovae release oxygen and should lower \no within a few tens of Myr, in some of the scenarios discussed above a mechanism must be invoked to maintain the observed chemical enrichment. Proposed solutions include dual starbursts \citep{kobayashi_rapid_2024}, differential or sequential galactic winds \citep{rizzuti_high_2025,mcclymont_globular_2026}, and direct collapse without a supernova \citep{watanabe_empress_2024}. 

Our results are overall consistent with more recent simulations whereby the high nitrogen enrichment results from the formation of star clusters at cores of early galaxies, as a consequence of gas accretion and compaction, and following ejection of the first generation of (O-rich) metals, while the observed abundances are dominated by the AGB star production \citep{mcclymont_globular_2026}. However, the timing with the observed large gas densities observed by us to be associated with the N-rich core should be explored more thoroughly, probably by convolving the simulations to our resolution.

\section{Conclusions}\label{sec:conclusions}

In this study we investigate the electron densities and spatially-resolved abundance ratio gradients of GN-z11 at $\rm z=10.6$. The latter are now the only high-z ($\rm z \gtrsim 10$) abundance ratio gradients measured, allowing us to investigate the properties of the ISM in the early Universe at an unprecedented scale. Within our analysis we find the following key results:

\begin{itemize}
    \item \textbf{Extreme density distribution:} We derive electron densities for GN-z11 from six independent UV and optical diagnostics, spanning several orders of magnitude ($\sim 10^2$ -- $10^{10}\ \rm cm^{-3}$) in inferred $n_e$. The N-emitting gas, located in the central region, is consistently denser than the \ciii, \siiii, and \oii-emitting gas by two to four orders of magnitude, highlighting that a single characteristic density does not adequately describe the ionised ISM of this galaxy. A broad range of densities ($\sim 10^2$ -- $10^4\ \rm cm^{-3}$) are observed to coexist out to large galactocentric radii ($\sim 0.7\rm~kpc$), while the highest densities ($\sim 10^6$ -- $10^{10}\ \rm cm^{-3}$) are only observed in the central (unresolved) region. 
    This density stratification indicates that the extreme nitrogen emission originates from a physically distinct, compact gas component. The highest densities revealed by the \niii multiplet ($10^{10}-10^{12}~cm^{-3}$) are consistent with those typical of the Broad Line Regions of AGN.
    
    \item \textbf{Chemical abundance ratio gradients:} We present spatially resolved gas-phase metallicity, and \no, \co, and \cn\ gradients for GN-z11, derived across four radial annuli. \no\ declines steeply with radius: from super-solar values in the centre to a near-solar value in the outskirts (and probably sub-solar values, once PSF smearing is taken into account), while the metallicity and \co remain approximately flat. 
    The observed chemical abundances in the core of the galaxy are consistent with those of the second generation of stars in Globular Cluster, while they move towards abundances typical of the first generation of stars in Globular Clusters (and towards normal disc galaxies) in the outskirts.
    
\end{itemize} 

Regardless of the specific production mechanism responsible for the nitrogen enrichment, our results confirm its tight association with proto-star clusters formed out of dense gas in the cores of galaxies, and likely also connected with the seeding of massive black holes.

\section*{Acknowledgements}
The paper manuscript is partly supported by generative artificial intelligence: Claude Code (Opus 5.5 and Sonnet 5.5) was used to assist in writing and debugging plotting code, and to check the text for clarity. The authors verified all output and take full responsibility for the content. 
MK thanks the University of Cambridge Harding Distinguished Postgraduate Scholars Programme, UK Science and Technology Facilities Council (STFC) Center for Doctoral Training (CDT) in Data Intensive Science, and Girton College Cambridge for a PhD studentship. RM acknowledges support from the Science and Technology Facilities Council (STFC), by the European Research Council (ERC) through Advanced Grant 695671 ``QUENCH'', by the UK Research and Innovation (UKRI) Frontier Research grant RISEandFALL. RM also acknowledges support from a Royal Society Research Professorship grant. YI acknowledges support by the Science and Technology Facilities Council (STFC), by the ERC through Advanced Grant 695671 ``QUENCH'', and by the UKRI Frontier Research grant RISEandFALL. H\"U acknowledges support by the Max Planck Society through the Lise Meitner Excellence Program. H\"U acknowledges funding by the European Union (ERC APEX, 101164796). Views and opinions expressed are however those of the authors only and do not necessarily reflect those of the European Union or the European Research Council Executive Agency. Neither the European Union nor the granting authority can be held responsible for them. MC acknowledges financial support from the ASI–INAF Agreement No. 2025-6-HH.0 for
the project “Attività scientifiche propedeutiche alla partecipazione alla missione PRIMA del JPL/NASA. MP acknowledges support through the grants PID2024-159902NA-I00 and RYC2023-044853-I, funded by the Spain Ministry of Science and Innovation/State Agency of Research MCIN/AEI/10.13039/501100011033 and El Fondo Social Europeo Plus FSE+. UT acknowledges support from a PhD studentship awarded by the University of Cambridge, UK Science and Technology Facilities Council (STFC). AJB acknowledges funding from the “FirstGalaxies” Advanced Grant from the European Research Council (ERC) under the European Union’s Horizon 2020 research and innovation program (Grant agreement No. 789056).

\section*{Data Availability}

The NIRSpec data used in this study are publicly available at the STScI MAST archive: \url{https://mast.stsci.edu/portal/Mashup/Clients/Mast/Portal.html}, under GO programmes 5086, 4528, 1181, and 9214.



\bibliographystyle{mnras}
\bibliography{references} 



\appendix

\section{Additional simulated clouds}\label{sec:app_sim_clouds}

In this appendix, we additionally include the same simulated clouds approach as detailed in Section~\ref{sec:simclouds_niii}, but using a high density regime of $\rm n_C=10^{10}\,{\rm cm^{-3}}$. In comparison to the results shown in Section~\ref{sec:simclouds_niii}, the results using $\rm n_C=10^{10}\,{\rm cm^{-3}}$ highlight that an extreme density regime is necessary to explain the observed flux lines ratios, but that $\rm 10^{10}\,{\rm cm^{-3}}$ is not yet high enough. This suggests that the even higher extreme densities of $\rm n_C=10^{12}\,{\rm cm^{-3}}$ are needed to properly interpret our observed line fluxes.

\begin{figure}
    \centering
    \includegraphics[width=\linewidth]{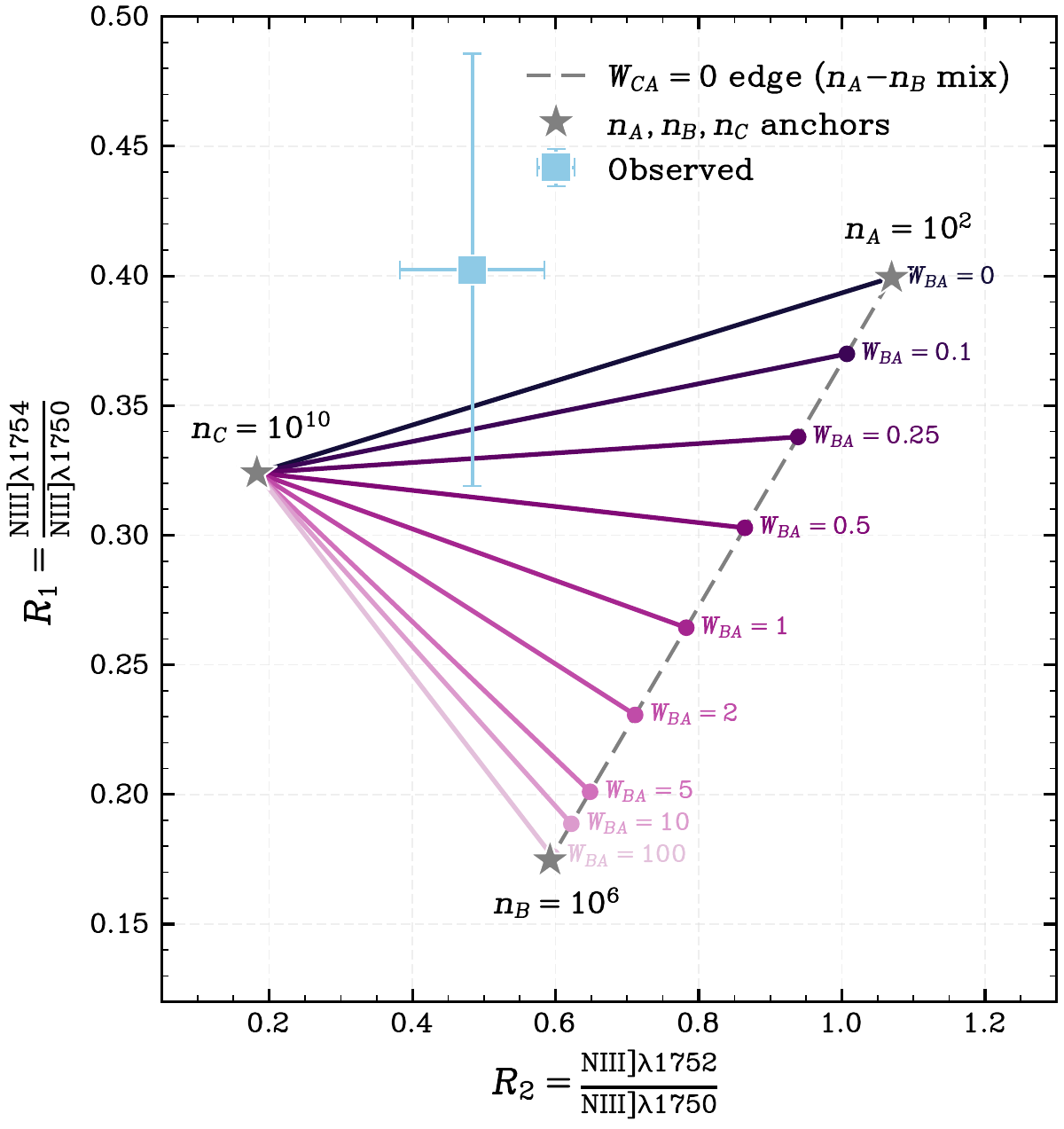}
    \caption{Same as Fig.\ref{fig:NIII_R1R2_simclouds} but with a high density of $\rm n_C=10^{10}\,{\rm cm^{-3}}$.}
    \label{fig:sim_clouds_example_app}
\end{figure}

\begin{figure*}
    \centering
    \includegraphics[width=\linewidth]{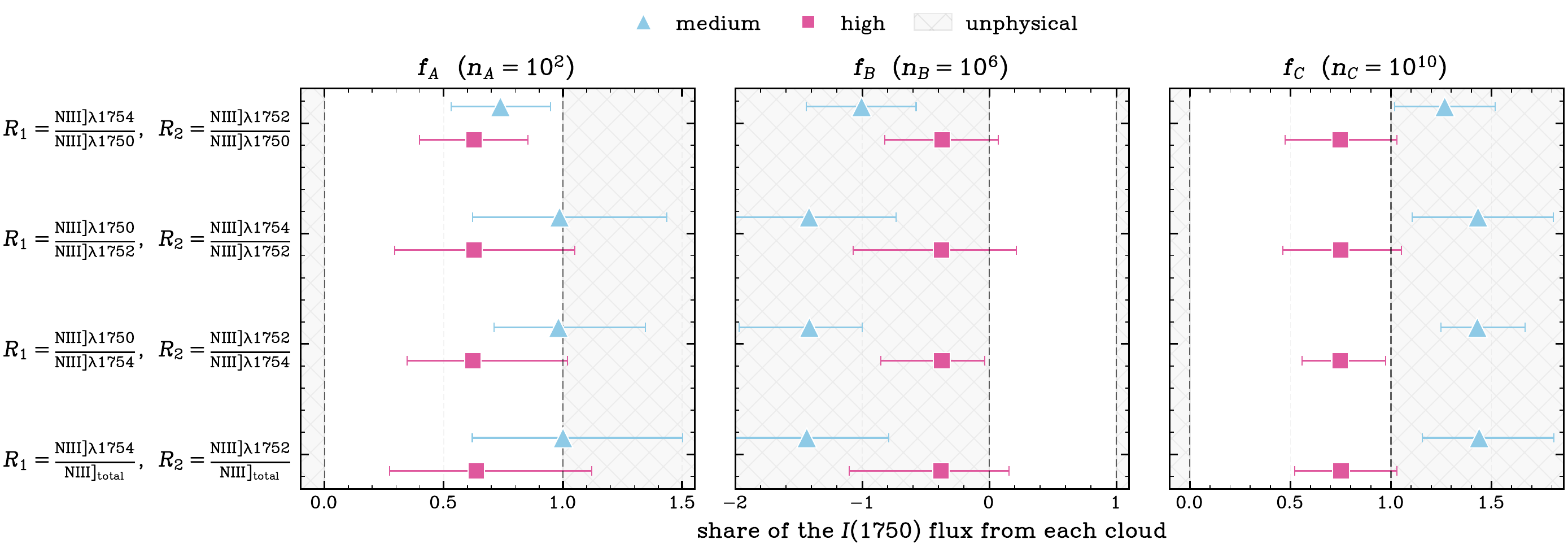}
    \caption{Same as Fig.\ref{fig:NIII_flux_simclouds} but with a high density of $\rm n_C=10^{10}\,{\rm cm^{-3}}$.}
    \label{fig:sim_clouds_app}
\end{figure*}

\section{PSF modelling}\label{app:PSF}

\begin{figure*}
    \centering
    \includegraphics[width=\linewidth]{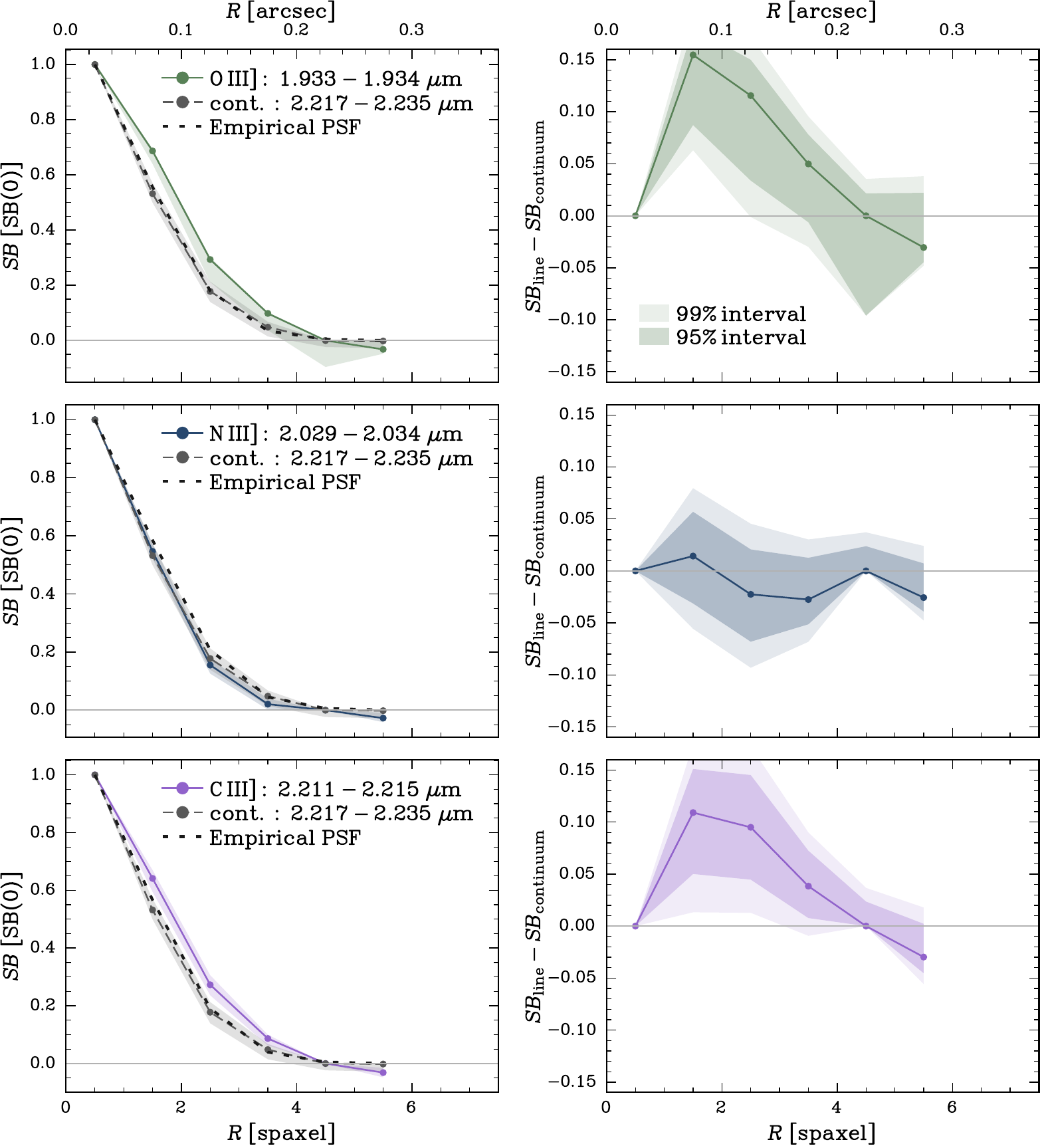}
    \caption{Radial surface-brightness profiles of GN-z11, comparing three emission lines (solid) to their adjacent continuum (dashed) and to a Gaussian fit to the empirical PSF from GO~9433 (dotted). From top to bottom, the three rows show \oiiiuvlambda, \niii and \ciii. The left column shows the radial profiles, normalised to unity. The shaded regions are bootstrap uncertainties. The right panel shows the line--continuum difference. The GN-z11 continuum is unresolved at the spatial resolution of NIRSpec/IFS, and so is \niii. In contrast, both \oiiiuvlambda and \ciii display a clear extension beyond the continuum profile.}
    \label{fig:PSF}
\end{figure*}

Empirical evidence shows the NIRSpec/IFS PSF to be elongated along the slicer, an effect of about 10 per cent in the axis ratio \citep{deugenio_fast-rotator_2024}. This is confirmed by observations of a serendipitous star in GO~9433 \citep[PI~R. Maiolino;][]{ivey_cliff_2026}. For this reason, and given the faint nature of GN-z11, we use the same model as \citet{ivey_cliff_2026}, a simple Gaussian fit to the field star. Fig.~\ref{fig:PSF} shows the radial surface-brightness profile of GN-z11 in three emission lines: 
\oiiiuvlambda, \niiilambda and \ciiilambda. For each line, we show a direct comparison with the adjacent continuum, and with the star's profile from GO~9433. Our Gaussian model finds FWHM values of 0.166, 0.170, and 0.171 at
\oiii, \niii and \ciii, respectively, with axis ratios 1.24, 1.18, 1.26 -- consistent with the deformation found by \citet{ivey_cliff_2026}, and slightly below the values reported by \citet{deugenio_fast-rotator_2024}.
It is clear that in all panels, the GN-z11 continuum always matches the star's profile -- as expected given the compact nature of GN-z11 in NIRCam wide-band imaging \citep{tacchella_jades_2023}. However, the same is not true for the all the emission lines, with both \oiii and \ciii both showing a clear excess in all radial bins. This is even clearer in the second row, where we show the line vs continuum excess: the difference in surface brightness for both the oxygen and carbon doublets is clearly inconsistent with 0 (we estimated the uncertainties with 100 bootstrap realisations of the profile).

\section{Emission line fits}
\label{app:maps_fits}

\begin{figure*}
    \centering
    \includegraphics[width=\linewidth]{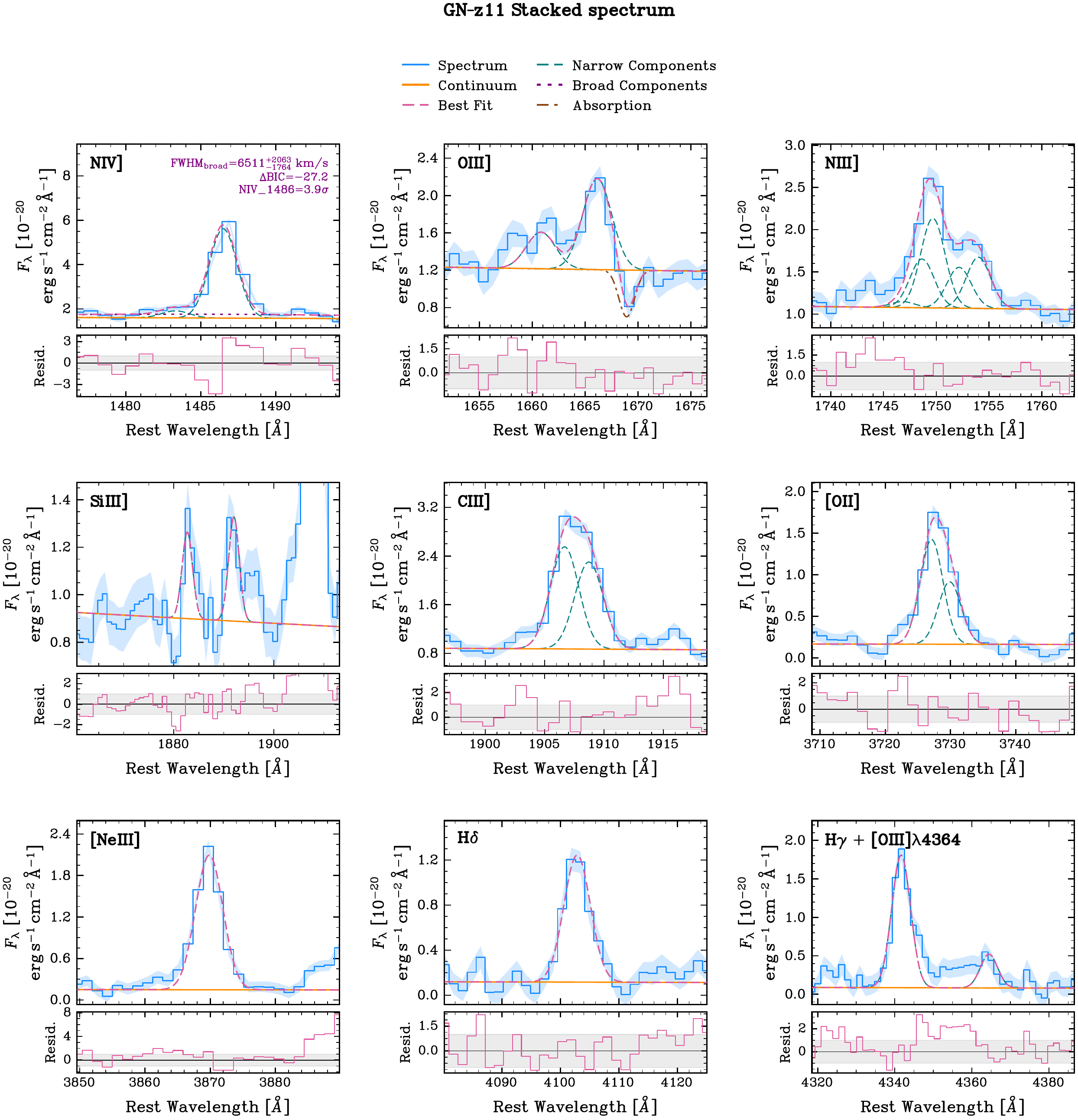}
    \caption{Emission-line fits to the stacked medium-resolution spectrum of GN-z11. The rest-frame UV and optical parts were fitted separately and are shown together, ordered by rest wavelength. Each panel shows the observed spectrum (blue) with its $1\sigma$ uncertainty (shaded), the fitted continuum (orange), the total best fit (pink dashed; posterior median), and the individual components (teal dashed: narrow; purple dotted: broad; brown dash-dotted: absorption). The lower sub-panels show the residuals in units of the uncertainty; the grey band marks $\pm1\sigma$. A broad component is included for N\,\textsc{iv}]\,$\lambda$1486. N\,\textsc{iii}]\,$\lambda$1746 and $\lambda$1748 are tied to $\lambda$1752 and $\lambda$1754, respectively, at fixed flux ratios, and O\,\textsc{iii}]\,$\lambda$1666 is tied to $\lambda$1661. The \oiii fit includes \Aliilambda absorption. The \oiilambda doublet is fitted with two Gaussians of common width. H$\gamma$ and [O\,\textsc{iii}]\,$\lambda$4364 are fitted simultaneously and shown in one panel, with an independent width for H$\gamma$. The strong feature at the red edge of the \siiii panel is \ciii, shown separately. The redshift is held fixed in all fits, using our derived $z_{UV}$ for the UV range and $z_{opt}$ for the optical range.}
    \label{fig:flux_fits_stack}
\end{figure*}

\begin{figure*}
    \centering
    \includegraphics[width=0.75\linewidth]{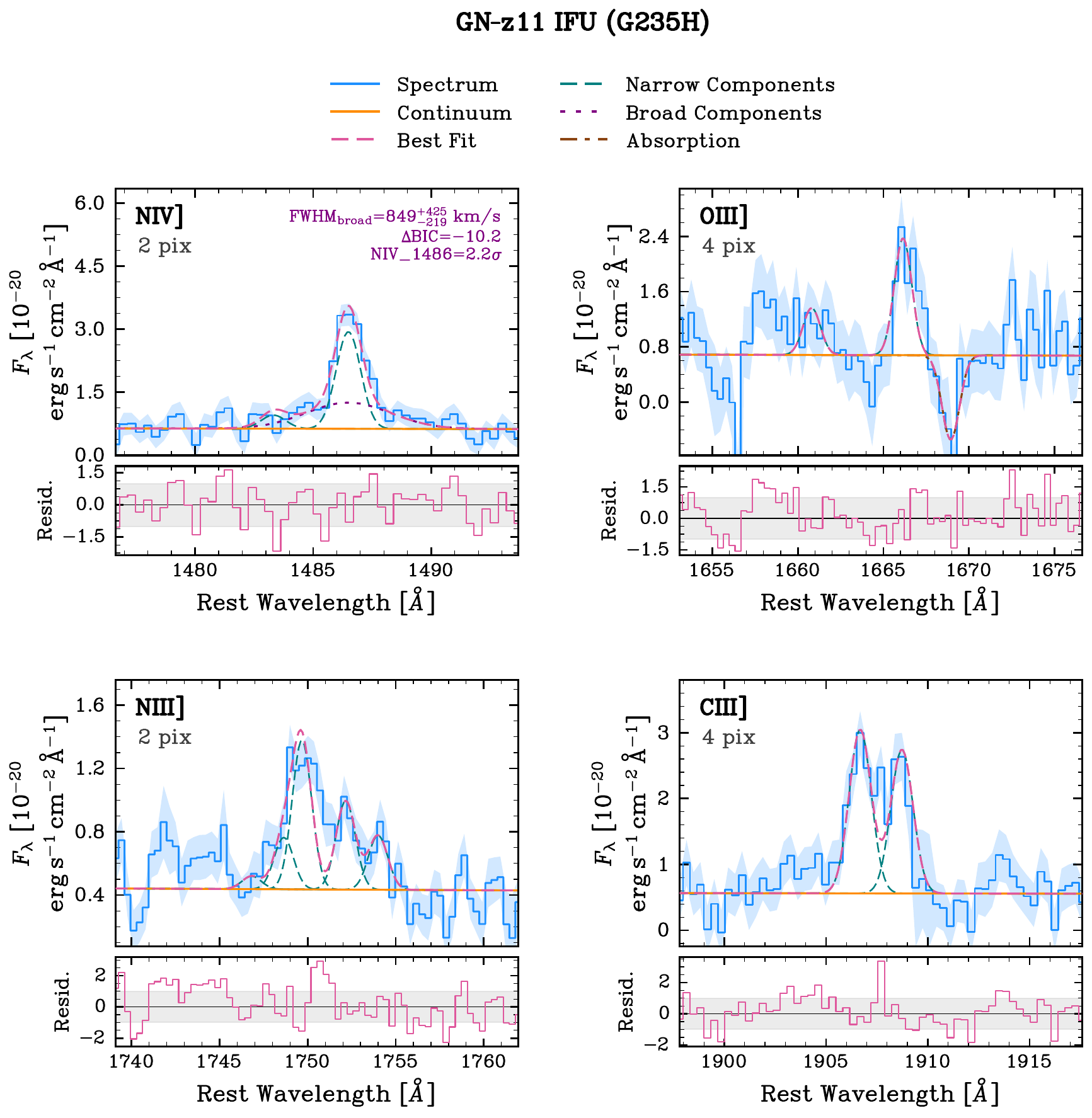}
    \caption{Emission-line fits to the NIRSpec IFU G235H spectrum of GN-z11 (rest-frame UV). Symbols, line ties and fitted components are as in Fig.~\ref{fig:flux_fits_stack}. Spectra were extracted in circular apertures of radius 2 pixels for \niv and \niii and 4 pixels for the other lines, as indicated in each panel. The redshift is held fixed to $z_{\rm UV}$ in all fits.}
    \label{fig:flux_fits_g235h}
\end{figure*}

\begin{figure*}
    \centering
    \includegraphics[width=0.75\linewidth]{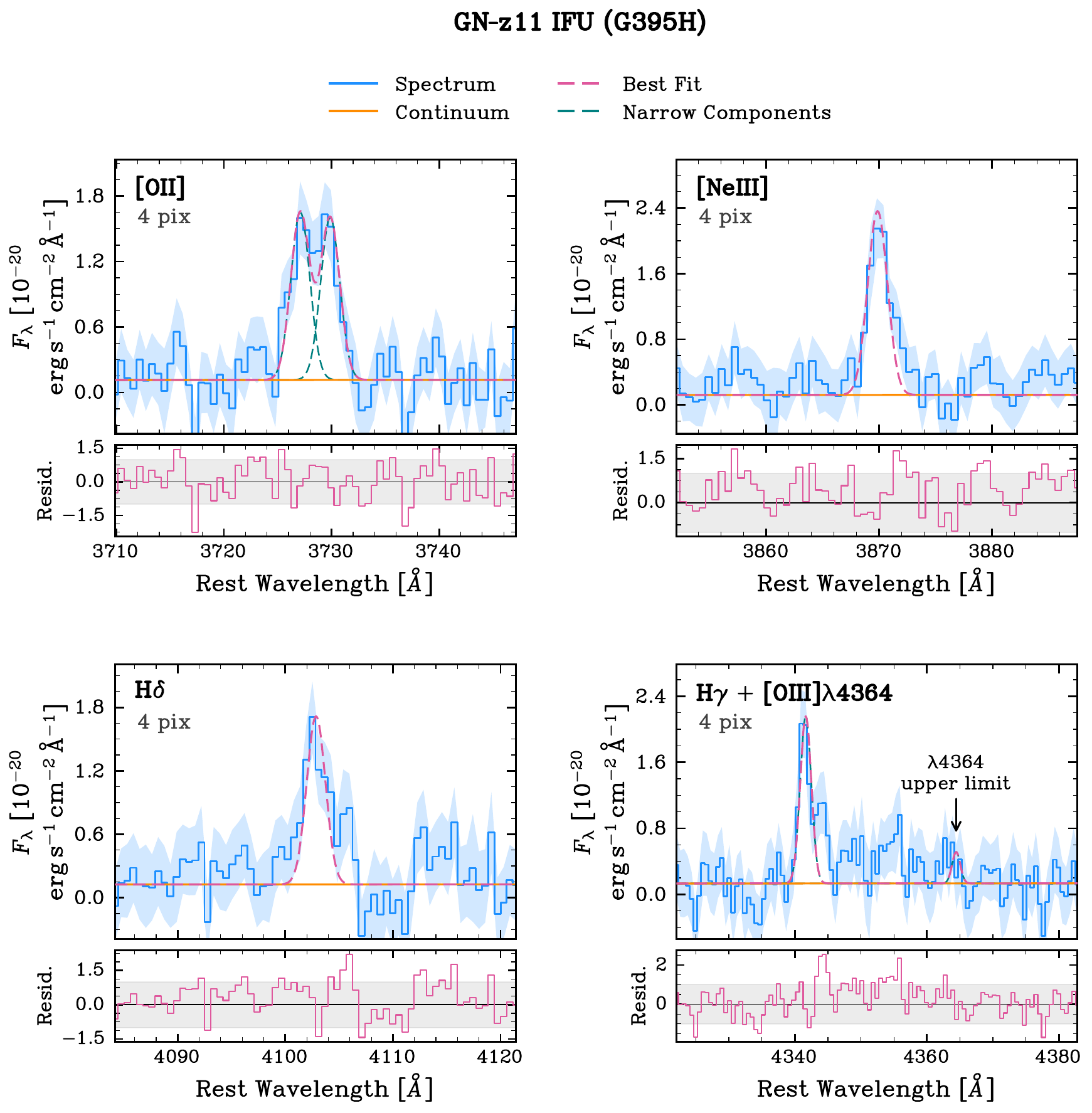}
   \caption{Emission-line fits to the NIRSpec IFU G395H spectrum of GN-z11 (rest-frame optical), extracted in a circular aperture of radius 4 pixels. Symbols and fitted components are as in Fig.~\ref{fig:flux_fits_stack}. [O\,\textsc{iii}]\,$\lambda$4364 is not detected above $3\sigma$ and is treated as an upper limit; the dashed profile there shows the posterior median, not the limit. The redshift is held fixed to $z_{\rm opt}$ in all fits.}
    \label{fig:flux_fits_g395h}
\end{figure*}

In Figs.~\ref{fig:flux_fits_g235h}, \ref{fig:flux_fits_g395h} and \ref{fig:flux_fits_stack} we show our emission-line fits to the integrated spectra: the stack, the 2 and 4 pixel apertures of the G235H IFU cube, and the 4 pixel aperture of the G395H IFU cube. The measured fluxes are listed in Table~\ref{tab:fluxes}. For the G235H IFU, N\,\textsc{iv}] and N\,\textsc{iii}] are fitted in the 2 pixel aperture and all other lines in the 4 pixel aperture. We include an \Aliilambda absorption component when modelling \oiilambda; this will be investigated in more detail in Isobe et al. (in prep.), so we do not discuss it further here. For \hg, we refer to \"Ubler et al. (in prep.) for a potential broad component, which we do not include here since we only use the narrow-line flux of \hg.

\bsp	
\label{lastpage}
\end{document}